\pdfoutput=1
\documentclass[a4paper,12pt]{article}

\usepackage{amsfonts}
\usepackage{mathrsfs}
\usepackage{amsmath}
\usepackage{amssymb}
\usepackage{framed}
\usepackage[medium]{titlesec}
\usepackage{bm}
\usepackage{cite}
\usepackage[normalem]{ulem}
\usepackage{extarrows}
\usepackage{slashed}
\usepackage{isodateo}
\usepackage{graphicx}
\usepackage[dvipsnames]{xcolor}
\usepackage[bookmarksnumbered=true,bookmarksopen=true]{hyperref}
\hypersetup{
  colorlinks,
  linkcolor=NavyBlue,
  citecolor=PineGreen,
  urlcolor=PineGreen
}
\usepackage[hmargin=.7in,vmargin=1.1in]{geometry}
\usepackage{indentfirst}
\usepackage{booktabs}

\graphicspath{{fig/}}

\newcommand{\FR}[2]{\displaystyle\frac{\,{#1}\,}{#2}}
\newcommand{\fr}[2]{\mbox{$\frac{\,{#1}\,}{#2}$}}
\newcommand{\n}{\nonumber}

\def\bge{\begin{equation}}
\def\ede{\end{equation}}
\def\bga{\begin{aligned}}
\def\eda{\end{aligned}}
\def\bgb{\begin{bmatrix}}
\def\edb{\end{bmatrix}}
\def\bgp{\begin{pmatrix}}
\def\edp{\end{pmatrix}}
\def\bgm{\begin{matrix}}
\def\edm{\end{matrix}}
\def\bgs{\begin{subequations}}
\def\eds{\end{subequations}}

\newcommand{\order}[1]{\mathcal{O}({#1})}
\def\di{{\mathrm{d}}}

\def\mb{\mathbf}

\def\mc{\mathcal}

\def\pd{\partial}

\def\la{\langle}
\def\ra{\rangle}

\def\const{\mathrm{const.}}
\def\to{\rightarrow}

\def\ii{\mathrm{i}}

\def\al{\alpha}
\def\be{\beta}
\def\ga{\gamma}

\def\ka{\kappa}
\def\rh{\rho}
\def\si{\sigma}
\def\ze{\zeta}

\def\aa{\mathsf{a}}
\def\bb{\mathsf{b}}
\def\cc{\mathsf{c}}

\def\Re{\mathrm{Re}\,}
\def\Im{\mathrm{Im}\,}

\newcommand{\wt}[1]{\mkern 2mu \widetilde{\mkern -2mu #1 \mkern -2mu}\mkern 2mu}
\newcommand{\wh}[1]{\mkern 2mu \widehat{\mkern-2mu#1\mkern-2mu}\mkern 2mu}
\newcommand{\fnemail}[1]{\footnote{Email: \href{mailto:#1}{\nolinkurl{#1}}}}

\titleformat{\section}
{\normalfont\fontsize{15}{20}\bfseries}{\thesection}{1em}{}

\begin{document}

\title{\Large\textbf{Inflationary Bispectrum with a Massive Triangle Loop\\[2mm]}}

\author{Zhong-Zhi Xianyu$^{\,a,b\,}$\fnemail{zxianyu@tsinghua.edu.cn}
,~~~~~
Xing-Bo Yuan$^{\,c\,}$
\fnemail{y@ccnu.edu.cn}
,~~~~~
Jiaju Zang$^{\,a\,}$
\fnemail{zangjj24@mails.tsinghua.edu.cn}
\\[5mm]
$^a\,$\normalsize{\emph{Department of Physics, Tsinghua University, Beijing 100084, China} }\\ 
$^b\,$\normalsize{\emph{Peng Huanwu Center for Fundamental Theory, Hefei, Anhui 230026, China }}\\
$^c\,$\normalsize{\emph{Institute of Particle Physics and Key Laboratory of Quark and Lepton Physics (MOE),}}\\
\normalsize{\emph{Central
China Normal University, Wuhan, Hubei 430079, China}} 
}

\date{}
\maketitle

\begin{abstract}
\vspace{10mm}
We derive the analytical solution to the inflaton bispectrum mediated by a massive scalar triangle as an explicit series that converges throughout the physical momentum region. In the squeezed region with one soft and two hard momenta, the series is a double expansion in the soft momentum and the magnitude difference between the two hard momenta. Remarkably, at each fixed order in soft momentum, the coefficient is always a polynomial in hard momentum difference. For the oscillatory signal, the series coefficients are available in closed form to all orders, while for the smooth background, the coefficients can be mechanically generated with a set of algebraic recursions. The solution is computed by analytically continuing the standard Schwinger--Keldysh integrals to Euclidean Anti-de Sitter space. 
\end{abstract}

\newpage
\tableofcontents
\newpage

\section{Introduction}\label{sec:intro}

Primordial fluctuations produced during cosmic inflation provide an observational probe into particle physics at high energies, with the inflationary Hubble scale $H$ potentially reaching $10^{13}\,\mathrm{GeV}$ \cite{Maldacena:2002vr,Chen:2010xka,Planck:2018jri,Planck:2019kim,BICEP:2021xfz,Achucarro:2022qrl}. Heavy particles with masses comparable to $H$ can be produced from the expanding background and leave non-Gaussian imprints on primordial curvature perturbations and the corresponding inflationary correlators. The simplest non-Gaussian correlator is the three-point function, known as the bispectrum. Decoding the masses, spins, and couplings of these heavy particles from the cosmic microwave background (CMB), large-scale structure (LSS), and future 21\,cm surveys \cite{SPHEREx:2014bgr,Munoz:2015eqa,Meerburg:2016zdz,Euclid:2024ris,SimonsObservatory:2025wwn,Spec-S5:2025uom} is the central goal of cosmological collider (CC) physics \cite{Chen:2009we,Chen:2009zp,Baumann:2011nk,Chen:2012ge,Pi:2012gf,Noumi:2012vr,Gong:2013sma,Arkani-Hamed:2015bza,Chen:2015lza,Lee:2016vti}. Over the past few years, direct searches for CC signatures in cosmological data have begun in earnest \cite{Sohn:2023fte,Cabass:2024wob,Sohn:2024xzd,Goldstein:2024bky,Philcox:2025bvj,Philcox:2025wts,Bao:2025onc,Anbajagane:2025uro,Suman:2025vuf,Suman:2025tpv,Green:2026yev,Kumar:2026ogn,Kumar:2026dih,Cassem:2026ygh,Philcox:2026rpn,Philcox:2026tjj,Liu:2026bpl}. Matching real data with theoretical modeling requires accurate full-shape templates that cover the entire physical momentum region and include both the oscillatory signal and the smooth background, since the background often dominates the full correlator \cite{Kumar:2026ogn,Kumar:2026dih,Liu:2026bpl}.

When perturbation theory holds, inflationary correlators can be computed in the bulk using the Schwinger--Keldysh (SK) formalism \cite{Schwinger:1960qe,Feynman:1963fq,Keldysh:1964ud,Weinberg:2005vy,Chen:2017ryl}. Even at low loop orders, however, massive inflationary correlators are much harder to evaluate than flat-space scattering amplitudes. Time translation invariance is broken by the expanding background, de Sitter (dS) boosts are typically broken by the rolling inflaton, and the bulk SK rules lead to nested time integrals over products of special functions. Recent years have witnessed substantial progress in overcoming these obstacles for general tree and bubble topologies through various analytic and numerical methods. These include differential equations and cosmological bootstrap methods \cite{Arkani-Hamed:2017fdk,Arkani-Hamed:2018kmz,Baumann:2019oyu,Baumann:2022jpr,Pimentel:2022fsc,Jazayeri:2022kjy,Qin:2022fbv,Qin:2023ejc,Arkani-Hamed:2023bsv,Arkani-Hamed:2023kig,Aoki:2023wdc,Aoki:2024uyi,Baumann:2024mvm,He:2024olr,Chen:2024glu,Liu:2024str,Qin:2025xct,Xianyu:2025lbk,Baumann:2026atn,Chen:2026dqp,Chattopadhyay:2026ibp,Chen:2026bub}, integral transforms such as Mellin, partial Mellin--Barnes (PMB), and Laplace representations \cite{Sleight:2019mgd,Sleight:2019hfp,Sleight:2020obc,DiPietro:2021sjt,Sleight:2021plv,Qin:2022lva,Qin:2022fbv,Xianyu:2023ytd,Fan:2024iek,Qin:2024gtr,Fan:2025scu,Belrhali:2026ktb,Belrhali:2026rkn,Belrhali:2026jqe,Belrhali:2026uxn,McCune:2026mb,Chen:2026tri,McCune:2026loop}, spectral and dispersive methods \cite{Marolf:2010zp,Hogervorst:2021uvp,Xianyu:2022jwk,Loparco:2023rug,Liu:2024xyi,Werth:2024mjg,Zhang:2025nzd,Grafe:2026qsm,Aoki:2026vbc,Liu:2026jzn,Grafe:2026avi,Li:2026res,Han:2026ferm,Bassett:2026spec,Qin:2026mix}, and dedicated numerical algorithms \cite{An:2017hlx,Wang:2021qez,Werth:2023pfl,Pinol:2023oux,Werth:2024aui,Borinsky:2026roj,Chen:2026iwf}. In particular, analytic results have recently been obtained for the tree-level bispectrum with triple exchange and strong mixing \cite{Xianyu:2025lbk,Huenupi:2026aqc,Wang:2026lff,Pinol:2026xnl,Belrhali:2026uxn,Pinol:2026hey,Chen:2026tri,Ahmed:2026qtc,Aoki:2026nqr,Garcia-Saenz:2026mix,Chattopadhyay:2026ibp}.

By contrast, loop topologies with three or more vertices, such as triangle or box loops, remain much less understood, even though they may naturally arise from CC phenomenology \cite{Chen:2016nrs,Chen:2016uwp,Chen:2016hrz,Chen:2018xck,Kumar:2018jxz,Lu:2019tjj,Hook:2019zxa,Hook:2019vcn,Wang:2019gbi,Wang:2020ioa,Bodas:2020yho,Lu:2021gso,Cui:2021iie,Tong:2022cdz,Bodas:2025vpb,Aoki:2026olh,You:2026xoq,Liu:2026bpl}. For example, fermions and fields charged under unbroken symmetries must couple to the inflaton in pairs, so they first enter inflaton correlators at one loop. For the one-loop triangle bispectrum, analytic results exist only for conformally coupled scalars \cite{Pimentel:2026kqc,Henn:2026lfz} and for the leading soft-limit signals via cutting rules \cite{Tong:2021wai,Qin:2023bjk,Qin:2023nhv,Ema:2024hkj,Qin:2026tri}, while full-shape evaluations for general masses have relied on integral representations or numerical integration \cite{Borinsky:2026roj,Chen:2026ds,Liu:2026bpl}.\footnote{A recent work \cite{You:2026bisp} reported an analytic result for a fermionic triangle loop graph with chemical potential, but the coefficients of their series are not explicitly expressed in terms of known functions for general masses. } 

In this work, we derive the complete and explicit series solution for the inflaton bispectrum generated by a massive scalar triangle loop from the coupling $\varphi'\sigma^2$ where $\si$ is the loop massive scalar and $\varphi$ the inflaton fluctuation, as shown in Fig.\;\ref{fig:triangle}. For the bispectrum in question, we can always order the three external momenta as $k_1 \ge k_2 \ge k_3 > 0$ without loss of generality and choose the two independent momentum ratios by $r \equiv k_3/(k_1+k_2)$ and $\chi \equiv (k_1-k_2)/k_3$, so that the physical region lies in $0 < r \le 1/2$ and $0 \le \chi \le 1$. Our series expands the (dimensionless) triangle-loop bispectrum $\mc I(r,\chi)$ into a non-analytic signal $\mc I_{\mathrm{sig}}(r,\chi)$ and an analytic background $\mc I_{\mathrm{bg}}(r,\chi)$. In both parts, each order in $r$ is a polynomial in $\chi$ whose coefficients are explicit functions of the mass alone, so the external momenta decouple completely from the internal mass. It converges rapidly across the physical region, including the equilateral configuration $r = 1/2$, and separates the exponentially suppressed signal from the dominant background, which is difficult to isolate by direct numerical integration alone.

The basic strategy is to deform the SK time contours onto Euclidean Anti-de Sitter space $\mathrm{EAdS}_4$ \cite{DiPietro:2021sjt,Sleight:2021plv}, where summing over the vertex indices reduces the eight SK branches to a pair of complex-conjugate integrals. The signal arises when the two internal lines attached to the leg $k_3$ carry soft momenta. We cut these two lines \cite{Qin:2023bjk,Qin:2026tri} to remove their time ordering, reducing the loop to an integral over a tree-level exchange, and then use Schwinger parameters to localize the loop momentum onto a line segment and integrate out the remaining variables. This gives every coefficient of $\mc I_{\mathrm{sig}}(r,\chi)$ as a finite sum and extends the leading result of \cite{Qin:2026tri} to all orders. 

Unlike the signal, the analytic background cannot be obtained by cutting the two soft lines. We instead transform the loop integral to $\mathrm{EAdS}_4$ position space, where the massive propagators depend only on the geodesic distances between the vertices. Because these distances are invariant under spatial translations and a common rescaling of all coordinates, we can fix one vertex and integrate out the overall coordinate scale. Although the external legs break dS boosts, averaging them over the $\mathrm{SO}(4)$ rotations around the fixed vertex yields a rational function of the geodesic distances and reduces the loop to a three-dimensional integral. We then expand this function in powers of $r$ and express each background coefficient as a finite linear combination of three-propagator integrals. Using the Klein--Gordon equation, we derive integration-by-parts (IBP) recursions that reduce every such integral algebraically to a small set of master integrals. These master integrals evaluate in closed form to polygamma functions $\psi^{(1)},\dots,\psi^{(4)}$ and a convergent polygamma series.

Combining the $r$-expansion, the IBP recursions, and these master integrals gives a purely algebraic algorithm to generate every coefficient of $\mc I_{\mathrm{bg}}(r,\chi)$ to arbitrary order. Although individual master integrals contain $\psi^{(3)}$ and $\psi^{(4)}$, symbolic checks show that both cancel in the background coefficients. Numerically, because the IBP reduction is performed once symbolically and separated from the mass and momentum evaluations, our result provides an efficient way to compute the full shape of the massive scalar triangle. 

\paragraph{Outline of this work}
The rest of this paper is organized as follows. In Sec.~\ref{sec:setup_sec}, we set up the model and SK integral for the triangle bispectrum, and summarize our results as a series solution. In Sec.~\ref{sec:signal}, we first perform the Wick rotation to $\mathrm{EAdS}_4$ and then compute the signal in momentum space by cutting the two soft lines and using Schwinger parameters to obtain all coefficients in closed form. In Sec.~\ref{sec:background}, we derive the background series in $\mathrm{EAdS}_4$ position space through $\mathrm{SO}(4)$ averaging, expansion in $r$, IBP reduction, and evaluation of the master integrals. In Sec.~\ref{sec:numerics}, we benchmark the numerical evaluation, check convergence, compare the series with direct numerical integration, and analyze the signal and full bispectrum shapes. We conclude in Sec.~\ref{sec:conclusion}.

Four appendices provide special-function formulas and intermediate derivations. App.~\ref{app:spcfun} collects definitions and identities of the special functions used throughout this work. App.~\ref{app:signal_details} evaluates the momentum-space integrals using Schwinger parameters and derives the closed-form signal coefficients of Sec.~\ref{sec:signal}. App.~\ref{app:pos_details} derives the $\mathrm{SO}(4)$ average and three-dimensional integration measure, and proves the convergence and remainder bounds for the $r$-expansion used in Sec.~\ref{sec:background}. App.~\ref{app:init_layers} derives the recursions for the remaining integrals and evaluates the master integrals.

\paragraph{Notations and conventions}\label{sec:notations}
We work on spatially flat $\mathrm{dS}_4$ with metric $\di s^2 = a^2(\tau)(-\di\tau^2+\di\mb x^2)$ with the scale factor $a(\tau)=-(H\tau)^{-1}$ for $\tau<0$ and $H$ is the Hubble constant. Primes denote conformal-time derivatives $\pd_\tau$, and overdots denote cosmic-time derivatives $\pd_t=a^{-1}\pd_\tau$. Spatial momenta are written in boldface $\mb k$ with $k\equiv|\mb k|$ and $k_{ij}\equiv k_i+k_j$. A prime on a momentum-space correlator $\la\cdots\ra'$ denotes stripping $(2\pi)^3\delta^{(3)}(\sum\mb k_i)$. 
For a power series $f(x)=\sum_{n=0}^{\infty} f_n x^n$, the notation $[x^n]f(x)\equiv f_n$ extracts the coefficient of $x^n$, for example $[x^2](1+3x+5x^2)=5$ and $[x^n]e^x=1/n!$.

\section{Setup and Summary of Results}\label{sec:setup_sec}

In this section, we first set up the model that gives rise to the scalar triangle loop and its SK integral, and then collect the main results of this work for quick reference.

\subsection{Schwinger--Keldysh formulation}\label{sec:setup}

In this work, we study the model where a real scalar $\sigma$ of mass $m$ couples to the inflaton fluctuation $\varphi$ around a homogeneous background $\dot{\bar\phi}=\const$ through the shift-symmetric interaction $-\fr{1}{2\Lambda^2}(\pd_\mu\phi)^2\sigma^2$. After evaluating this operator with the inflaton background, the leading cubic interaction of fluctuations is
\bge
  \label{eq:Sint}
  S_{\mathrm{int}} = \FR{\lambda_3}{2}\int\di\tau\,\di^3\mb x\,a^3(\tau)\,\varphi'\sigma^2, \qquad \lambda_3 \equiv \FR{2\dot{\bar\phi}}{\Lambda^2}.
\ede
For definiteness, we take $\si$ to be a scalar of principal series, namely $m\geq 3H/2$, so that the triangle bispectrum exhibits oscillatory CC signals. We parameterize the mass through the mass parameter $\wt\nu$:
\bge
  \label{eq:mass_param}
  \wt\nu \equiv \sqrt{\FR{m^2}{H^2} - \FR{9}{4}}> 0, \qquad \Delta_{\cc} \equiv \FR{3}{2} + \ii\cc\wt\nu, \qquad \cc = \pm 1,
\ede
where $\Delta_{\cc}$ are two leading modes of $\si$ in the late-time limit, called scaling dimensions.

\begin{figure}[t]
  \centering
  \includegraphics{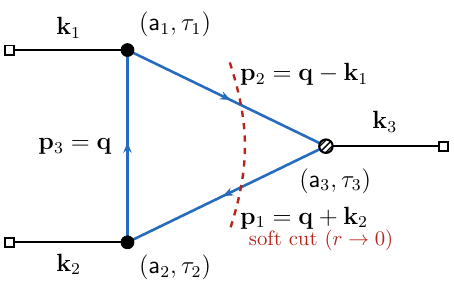}
  \caption{Massive scalar triangle diagram for the inflaton bispectrum $B_\varphi(k_1,k_2,k_3)$ with internal momenta $\mb p_i$ routed opposite vertex $i$. The dashed red arc marks the cut across the two soft lines $\mb p_1,\mb p_2$ used in Sec.~\ref{sec:signal}.}
  \label{fig:triangle}
\end{figure}

We parameterize the momentum triangle on $0 < r \le 1$, $|\chi| \le 1$ by
\bge
  \label{eq:kinematics}
  r \equiv \FR{k_3}{k_{12}}, \qquad \chi \equiv \FR{k_1 - k_2}{k_3}, \qquad (\wh k_1,\wh k_2,\wh k_3) \equiv \FR{(k_1,k_2,k_3)}{k_{12}} = \left(\FR{1+\chi r}{2},\; \FR{1-\chi r}{2},\; r\right).
\ede
We define the dimensionless loop integral $\mc I(r,\chi)$ through
\bge
  \label{eq:Bphi_def}
  B_\varphi(k_1,k_2,k_3) \equiv \la\varphi_{\mb k_1}\varphi_{\mb k_2}\varphi_{\mb k_3}\ra'_c = \FR{\lambda_3^3 H^3}{8 k_1 k_2 k_3 k_{12}^3}\,\mc I(r,\chi).
\ede
For $\ze = -(H/\dot{\bar\phi})\varphi$, the curvature bispectrum is $B_\ze = -(H/\dot{\bar\phi})^3 B_\varphi$. We adopt the SK conventions of \cite{Chen:2017ryl} in the Bunch--Davies vacuum, with $\pd_\tau G_{\aa}(k,\tau)=\fr{H^2\tau}{2k}e^{\ii\aa k\tau}$ and massive bulk-to-bulk propagators
\begin{align}
  D_{++}(p;\tau_1,\tau_2) &= D_{>}(p;\tau_1,\tau_2)\,\theta(\tau_1-\tau_2) + D_{<}(p;\tau_1,\tau_2)\,\theta(\tau_2-\tau_1), \n\\
  D_{--}(p;\tau_1,\tau_2) &= D_{<}(p;\tau_1,\tau_2)\,\theta(\tau_1-\tau_2) + D_{>}(p;\tau_1,\tau_2)\,\theta(\tau_2-\tau_1), \n\\
  D_{+-}(p;\tau_1,\tau_2) &= D_{<}(p;\tau_1,\tau_2), \qquad
  D_{-+}(p;\tau_1,\tau_2) = D_{>}(p;\tau_1,\tau_2),
  \label{eq:D_SK_def}
\end{align}
where $D_{<}(p;\tau_1,\tau_2)=D_{>}(p;\tau_2,\tau_1)$ and
\bge
  \label{eq:D_gt_hankel}
  D_{>}(p;\tau_1,\tau_2) = \FR{\pi H^2}{4}\,(-\tau_1)^{3/2}(-\tau_2)^{3/2}\,\mathrm{H}_{\ii\wt\nu}^{(1)}(-p\tau_1)\,\mathrm{H}_{\ii\wt\nu}^{(2)}(-p\tau_2),
\ede
with $\text{H}_{\nu}^{(j)}(z)$ the Hankel function of $j$'th kind.
Three insertions of \eqref{eq:Sint} carry a combinatoric factor $8(\fr{\lambda_3}{2})^3=\lambda_3^3$. Setting $H=1$ and rescaling $\tau_i\to\tau_i/k_{12}$, $\mb q\to k_{12}\mb q$ gives the dimensionless triangle integral in Fig.~\ref{fig:triangle},
\begin{align}
  \mc I(r,\chi) ={}& -\sum_{\aa_1,\aa_2,\aa_3=\pm 1}(-\ii\aa_1\aa_2\aa_3) \int_{(-\infty,0)^3}\prod_{i=1}^3\left[\FR{\di\tau_i}{(-\tau_i)^2}\,e^{\ii\aa_i \wh k_i\tau_i}\right] \n\\
  &\times \int\FR{\di^3\mb q}{(2\pi)^3}\, D_{\aa_2\aa_3}(\wh p_1;\tau_2,\tau_3)\, D_{\aa_3\aa_1}(\wh p_2;\tau_3,\tau_1)\, D_{\aa_1\aa_2}(\wh p_3;\tau_1,\tau_2),
  \label{eq:F_SK}
\end{align}
where $\wh{\mb p}_3=\mb q$, $\wh{\mb p}_1=\mb q+\wh{\mb k}_2$, and $\wh{\mb p}_2=\mb q-\wh{\mb k}_1$.

\subsection{Summary of results}\label{sec:summary}

Before a detailed study of the integral (\ref{eq:F_SK}) in subsequent sections, here we present the final result as an explicit series converging in the physical region, including both the squeezed and equilateral limits.

Ordering $k_1 \ge k_2 \ge k_3 > 0$ places the physical region in $0 < r \le \fr{1}{2}$, where the loop integral $\mc I(r,\chi)$ admits the series expansion
\begin{align}
  \mc I(r,\chi) &= \mc I_{\mathrm{bg}}(r,\chi) + \mc I_{\mathrm{sig}}(r,\chi), \n\\
  \mc I_{\mathrm{bg}}(r,\chi) &= \sum_{n=0}^{\infty} c_n(\wt\nu,\chi)\,r^n, \qquad
  \mc I_{\mathrm{sig}}(r,\chi) = \sum_{\cc=\pm 1} r^{1+2\ii\cc\wt\nu} \sum_{j=0}^{\infty} b_j(\Delta_{\cc},\chi)\,r^{2j}.
  \label{eq:main_expansion}
\end{align}
Quite remarkably, both coefficients $c_n$ and $b_j$ are polynomials in $\chi$. The exchange $\mb k_1\leftrightarrow\mb k_2$ sends $\chi\to-\chi$, so the expansions contain only even powers,
\bge
  \label{eq:Rj_poly}
  c_n(\wt\nu,\chi) = \sum_{s=0}^{\lfloor n/2\rfloor} c_{n,s}(\wt\nu)\,\chi^{2s},
  \qquad
  b_j(\Delta,\chi) = \sum_{s=0}^{j} b_{j,s}(\Delta)\,\chi^{2s}.
\ede
The degree in $\chi$ is at most $2\lfloor n/2\rfloor$ for $c_n$ and $2j$ for $b_j$.
The conjugate terms combine into logarithmic oscillations,
\bge
  \label{eq:I_sig_osc}
  \mc I_{\mathrm{sig}}(r,\chi) = 2r\,\Re\!\left[r^{2\ii\wt\nu}\sum_{j=0}^{\infty} b_j(\Delta_+,\chi)\,r^{2j}\right].
\ede
 
For the signal, all coefficients $b_{j,s}(\Delta)$ are given by the finite sums derived in Sec.~\ref{sec:signal},
\begin{align}
  b_{j,s}(\Delta) &= 2(2j + 2s + 2\Delta + 1)\sum_{k=0}^{j-s}\FR{(j+s-k)!}{(j-s-k)!\,(2\Delta+j-s+k)_{2s+1}}\,\mc A_k(\Delta), \n\\
  \mc A_k(\Delta) &= \FR{2^{-1-2\Delta-2k}\,\Gamma^2(\Delta)}{\sin(2\pi\Delta)\,\Gamma^2(\Delta-\fr{1}{2})\,(k+\Delta-\fr{1}{2})}
  \sum_{m=0}^{k}\FR{(\Delta)_{2m}\,(\Delta)_{2(k-m)}}{m!\,(k-m)!\,(\Delta-\fr{1}{2})_m\,(\Delta-\fr{1}{2})_{k-m}}.
  \label{eq:sum_sig_closed}
\end{align}
In particular, the first two leading orders read
\begin{align}
  b_0(\Delta) &= \FR{2^{-2\Delta}}{\sin(2\pi\Delta)}\,\FR{\Delta+\fr{1}{2}}{\Delta(\Delta-\fr{1}{2})}\,\FR{\Gamma^2(\Delta)}{\Gamma^2(\Delta-\fr{1}{2})}, \n\\
  b_1(\Delta,\chi) &= b_0(\Delta)\left[
    \FR{\Delta(\Delta+\fr{3}{2})(\Delta+2)}{2\,(\Delta+\fr{1}{2})^2}
    + \FR{\Delta+\fr{5}{2}}{2\,(\Delta+\fr{1}{2})^2(\Delta+1)}\,\chi^2
  \right].
  \label{eq:sum_sig01}
\end{align}

For the background, the first two coefficients $c_0(\wt\nu,\chi)$ and $c_1(\wt\nu,\chi)$ are independent of $\chi$. We write them as
\begin{align}
  c_0(\wt\nu) &= -\FR{3}{4\pi^2}\left[\FR{1}{4} + \FR{1}{2}\!\left(\wt\nu^2+\FR{1}{4}\right) + \left(\wt\nu^2+\FR{1}{4}\right)^2 \mc J_1(\wt\nu)\right], \n\\
  c_1(\wt\nu) &= -\FR{1}{2\pi^2}\Bigg[
    \left(-\FR{5}{12}\wt\nu^4 + \FR{1}{6}\wt\nu^2 - \FR{257}{576}\right)
    + \left(\wt\nu^4 + \FR{7}{12}\wt\nu^2 - \FR{1}{6}\right)\mc J_0(\wt\nu) \n\\
    &\qquad\qquad - \FR{5}{6}\!\left(\wt\nu^2+\FR{1}{4}\right)\!\left(\wt\nu^4+\FR{3}{2}\wt\nu^2+\FR{121}{80}\right)\mc J_1(\wt\nu)
    + \left(\wt\nu^2+\FR{1}{4}\right)^2 \sum_{\cc=\pm 1}\mc V(\Delta_{\cc})
  \Bigg],
  \label{eq:sum_c01}
\end{align}
where
\begin{align}
  \mc J_0(\wt\nu) &= \FR{\psi^{(1)}\!\big(\fr{1}{2}+\ii\wt\nu\big) - \psi^{(1)}\!\big(\fr{1}{2}-\ii\wt\nu\big)}{2\ii\wt\nu}, \qquad
  \mc J_1(\wt\nu) = -\FR{\psi^{(2)}\!\big(\fr{1}{2}+\ii\wt\nu\big) + \psi^{(2)}\!\big(\fr{1}{2}-\ii\wt\nu\big)}{4}, \n\\
  \mc V(\Delta) &= \sum_{j=0}^{\infty}
  \left[-\FR{\psi^{(1)}(\Delta+j-1)}{2(\Delta+j-1)^2}
  - \FR{\psi^{(2)}(\Delta+j-1)}{2(\Delta+j-1)}
  - \FR{1}{4(\Delta+j-1)^4}\right].
  \label{eq:sum_J01V}
\end{align}
All higher background coefficients $c_n(\wt\nu,\chi)$ follow from the recursions in Sec.~\ref{sec:background} and App.~\ref{app:init_layers}, with the generation procedure summarized in Sec.~\ref{sec:mass_basis} and $c_2(\wt\nu,\chi)$ given in \eqref{eq:c2_closed}.

\section{Cosmological Collider Signal}\label{sec:signal}

Both the signal considered in this section and the background in the next simplify after rotating the real-time SK contours in \eqref{eq:F_SK} onto $\mathrm{EAdS}_4$ \cite{DiPietro:2021sjt,Sleight:2021plv}. So, in this section, we first rotate the SK time contours to $\mathrm{EAdS}_4$, which serves as the common starting point for both the signal and background calculations.
We then extract the cosmological collider signal $\mc I_{\mathrm{sig}}(r,\chi) = \sum_{\cc=\pm 1}\mc I_{\cc}^{\mathrm{sig}}(r,\chi)$ from the $\mathrm{EAdS}_4$ integral. Throughout this section we fix a branch $\cc=\pm 1$ and write $\Delta\equiv\Delta_{\cc}=\fr{3}{2}+\ii\cc\wt\nu$. Since the signal is governed by soft internal momenta, cutting the soft lines in Sec.~\ref{sec:cut} removes their Euclidean time ordering and reduces the loop to an integral over a tree-level exchange. In Sec.~\ref{sec:bootstrap}, we use Schwinger parameters to rewrite this result as a one-dimensional integral and expand it to obtain a finite sum for all signal coefficients $b_{j,s}(\Delta)$.

\subsection{\texorpdfstring{$\mathrm{EAdS}_4$}{EAdS4} representation}\label{sec:wick}

 We rotate each conformal-time contour onto the positive imaginary half-axis for $\aa_i=+1$ and the negative imaginary half-axis for $\aa_i=-1$:
\bge
  \label{eq:wick_rot}
  \tau_i = \ii\aa_i z_i, \qquad z_i \in (0,\infty), \qquad -\tau_i = e^{-\ii\aa_i\pi/2} z_i, \qquad e^{\ii\aa_i \wh k_i\tau_i} = e^{-\wh k_i z_i}.
\ede
Under \eqref{eq:wick_rot}, $\mathrm{dS}_4$ at $H=1$ maps to minus the metric of $\mathrm{EAdS}_4$ in Poincar\'e coordinates,
\bge
  \label{eq:H4_def}
  \mathrm{EAdS}_4 = \big\{X=(z,\mb x): z>0,\;\mb x\in\mathbb{R}^3\big\}, \qquad
  \di s_{\mathrm{EAdS}_4}^2 = \FR{\di z^2 + \di\mb x^2}{z^2}, \qquad
  \di^4 X = \FR{\di z\,\di^3\mb x}{z^4}.
\ede
Applying \eqref{eq:wick_rot} to \eqref{eq:F_SK} gives
\begin{align}
  \mc I(r,\chi) ={}& \sum_{\aa_1,\aa_2,\aa_3=\pm 1} \int_{(0,\infty)^3}\prod_{i=1}^3\left(\FR{\di z_i}{z_i^2}\,e^{-\wh k_i z_i}\right) \n\\
  &\times \int\FR{\di^3\mb q}{(2\pi)^3}\, D_{\aa_2\aa_3}(\wh p_1;\ii\aa_2 z_2,\ii\aa_3 z_3)\, D_{\aa_3\aa_1}(\wh p_2;\ii\aa_3 z_3,\ii\aa_1 z_1)\, D_{\aa_1\aa_2}(\wh p_3;\ii\aa_1 z_1,\ii\aa_2 z_2),
  \label{eq:F_wick}
\end{align}
where the connection formulas between $\mathrm{H}_{\ii\wt\nu}^{(1,2)}$ and the modified Bessel functions $I_{\Delta_{\cc}-3/2},K_{\Delta_{\cc}-3/2}$ \eqref{eq:I_series} express the SK propagators in terms of the $\mathrm{EAdS}_4$ bulk-to-bulk propagators,
\bge
  \label{eq:D_to_EAdS}
  D_{\aa\bb}(p;\ii\aa z_1, \ii\bb z_2) = -\sum_{\cc=\pm 1} \FR{e^{-\fr{\ii\pi}{2}(\aa+\bb)\Delta_{\cc}}}{2\cos(\pi\Delta_{\cc})}\, G_{\Delta_{\cc}}^{\mathrm{EAdS}}(p; z_1, z_2),
\ede
with $G_{\Delta}^{\mathrm{EAdS}}(p;z_1,z_2) \equiv (z_1 z_2)^{3/2} I_{\Delta-3/2}(p z_<)\,K_{\Delta-3/2}(p z_>)$, where $z_< \equiv \min(z_1,z_2)$ and $z_> \equiv \max(z_1,z_2)$.

Inserting \eqref{eq:D_to_EAdS} into \eqref{eq:F_wick} assigns $\cc_1,\cc_2,\cc_3=\pm 1$ to the internal lines. At each vertex $i$ joined by lines $j$ and $m$, summing over $\aa_i=\pm 1$ acts solely on the phase factors in \eqref{eq:D_to_EAdS}:
\bge
  \label{eq:branch_sum}
  \sum_{\aa_i=\pm 1} e^{-\fr{\ii\pi}{2}\aa_i(\Delta_{\cc_j} + \Delta_{\cc_m})}
  = 2\cos\!\left[\FR{\pi}{2}\big(\Delta_{\cc_j} + \Delta_{\cc_m}\big)\right].
\ede
Whenever $\cc_j=-\cc_m$, we have $\Delta_+ + \Delta_- = 3$ and $\cos(\fr{3\pi}{2})=0$, so every assignment with mixed signs vanishes. Only the terms with $\cc_1=\cc_2=\cc_3=\cc$ survive, yielding the $\mathrm{EAdS}_4$ loop integral
\begin{align}
  \mc I(r,\chi) &= \sum_{\cc=\pm 1}\mc I_{\cc}(r,\chi), \n\\
  \mc I_{\cc}(r,\chi) &= -\int_{(0,\infty)^3}\prod_{i=1}^3\left(\FR{\di z_i}{z_i^2}\,e^{-\wh k_i z_i}\right)\int\FR{\di^3\mb q}{(2\pi)^3}\,
  G_{\Delta_{\cc}}^{\mathrm{EAdS}}(\wh p_1;z_2,z_3)\,G_{\Delta_{\cc}}^{\mathrm{EAdS}}(\wh p_2;z_3,z_1)\,G_{\Delta_{\cc}}^{\mathrm{EAdS}}(\wh p_3;z_1,z_2),
  \label{eq:mother_EAdS}
\end{align}
with $\wh{\mb p}_3=\mb q$, $\wh{\mb p}_1=\mb q+\wh{\mb k}_2$, $\wh{\mb p}_2=\mb q-\wh{\mb k}_1$, and $\mc I_-(r,\chi)=\mc I_+(r,\chi)^*$.

\subsection{Cutting the soft lines}\label{sec:cut}

In the squeezed limit $r=k_3/k_{12}\to 0$, the signal arises from the region where two internal lines carry soft momenta $\wh p_1,\wh p_2\sim r$ and $z_3\sim 1/r \gg z_1,z_2\sim 1$ \cite{Qin:2023bjk,Qin:2026tri}. Cutting these two soft propagators in \eqref{eq:mother_EAdS}, marked by the dashed red arc in Fig.~\ref{fig:triangle}, drops their time ordering and replaces $G_{\Delta}^{\mathrm{EAdS}}(\wh p_1;z_2,z_3)\to(z_2 z_3)^{3/2}I_{\Delta-3/2}(\wh p_1 z_2)\,K_{\Delta-3/2}(\wh p_1 z_3)$ and $G_{\Delta}^{\mathrm{EAdS}}(\wh p_2;z_3,z_1)\to(z_1 z_3)^{3/2}I_{\Delta-3/2}(\wh p_2 z_1)\,K_{\Delta-3/2}(\wh p_2 z_3)$. The $z_3$ integral then factorizes from the $z_1,z_2$ integral and we have:
\begin{align}
  \mc I_{\cc}^{\mathrm{sig}}(r,\chi)
  ={}& -\int\FR{\di^3\mb q}{(2\pi)^3}
  \left[\iint_0^\infty \FR{\di z_1\,\di z_2}{\sqrt{z_1 z_2}}\,e^{-\wh k_1 z_1 - \wh k_2 z_2}\,
  I_{\Delta-3/2}(\wh p_2 z_1)\,I_{\Delta-3/2}(\wh p_1 z_2)\,G_{\Delta}^{\mathrm{EAdS}}(\wh p_3;z_1,z_2)\right] \n\\
  &\times \left[\int_0^\infty \di z_3\,z_3\,e^{-r z_3}\,
  K_{\Delta-3/2}(\wh p_1 z_3)\,K_{\Delta-3/2}(\wh p_2 z_3)\right].
  \label{eq:I_sig_cut}
\end{align}

At leading order as $r\to 0$, one may replace $I_{\Delta-3/2}(\wh p_{1,2} z)$ by its leading power and set $\wh p_3\to\fr{1}{2}$, so the $z_1,z_2$ integral factors out of the $\mb q$ integral \cite{Qin:2026tri}. To obtain all subleading coefficients $b_j(\Delta,\chi)$ in \eqref{eq:main_expansion}, we must keep the full $\mb q$-dependence of the $z_1,z_2$ integral. Integrating over $z_3$ and $\mb q$ using Schwinger parameters in App.~\ref{app:A1} localizes $\mb q$ onto the line segment $\mb q = t\wh{\mb k}_1 - (1-t)\wh{\mb k}_2$ with $0<t<1$ between $\wh{\mb p}_1=\mb 0$ and $\wh{\mb p}_2=\mb 0$. (Here and below, $t$ is a Schwinger parameter and is not to be confused with the cosmological time $t$, which does not appear in intermediate calculations.) Thus, we reduce the three-dimensional loop integral to a one-dimensional integral over $t$:
\begin{align}
  \mc I_{\cc}^{\mathrm{sig}}(r,\chi)
  ={}& \FR{r}{8\sin(2\pi\Delta)}\int_0^1 \di t\,\sqrt{t(1-t)} \n\\
  &\times \iint_0^\infty \FR{\di z_1\,\di z_2}{\sqrt{z_1 z_2}}\,e^{-\wh k_1 z_1 - \wh k_2 z_2}\,
  I_{\Delta-3/2}\big(r(1-t)z_1\big)\,I_{\Delta-3/2}(rt z_2)\,G_{\Delta}^{\mathrm{EAdS}}(\wh p_3;z_1,z_2),
  \label{eq:I_sig_collinear}
\end{align}
where
\bge
  \label{eq:p3_collinear}
  \wh p_3^2 = \big|t\wh{\mb k}_1 - (1-t)\wh{\mb k}_2\big|^2
  = \FR{1 + 2\chi r(2t-1) + r^2[\chi^2 - 4t(1-t)]}{4}.
\ede
For $0<r<1$ and $|\chi|\le 1$, since $r(1-t)+rt = r < \wh k_1+\wh k_2 = 1$, the $z_1,z_2$ integral converges absolutely and has the form of a tree-level four-point exchange integral.

\subsection{Integral representation and signal coefficients}\label{sec:bootstrap}

To evaluate \eqref{eq:I_sig_collinear}, we insert $1 = t + (1-t)$ into the $t$ integral and define
\begin{align}
  \mc I_1(r,\chi) \equiv{}& \FR{r}{8\sin(2\pi\Delta)}\int_0^1 \di t\,t\sqrt{t(1-t)} \n\\
  &\times \iint_0^\infty \FR{\di z_1\,\di z_2}{\sqrt{z_1 z_2}}\,e^{-\wh k_1 z_1 - \wh k_2 z_2}\,
  I_{\Delta-3/2}\big(r(1-t)z_1\big)\,I_{\Delta-3/2}(rtz_2)\,G_{\Delta}^{\mathrm{EAdS}}(\wh p_3;z_1,z_2).
  \label{eq:I1_def}
\end{align}
Changing $t \to 1-t$ and $z_1 \leftrightarrow z_2$ in $\mc I_1(r,-\chi)$ gives \eqref{eq:I_sig_collinear} with an extra factor of $1-t$ in the integrand, so we have
\bge
  \label{eq:I_sig_split}
  \mc I_{\cc}^{\mathrm{sig}}(r,\chi) = \mc I_1(r,\chi) + \mc I_1(r,-\chi).
\ede

Substituting $G_{\Delta}^{\mathrm{EAdS}}(\wh p_3;z_1,z_2) = (z_1 z_2)^{3/2} I_{\Delta-3/2}(\wh p_3 z_<)\,K_{\Delta-3/2}(\wh p_3 z_>)$ into \eqref{eq:I1_def}, we integrate out $z_2$ using Schwinger parameters. As derived in App.~\ref{app:A2}, we have
\begin{align}
  &\int_0^\infty \di z_2\,z_2\,e^{-k z_2}\,I_{\Delta-3/2}(p z_2)\,I_{\Delta-3/2}(q z_<)\,K_{\Delta-3/2}(q z_>) \n\\
  &\qquad = \FR{k}{2}\int_0^1 \di\tau\,\FR{\tau^{1/2}}{\ka(\tau)^3}\,\big[1 + \ka(\tau)z_1\big]\,e^{-\ka(\tau)z_1}\,I_{\Delta-3/2}(\tau p z_1),
  \label{eq:z2_identity}
\end{align}
where $\ka(\tau)^2 \equiv (1-\tau)q^2 + \tau k^2 - \tau(1-\tau)p^2$. (Here $\tau$ is another Schwinger parameter and is not to be confused with the conformal time $\tau$, which does not appear in intermediate calculations.) Rewriting \eqref{eq:p3_collinear} as $\wh p_3^2 = t\wh k_1^2 + (1-t)\wh k_2^2 - r^2 t(1-t)$ and setting $k = \wh k_2$, $p = rt$, and $q = \wh p_3$, we find that $\ka(\tau)^2$ depends only on $u \equiv t(1-\tau)$,
\bge
  \label{eq:kappa_u}
  \ka(u)^2 = u\wh k_1^2 + (1-u)\wh k_2^2 - r^2 u(1-u).
\ede
Substituting \eqref{eq:z2_identity} into \eqref{eq:I1_def} gives an integral over $t,\tau\in(0,1)$ and $z_1\in(0,\infty)$ containing the factors $I_{\Delta-3/2}\big(r(1-t)z_1\big)$ and $I_{\Delta-3/2}(r\tau t z_1)$. Since $(1-t)+\tau t = 1-u$, we change variables from $t,\tau,z_1$ to $u$, $t' \equiv \tau t/(1-u)$, and $z \equiv (1-u)z_1$, so that $1-t = (1-u)(1-t')$ and the two Bessel functions become $I_{\Delta-3/2}\big(r(1-t')z\big)$ and $I_{\Delta-3/2}(rt'z)$, independent of $u$. The new variables run over $u,t' \in (0,1)$ and $z \in (0,\infty)$ with $\di t\,\di\tau\,\di z_1\,t\sqrt{t(1-t)}\,\tau^{1/2} z_1 = \di u\,\di t'\,\di z\,\sqrt{t'(1-t')}\,z$, giving
\begin{align}
  \mc I_1(r,\chi) ={}& \FR{r}{8\sin(2\pi\Delta)}\int_0^1 \di t'\,\sqrt{t'(1-t')}
  \int_0^\infty \di z\,z\,I_{\Delta-3/2}\big(r(1-t')z\big)\,I_{\Delta-3/2}(rt'z) \n\\
  &\times \left[\FR{\wh k_2}{2}\int_0^1 \di u\,\FR{1}{\ka(u)^3}\!\left(1 + \FR{\ka(u)}{1-u}\,z\right)
  \exp\!\left(-\FR{\wh k_1 + \ka(u)}{1-u}\,z\right)\right].
  \label{eq:I1_u_sep}
\end{align}

As also shown in App.~\ref{app:A2}, changing variables to $x = (1-u)/[\wh k_1 + \ka(u)]$ evaluates the $u$ integral in brackets to
\begin{align}
  &\FR{\wh k_2}{2}\int_0^1 \di u\,\FR{1}{\ka(u)^3}\!\left(1 + \FR{\ka(u)}{1-u}\,z\right)
  \exp\!\left(-\FR{\wh k_1 + \ka(u)}{1-u}\,z\right) \n\\
  &\qquad = \FR{e^{-z}}{1-r^2} + \int_0^1 \di x\,\FR{(1-\chi r)\,e^{-z/x}}{\big[1 - r^2 x + \chi r(1-x)\big]^2}.
  \label{eq:u_identity}
\end{align}
Defining
\begin{align}
  \mc A(r) &\equiv \FR{r}{8\sin(2\pi\Delta)}\int_0^1 \di t\,\sqrt{t(1-t)}
  \int_0^\infty \di z\,z\,e^{-z}\,I_{\Delta-3/2}\big(r(1-t)z\big)\,I_{\Delta-3/2}(rtz) \n\\
  &= r^{2\Delta-2}\sum_{j=0}^{\infty}\mc A_j(\Delta)\,r^{2j},
  \label{eq:A_def}
\end{align}
we substitute \eqref{eq:u_identity} into \eqref{eq:I1_u_sep} and rescale $z \to xz$ in the second term, obtaining
\bge
  \label{eq:I1_int}
  \mc I_1(r,\chi) = \FR{\mc A(r)}{1-r^2} + \int_0^1 \di x\,\FR{(1-\chi r)\,x\,\mc A(rx)}{\big[1 - r^2 x + \chi r(1-x)\big]^2}.
\ede

Expanding the Bessel functions in \eqref{eq:A_def} via \eqref{eq:I_series} and integrating term by term over $z$ and $t$ evaluates every coefficient $\mc A_j(\Delta)$,
\bge
  \label{eq:bj_closed}
  \mc A_j(\Delta) = \FR{2^{-1-2\Delta-2j}\,\Gamma^2(\Delta)}{\sin(2\pi\Delta)\,\Gamma^2(\Delta-\fr{1}{2})\,(j+\Delta-\fr{1}{2})}
  \sum_{m=0}^{j}\FR{(\Delta)_{2m}\,(\Delta)_{2(j-m)}}{m!\,(j-m)!\,(\Delta-\fr{1}{2})_m\,(\Delta-\fr{1}{2})_{j-m}}.
\ede
Expanding $\mc I_{\cc}^{\mathrm{sig}}(r,\chi) = \mc I_1(r,\chi) + \mc I_1(r,-\chi)$ from \eqref{eq:I1_int} in powers of $\chi r$ and $r^2 x$ then yields the finite sum for all signal coefficients $b_{j,s}(\Delta)$,
\bge
  \label{eq:bjs_closed}
  b_{j,s}(\Delta) = 2(2j + 2s + 2\Delta + 1)\sum_{k=0}^{j-s}\FR{(j+s-k)!}{(j-s-k)!\,(2\Delta+j-s+k)_{2s+1}}\,\mc A_k(\Delta).
\ede

Specializing \eqref{eq:bjs_closed} to $j=s=0$ yields the leading coefficient $b_0(\Delta)$ \cite{Qin:2026tri},
\bge
  \label{eq:a_leading_sech}
  b_0(\Delta)
  = \FR{2^{-2\Delta}}{\sin(2\pi\Delta)}\,\FR{\Delta+\fr{1}{2}}{\Delta(\Delta-\fr{1}{2})}\,\FR{\Gamma^2(\Delta)}{\Gamma^2(\Delta-\fr{1}{2})},
\ede
and setting $j=1$ gives
\bge
  \label{eq:C1}
  b_1(\Delta,\chi) = b_0(\Delta)\left[
    \FR{\Delta(\Delta+\fr{3}{2})(\Delta+2)}{2\,(\Delta+\fr{1}{2})^2}
    + \FR{\Delta+\fr{5}{2}}{2\,(\Delta+\fr{1}{2})^2(\Delta+1)}\,\chi^2
  \right].
\ede
Because the nearest singularities of \eqref{eq:I_sig_collinear} in the complex $r$-plane lie at $r=\pm 1$, each signal series $\sum_{j=0}^{\infty} b_j(\Delta,\chi)\,r^{2j}$ converges throughout $|r|<1$.

\section{Background Series}\label{sec:background}

We now compute the background series $\mc I_{\mathrm{bg}}(r,\chi)=\sum_{n=0}^{\infty}c_n(\wt\nu,\chi)\,r^n$. In contrast to the soft region of Sec.~\ref{sec:signal}, the background arises from the hard region where all three Euclidean time coordinates $z_i$ and internal momenta $\wh p_i$ are of order one. A direct calculation in momentum space is difficult for two reasons. First, in \eqref{eq:mother_EAdS} the three time integrals over $z_1,z_2,z_3$ are coupled to the three-dimensional loop momentum $\mb q$, and momentum space obscures the full $\mathrm{EAdS}_4$ symmetry of the massive propagators. Second, on the principal series the signal starts at $r^{1\pm 2\ii\wt\nu}$, so $\mc I(r,\chi)$ is not differentiable at $r=0$ and a direct expansion of the integrand in powers of $r$ produces divergent integrals for every $n \ge 1$.

We overcome the first difficulty in Sec.~\ref{sec:pos} by transforming \eqref{eq:mother_EAdS} to $\mathrm{EAdS}_4$ position space, where the massive propagators depend only on the $\mathrm{SO}^+(1,4)$-invariant geodesic distances between the vertices. We then use spatial translations and a common coordinate rescaling to fix one vertex and integrate out the overall scale, and average the boost-breaking external legs over the $\mathrm{SO}(4)$ rotations around that vertex. This isolates all dependence on $r$ and $\chi$ in a rational function independent of the mass parameter $\wt\nu$ and reduces the loop integral to three dimensions. In Sec.~\ref{sec:shifts}, we overcome the second difficulty by promoting $\Delta_{\cc}$ to large $\Re\Delta$, which suppresses the large-distance region and pushes the non-analytic part to higher order in $r$. Expanding the rational function term by term in $r$ and analytically continuing back to the principal series then expresses every $c_n(\wt\nu,\chi)$ as a finite linear combination of three-propagator integrals.

In Secs.~\ref{sec:scalar_ibp} and \ref{sec:p01_red}, we use IBP to reduce these integrals to a set of master integrals, which evaluate to polygamma functions of $\wt{\nu}$ and a convergent polygamma series. Finally, Sec.~\ref{sec:mass_basis} summarizes the generation procedure and presents closed forms for $c_0$, $c_1$, and $c_2$, showing that every $c_n(\wt\nu,\chi)$ is an even polynomial in $\chi$ whose coefficients are rational combinations of the same functions of $\wt\nu$.

\subsection{Position-space representation}\label{sec:pos}

Starting from the $\mathrm{EAdS}_4$ integral \eqref{eq:mother_EAdS} derived in Sec.~\ref{sec:wick}, we Fourier-transform the loop momentum $\mb q$ to position coordinates $\mb x_i$. Using translation invariance with $\wh{\mb k}_1+\wh{\mb k}_2+\wh{\mb k}_3=\mb 0$ to fix $\mb x_3=\mb 0$, \eqref{eq:mother_EAdS} becomes
\begin{align}
  \mc I_{\cc}(r,\chi) ={}& -\int_{(0,\infty)^3}\prod_{i=1}^3\left(\FR{\di z_i}{z_i^2}\,e^{-\wh k_i z_i}\right) \n\\
  &\times \int_{(\mathbb{R}^3)^2}\di^3\mb x_1\,\di^3\mb x_2\,e^{\ii(\wh{\mb k}_1\cdot\mb x_1 + \wh{\mb k}_2\cdot\mb x_2)}\,
  \mc G_{\Delta_{\cc}}(Z_{12})\,\mc G_{\Delta_{\cc}}(Z_{23})\,\mc G_{\Delta_{\cc}}(Z_{31}).
  \label{eq:I_pos_raw}
\end{align}
Here each vertex is a bulk point $X_i=(z_i,\mb x_i)\in\mathrm{EAdS}_4$, and the geodesic distance $\ell_{ij}$ between $X_i$ and $X_j$ in the metric \eqref{eq:H4_def} is encoded in the $\mathrm{SO}^+(1,4)$-invariant variable
\bge
  \label{eq:Zij_def}
  Z_{ij} \equiv \cosh\ell_{ij} = \FR{z_i^2 + z_j^2 + |\mb x_i - \mb x_j|^2}{2 z_i z_j} > 1.
\ede
The position-space propagator $\mc G_{\Delta}(Z)$, defined by $\int\di^3\mb x\,e^{-\ii\mb p\cdot\mb x}\mc G_{\Delta}(Z) = G_{\Delta}^{\mathrm{EAdS}}(p;z_1,z_2)$, reads
\begin{align}
  \mc G_{\Delta}(Z) &= -\FR{Q'_{\Delta-2}(Z)}{4\pi^2} \n\\
  &= \FR{\Gamma(\Delta)}{2^{\Delta+1}\pi^{3/2}\Gamma(\Delta-\fr{1}{2})}\,
     Z^{-\Delta}\, {}_2\mathrm{F}_1\!\left[\bgm \fr{\Delta}{2},\; \fr{\Delta+1}{2} \\ \Delta-\fr{1}{2} \edm \middle| Z^{-2}\right],
  \label{eq:G_pos_Q}
\end{align}
where $Q_\alpha(Z)$ is the Legendre function of the second kind \eqref{eq:Q_def} with $Q'_\alpha(Z)=\pd_Z Q_\alpha(Z)$, and ${}_2\mathrm{F}_1$ is the Gauss hypergeometric function \eqref{eq:2F1_def}.

Because each $Z_{ij}$ is invariant under a common rescaling of all coordinates, we can fix the third vertex at $X_3=(1,\mb 0)$ and integrate out $z_3$. At fixed $z_3$, we rescale $z_{1,2}\to z_3 z_{1,2}$ and $\mb x_{1,2}\to z_3\mb x_{1,2}$. This sets $X_3=(1,\mb 0)$ in $Z_{12},Z_{23},Z_{31}$ and turns the measure in \eqref{eq:I_pos_raw} into $z_3^2\,\di z_3\,z_1^2 z_2^2\,\di^4 X_1\,\di^4 X_2$. Integrating over $z_3$ then reduces \eqref{eq:I_pos_raw} to an integral over $X_1$ and $X_2$:
\begin{align}
  \mc I_{\cc}(r,\chi) ={}& -\int_{(\mathrm{EAdS}_4)^2}\di^4 X_1\,\di^4 X_2\,
  \mc G_{\Delta_{\cc}}(Z_{12})\,\mc G_{\Delta_{\cc}}(Z_{23})\,\mc G_{\Delta_{\cc}}(Z_{31}) \n\\
  &\times \FR{2 z_1^2 z_2^2}{\big[\wh k_1 z_1 + \wh k_2 z_2 + \wh k_3 - \ii(\wh{\mb k}_1\cdot\mb x_1 + \wh{\mb k}_2\cdot\mb x_2)\big]^3}.
  \label{eq:I_pos_8d}
\end{align}
With $X_3=(1,\mb 0)$ fixed, the stabilizer of $X_3$ inside the $\mathrm{EAdS}_4$ isometry group $\mathrm{SO}^+(1,4)$ is the rotation group $\mathrm{SO}(4)$ around $X_3$, which moves $X_1$ and $X_2$ rigidly while preserving the distances $Z_{12},Z_{23},Z_{31}$. Both the volume measure $\di^4 X_1\,\di^4 X_2$ and the propagators $\mc G_{\Delta_{\cc}}(Z_{ij})$ are $\mathrm{SO}(4)$-invariant, whereas the rational factor on the second line in \eqref{eq:I_pos_8d} breaks $\mathrm{SO}(4)$ through its dependence on the Poincar\'e coordinates $z_{1,2}$ and $\mb x_{1,2}$. Replacing that factor by its $\mathrm{SO}(4)$ average at fixed $Z_{12},Z_{23},Z_{31}$, derived in App.~\ref{app:pos_kernel}, gives the rational function
\bge
  \label{eq:rational_function}
  \left\la\FR{2 z_1^2 z_2^2}{\big[\wh k_1 z_1 + \wh k_2 z_2 + \wh k_3 - \ii(\wh{\mb k}_1\cdot\mb x_1 + \wh{\mb k}_2\cdot\mb x_2)\big]^3}\right\ra_{\mathrm{SO}(4)}
  = 4\sum_{i=1}^3 \FR{\wh k_i}{D(\wh k)\,d_i(\wh k)},
\ede
where
\begin{align}
  D(\wh k) &= \wh k_1^2 + \wh k_2^2 + \wh k_3^2 + 2\big(Z_{12}\,\wh k_1\wh k_2 + Z_{23}\,\wh k_2\wh k_3 + Z_{31}\,\wh k_3\wh k_1\big), \n\\
  d_3(\wh k) &= (1+Z_{12})(\wh k_1+\wh k_2)^2 + 2(Z_{31}+Z_{23})\,\wh k_3(\wh k_1+\wh k_2) + (1+2Z_{31}Z_{23}-Z_{12})\,\wh k_3^2,
  \label{eq:D_di}
\end{align}
with $d_1(\wh k)$ and $d_2(\wh k)$ obtained by exchanging $3\leftrightarrow 1$ and $3\leftrightarrow 2$.

We introduce the shifted variables
\bge
  \label{eq:xi_def}
  \xi_1 \equiv 1 + Z_{23}, \qquad \xi_2 \equiv 1 + Z_{31}, \qquad \xi_3 \equiv 1 + Z_{12}, \qquad \xi_i > 2.
\ede
We substitute \eqref{eq:rational_function} into \eqref{eq:I_pos_8d} and sum over $\cc=\pm 1$. Integrating out the angular directions of $X_1$ and $X_2$ at fixed $\xi_1,\xi_2,\xi_3$ with the Jacobian $8\pi^3\sqrt{G}$ derived in App.~\ref{app:pos_kernel} then gives
\begin{align}
  \mc I(r,\chi) &= -4\sum_{\cc=\pm 1}\int_{(\mathrm{EAdS}_4)^2}\di^4 X_1\,\di^4 X_2\,
  \mc G_{\Delta_{\cc}}(Z_{12})\,\mc G_{\Delta_{\cc}}(Z_{23})\,\mc G_{\Delta_{\cc}}(Z_{31})
  \sum_{i=1}^3 \FR{\wh k_i}{D(\wh k)\,d_i(\wh k)} \label{eq:F_I_pos} \\
  &= -32\pi^3\sum_{\cc=\pm 1}\iiint_{G>0}\di\xi_1\,\di\xi_2\,\di\xi_3\,\sqrt{G(\xi_1,\xi_2,\xi_3)}\,
  \left[\prod_{i=1}^3 \mc G_{\Delta_{\cc}}(\xi_i - 1)\right]
  \sum_{i=1}^3 \FR{\wh k_i}{D(\wh k)\,d_i(\wh k)},
  \label{eq:F_I_gram}
\end{align}
where $G$ is the Gram determinant
\bge
  \label{eq:G_gram}
  G(\xi_1,\xi_2,\xi_3) \equiv 2\xi_1\xi_2\xi_3 - (\xi_1+\xi_2+\xi_3-2)^2.
\ede
All dependence on $r$ and $\chi$ sits inside the rational function \eqref{eq:rational_function}, while all dependence on $\wt\nu$ sits inside the propagators $\mc G_{\Delta_{\cc}}(\xi_i-1)$.

\subsection{Hard-region expansion}\label{sec:shifts}

We obtain the background series $\mc I_{\mathrm{bg}}(r,\chi)=\sum_{n=0}^{\infty}c_n(\wt\nu,\chi)\,r^n$ by expanding the rational function \eqref{eq:rational_function} in \eqref{eq:F_I_gram} in powers of $r$. Writing
\bge
  \label{eq:fn_def}
  \sum_{i=1}^3 \FR{\wh k_i}{D(\wh k)\,d_i(\wh k)} = \sum_{n=0}^{\infty} f_n(\xi_1,\xi_2,\xi_3;\chi)\,r^n,
\ede
we substitute $(\wh k_1,\wh k_2,\wh k_3)=(\fr{1+\chi r}{2},\fr{1-\chi r}{2},r)$ and \eqref{eq:xi_def} into \eqref{eq:D_di} so that each denominator becomes a quadratic polynomial in $r$:
\begin{align}
  D(\wh k) &= \FR{\xi_3}{2} + (\xi_1+\xi_2-2)\,r
  + \left[1 + (\xi_2-\xi_1)\,\chi + \FR{2-\xi_3}{2}\,\chi^2\right]r^2, \n\\
  d_1(\wh k) &= \FR{\xi_2\xi_3}{2}
  + \Big[\xi_1+\xi_2+\xi_3-2 + \big((\xi_2-1)(\xi_3-1)-\xi_1+1\big)\,\chi\Big]\,r \n\\
  &\quad + \left[\xi_1 + (\xi_2+\xi_3-\xi_1-2)\,\chi + \FR{(\xi_2-2)(\xi_3-2)}{2}\,\chi^2\right]r^2, \n\\
  d_3(\wh k) &= \xi_3 + 2(\xi_1+\xi_2-2)\,r + \big(2\xi_1\xi_2 - 2\xi_1 - 2\xi_2 - \xi_3 + 4\big)\,r^2,
  \label{eq:D_di_rchi}
\end{align}
with $d_2(\wh k) = d_1(\wh k)\big|_{\chi\to -\chi,\,\xi_1\leftrightarrow\xi_2}$.

At $r=0$, all denominators reduce to monomials in $\xi_i$: $D|_{r=0}=\fr{1}{2}\xi_3$, $d_1|_{r=0}=\fr{1}{2}\xi_2\xi_3$, $d_2|_{r=0}=\fr{1}{2}\xi_1\xi_3$, and $d_3|_{r=0}=\xi_3$. Expanding each fraction $\wh k_i/[D(\wh k)d_i(\wh k)]$ directly in powers of $r$ therefore divides only by powers of $\xi_2\xi_3$ for $i=1$, $\xi_1\xi_3$ for $i=2$, and $\xi_3$ for $i=3$. Consequently, every $f_n(\xi_1,\xi_2,\xi_3;\chi)$ is a Laurent polynomial in $\xi_1,\xi_2,\xi_3$ whose every monomial $\xi_1^{-a_1}\xi_2^{-a_2}\xi_3^{-a_3}$ has at least one non-positive index $a_i\le 0$, for example $f_0 = 2/(\xi_2\xi_3^2) + 2/(\xi_1\xi_3^2)$.

Under the exchange of vertices $1$ and $2$, we have $\chi\to -\chi$ and $\xi_1\leftrightarrow\xi_2$. Every odd power of $\chi$ in $f_n$ is therefore antisymmetric under $\xi_1\leftrightarrow\xi_2$ and vanishes upon integration in \eqref{eq:F_I_gram}. Since $\chi$ enters only through $\chi r$, $c_n(\wt\nu,\chi)$ is an even polynomial in $\chi$ of degree at most $2\lfloor n/2\rfloor$.

We now show that the expansion \eqref{eq:fn_def} in powers of $r$ automatically drops the signal part and gives the background series upon interchanging the order of summation and integration. On the principal series $\Delta_{\cc}=\fr{3}{2}+\ii\cc\wt\nu$, the sum in \eqref{eq:fn_def} cannot be exchanged directly with the integral \eqref{eq:F_I_gram}, because the series diverges for $\xi_1,\xi_2\gtrsim 1/r$ and integrating $f_n$ term by term diverges for $n\ge 1$. Instead, we promote $\Delta_{\cc}$ in one branch of \eqref{eq:F_I_gram} to a complex dimension $\Delta$ and denote the branch integral by $\mc I_\Delta(r,\chi)$, so that $\mc I(r,\chi)=\sum_{\cc=\pm 1}\mc I_{\Delta_{\cc}}(r,\chi)$. For $\Re\Delta>\fr{1}{2}$ and $2\Delta\notin\mathbb{Z}$, $\mc I_\Delta(r,\chi)$ splits as $r\to 0$ into an integer-power series in $r$ and a non-analytic $r^{2\Delta-2}$ part.

We fix any integer $n\ge 0$, write the rational function \eqref{eq:rational_function} as the partial sum $\sum_{m=0}^n f_m r^m$ of \eqref{eq:fn_def} plus a remainder, and substitute it into $\mc I_\Delta(r,\chi)$. As proved in App.~\ref{app:hard_conv}, when $\Re\Delta>n+4$, the large-$\xi$ falloff $\mc G_\Delta(\xi-1)\sim\xi^{-\Delta}$ makes the integral of every monomial in $f_m$ for $0\le m\le n$ finite and keeps the integrated remainder of order $\order{r^{n+1}}$, so we have
\bge
  \label{eq:I_Delta_trunc}
  \mc I_\Delta(r,\chi) = \sum_{m=0}^{n} \mc C_m(\Delta,\chi)\,r^m + \order{r^{n+1}}, \qquad \Re\Delta > n+4,
\ede
where each coefficient is the finite linear combination
\bge
  \label{eq:Cm_def}
  \mc C_m(\Delta,\chi) \equiv -\FR{1}{2\pi^2}\,f_m(\xi_1,\xi_2,\xi_3;\chi)\Big|_{\xi_1^{-a_1}\xi_2^{-a_2}\xi_3^{-a_3}\,\mapsto\, \mc S_{a_1,a_2,a_3}(\Delta)}
\ede
built from the integrals
\begin{align}
  \mc S_{a_1,a_2,a_3}(\Delta)
  &\equiv 8\pi^2\int_{(\mathrm{EAdS}_4)^2}\di^4 X_1\,\di^4 X_2\,
  \prod_{i=1}^3 \xi_i^{-a_i}\,\mc G_{\Delta}(\xi_i - 1) \n\\
  &= 64\pi^5 \iiint_{G>0}\di\xi_1\,\di\xi_2\,\di\xi_3\,\sqrt{G(\xi_1,\xi_2,\xi_3)}\,
  \prod_{i=1}^3 \xi_i^{-a_i}\,\mc G_{\Delta}(\xi_i - 1).
  \label{eq:S_def}
\end{align}
For $\Re\Delta>n+4$ and $2\Delta\notin\mathbb{Z}$, we have $2\Re\Delta-2>n$, which places the non-analytic $r^{2\Delta-2}$ part inside the $\order{r^{n+1}}$ remainder. We can therefore match the two expansions and identify $\mc C_m(\Delta,\chi)$ with the $r^m$ coefficient of the integer-power series for every $0\le m\le n$.

We now continue these equalities back to $\Delta=\Delta_{\cc}=\fr{3}{2}+\ii\cc\wt\nu$ along $\Im\Delta=\cc\wt\nu\neq 0$. Along this line, every $\mc S_{a_1,a_2,a_3}(\Delta)$ constructed in Secs.~\ref{sec:scalar_ibp} and \ref{sec:p01_red} is analytic, and the exponents $2\Delta-2+2j$ in the non-analytic part keep nonzero imaginary part $2\cc\wt\nu$ and never meet an integer. As $\Re\Delta$ decreases to $\fr{3}{2}$, only the $r^{2\Delta-2}$ part emerges from the $\order{r^{n+1}}$ remainder, and it contributes solely to the signal $\mc I_{\cc}^{\mathrm{sig}}(r,\chi)$ of Sec.~\ref{sec:signal}. Because $n\ge 0$ is arbitrary, the integer-power series of $\mc I_{\Delta_{\cc}}(r,\chi)$ is $\sum_{n=0}^{\infty}\mc C_n(\Delta_{\cc},\chi)\,r^n$, which is exactly the background contribution of branch $\cc$. Summing over $\cc=\pm 1$ in $\mc I(r,\chi)=\sum_{\cc=\pm 1}\mc I_{\Delta_{\cc}}(r,\chi)$ and comparing with \eqref{eq:main_expansion} yields every background coefficient:
\bge
  \label{eq:cn_unified}
  c_n(\wt\nu,\chi) = \sum_{\cc=\pm 1}\mc C_n(\Delta_{\cc},\chi) = -\FR{1}{2\pi^2}\sum_{\cc=\pm 1}\;
  f_n(\xi_1,\xi_2,\xi_3;\chi)\Big|_{\xi_1^{-a_1}\xi_2^{-a_2}\xi_3^{-a_3}\,\mapsto\, \mc S_{a_1,a_2,a_3}(\Delta_{\cc})}.
\ede
Because $\mc S_{a_1,a_2,a_3}(\Delta)$ is symmetric under permutations of its indices and every term in $f_n$ has at least one non-positive index $a_i\le 0$, we place the largest non-positive index first as $-p\le 0$ and order the remaining two as $a\le b$. Every integral entering $c_n(\wt\nu,\chi)$ then takes the form $\mc S_{-p,a,b}(\Delta)$ with
\bge
  \label{eq:fn_canonical_range}
  0 \le p \le n, \qquad
  p+1-n \le a \le -p \quad\text{or}\quad 1 \le a \le n+1, \qquad
  \max(a,\, p+2) \le b \le n+2,
\ede
as proved in App.~\ref{app:hard_conv}. Evaluating \eqref{eq:cn_unified} at $n=0$ and $n=1$ gives
\begin{align}
  c_0(\wt\nu) &= -\FR{2}{\pi^2}\sum_{\cc=\pm 1} \mc S_{0,1,2}(\Delta_{\cc}), \n\\
  c_1(\wt\nu) &= \FR{1}{\pi^2}\sum_{\cc=\pm 1}\Big[4\,\mc S_{-1,1,3}(\Delta_{\cc}) + 4\,\mc S_{-1,2,3}(\Delta_{\cc}) - \mc S_{0,0,2}(\Delta_{\cc}) + 4\,\mc S_{0,0,3}(\Delta_{\cc}) \n\\
  &\qquad\qquad\; - 4\,\mc S_{0,1,3}(\Delta_{\cc}) + 4\,\mc S_{0,2,2}(\Delta_{\cc}) - 8\,\mc S_{0,2,3}(\Delta_{\cc})\Big].
  \label{eq:c0_c1_explicit}
\end{align}
Thus, we reduce all background coefficients to linear combinations of the three-dimensional integrals $\mc S_{-p,a,b}(\Delta)$.

\subsection{Reduction of integrals with \texorpdfstring{$p\ge 2$}{p >= 2}}\label{sec:scalar_ibp}

We now reduce every integral $\mc S_{-p,a,b}(\Delta)$ in \eqref{eq:fn_canonical_range} with $p\ge 2$ to integrals with $p\in\{0,1\}$, by integrating by parts with the Klein--Gordon equation. In terms of $\xi$, the radial Klein--Gordon equation away from the coincident point $\xi=2$ reads
\bge
  \label{eq:KG_xi}
  \mc L_{\xi,\Delta}\,\mc G_\Delta(\xi-1) = 0, \qquad
  \mc L_{\xi,\Delta} \equiv -\xi(\xi-2)\pd_\xi^2 - 4(\xi-1)\pd_\xi + \Delta(\Delta-3),
\ede
while including $\xi_1=2$ yields $\mc L_{\xi_1,\Delta}\,\mc G_\Delta(\xi_1-1)=\delta^{(4)}(X_2,X_3)$.

On the domain $G>0$ we have $\xi_i>2$, so \eqref{eq:KG_xi} gives $\mc L_{\xi_i,\Delta}\big(\prod_{m=1}^3\mc G_\Delta(\xi_m-1)\big)=0$ for each $i\in\{1,2,3\}$. For integers $p,a,b$, we set $h \equiv G\,\xi_1^{p-2}\xi_2^{-a}\xi_3^{-b}$. Because $\sqrt{G}\,h$ scales as $G^{3/2}$, all boundary terms on $G=0$ vanish, so multiplying by $\sqrt{G}\,h$ and integrating by parts in $\xi_i$ over $G>0$ gives
\begin{align}
  0 &= \iiint_{G>0}\di\xi_1\,\di\xi_2\,\di\xi_3\,\sqrt{G}\,h\,\mc L_{\xi_i,\Delta}\!\left(\prod_{m=1}^3 \mc G_\Delta(\xi_m-1)\right) \n\\
    &= \iiint_{G>0}\di\xi_1\,\di\xi_2\,\di\xi_3\,\big[\mc L_{\xi_i,\Delta}^\dagger(\sqrt{G}\,h)\big]\,\prod_{m=1}^3 \mc G_\Delta(\xi_m-1), \qquad i\in\{1,2,3\},
  \label{eq:master_ibp}
\end{align}
where the first-derivative terms cancel, leaving
\bge
  \label{eq:Ldag}
  \mc L_{\xi,\Delta}^\dagger \equiv -\xi(\xi-2)\,\pd_\xi^2 + (\Delta-1)(\Delta-2).
\ede
Here $\Re\Delta$ is taken sufficiently large for convergence, and the resulting relation extends by analytic continuation.

We subtract the $i=3$ equation from the $i=1$ equation in \eqref{eq:master_ibp} to cancel the $\Delta$-dependent term and obtain the recursion relation $E(p,a,b)=0$, where
\begin{align}
  E(p,a,b) \equiv{}& \Bigg\{\xi_1^{p-2}\xi_2^{-a}\xi_3^{-b}\bigg[\Big(p(p-2)\,\FR{\xi_1-2}{\xi_1} - b(b-2)\,\FR{\xi_3-2}{\xi_3}\Big)\,G \n\\
  &\quad + 3\,\FR{\xi_1-2}{\xi_1}\big[(p-2)(\xi_2+\xi_3-2)^2 - p\,\xi_1^2\big] \n\\
  &\quad - 3\,\FR{\xi_3-2}{\xi_3}\big[(b-2)\,\xi_3^2 - b(\xi_1+\xi_2-2)^2\big]\bigg]\Bigg\}_{\xi_1^{-a_1}\xi_2^{-a_2}\xi_3^{-a_3}\,\mapsto\, \mc S_{a_1,a_2,a_3}(\Delta)}.
  \label{eq:diff_rec}
\end{align}
In $E(p,a,b-1)=0$, the powers of $\xi_1$ run from $\xi_1^{p-3}$ to $\xi_1^p$, and the $\xi_1^{p-3}$ terms carry the factor $(p-2)(p-3)$. For every $p\ge 2$, all nonzero terms therefore carry $\xi_1^{p'}$ with $\max(0,p-3)\le p'\le p$, and the $\xi_1^p$ terms give
\begin{align}
  &(b-p-1)(b+p)\,\mc S_{-p,a,b-1} - 2(b-1)b\,\mc S_{-p,a,b} \n\\
  &\quad + \big(\text{terms with } \max(0,p-3)\le p'\le p-1\big) = 0.
  \label{eq:diff_lead_main}
\end{align}
Because $-2(b-1)b\neq 0$ for $b\ge p+1$, solving \eqref{eq:diff_lead_main} for $\mc S_{-p,a,b}$ lowers $b$ by $1$ at fixed $a$. At $b=p+1$, the coefficient $b-p-1$ of $\mc S_{-p,a,p}$ vanishes, so \eqref{eq:diff_lead_main} expresses $\mc S_{-p,a,p+1}$ directly in terms of integrals with $p'<p$. Writing $\longrightarrow$ for recursive reduction and $\{\mc S_{-p',a',b'}\}_{0\le p'<p}$ for the collection of integrals with $\max(0,p-3)\le p'\le p-1$ produced by \eqref{eq:diff_lead_main}, we have
\begin{align}
  b \ge p+2&:\qquad \mc S_{-p,a,b} \longrightarrow \mc S_{-p,a,p+1},\;\{\mc S_{-p',a',b'}\}_{0\le p'<p}, \n\\
  b = p+1&:\qquad \mc S_{-p,a,p+1} \longrightarrow \{\mc S_{-p',a',b'}\}_{0\le p'<p}.
  \label{eq:p2_red_arrows}
\end{align}
Repeating this reduction from $p=n$ down to $p=2$ reduces every integral in \eqref{eq:fn_canonical_range} with $p\ge 2$ to integrals with $p\in\{0,1\}$. As verified in App.~\ref{app:C1}, the resulting integrals lie in the index ranges
\begin{alignat}{2}
  p = 0&:\qquad 1-n \le a \le n+1, &&\qquad \max(a,\,1) \le b \le n+2, \n\\
  p = 1&:\qquad 2-n \le a \le -1 \quad\text{or}\quad 1 \le a \le n+1, &&\qquad \max(a,\,2) \le b \le n+2.
  \label{eq:p01_ranges}
\end{alignat}

\subsection{Reduction of integrals with \texorpdfstring{$p=0,1$}{p = 0, 1}}\label{sec:p01_red}

In \eqref{eq:S_def}, $\mc S_{0,a,b}$ carries no power of $\xi_1$ on the propagator $\mc G_\Delta(\xi_1-1)$ between $X_2$ and $X_3$, whereas $\mc S_{-1,a,b}$ carries a single factor $\xi_1\,\mc G_\Delta(\xi_1-1)$. From the Legendre recurrence \eqref{eq:Q_rec_3term} at $\nu=\Delta-2$ and $\mc G_\Delta(\xi-1)=-Q'_{\Delta-2}(\xi-1)/(4\pi^2)$, we have
\bge
  \label{eq:dim_shift}
  \xi\,\mc G_\Delta(\xi-1) = \mc G_\Delta(\xi-1) + \FR{\Delta-2}{2\Delta-3}\,\mc G_{\Delta+1}(\xi-1) + \FR{\Delta-1}{2\Delta-3}\,\mc G_{\Delta-1}(\xi-1).
\ede
Both $p=0$ and $p=1$ therefore reduce to integrals of the form
\bge
  8\pi^2\int_{\mathrm{EAdS}_4} \di^4 X_1\,\xi_2^{-a}\mc G_\Delta(\xi_2-1)\int_{\mathrm{EAdS}_4} \di^4 X_2\,\mc G_{\Delta+s}(\xi_1-1)\,\xi_3^{-b}\mc G_\Delta(\xi_3-1), \qquad s\in\{0,+1,-1\}.
\ede
Here $\mc G_{\Delta+s}(\xi_1-1)$ is the Green's function of $\mc L_{\xi,\Delta+s}$, and the source $\xi_3^{-b}\mc G_\Delta(\xi_3-1)$ depends only on the geodesic distance from $X_1$. By $\mathrm{EAdS}_4$ invariance, the $X_2$ integral depends only on $\xi_2$ and equals $\mc L_{\xi_2,\Delta+s}^{-1}\big[\xi_2^{-b}\mc G_\Delta(\xi_2-1)\big]$. This solution is fixed uniquely by decay at infinity and the absence of a $(\xi_2-2)^{-1}$ pole at $\xi_2=2$. We set $g(\xi)\equiv Q_{\Delta-2}(\xi-1)$, so that $\mc G_\Delta(\xi-1)=-g'(\xi)/(4\pi^2)$ by \eqref{eq:G_pos_Q}. In geodesic polar coordinates around $X_3$ with radial measure $2\pi^2\xi_2(\xi_2-2)\,\di\xi_2$, the $X_1$ integral reduces to the one-dimensional integral
\bge
  \label{eq:p0_pairing}
  \mc S_{0,a,b}^{(s)} \equiv \int_2^\infty \di\xi\,\xi(\xi-2)\,\FR{g'(\xi)}{\xi^a}\,\mc L_{\xi,\Delta+s}^{-1}\!\left(\FR{g'(\xi)}{\xi^b}\right), \qquad s\in\{0,+1,-1\},
\ede
which are symmetric in $a$ and $b$ since $\mc L_{\xi,\Delta+s}$ is self-adjoint with respect to $\xi(\xi-2)\,\di\xi$. By \eqref{eq:dim_shift}, the $p=0$ and $p=1$ integrals read
\bge
  \label{eq:p01_from_s}
  \mc S_{0,a,b} = \mc S_{0,a,b}^{(0)}, \qquad
  \mc S_{-1,a,b} = \mc S_{0,a,b}^{(0)} + \FR{\Delta-2}{2\Delta-3}\,\mc S_{0,a,b}^{(+1)} + \FR{\Delta-1}{2\Delta-3}\,\mc S_{0,a,b}^{(-1)}.
\ede

At $s=0$ and $a=1$, applying $\mc L_{\xi,\Delta}$ to $g(\xi)/\xi$ and using Legendre's equation \eqref{eq:Q_ode} for $g(\xi)$ gives
\bge
  \label{eq:L_q_over_xi}
  \mc L_{\xi,\Delta}\!\left(\FR{g(\xi)}{\xi}\right) = -2\,\FR{g'(\xi)}{\xi}
  \quad\Longrightarrow\quad
  \mc L_{\xi,\Delta}^{-1}\!\left(\FR{g'(\xi)}{\xi}\right) = -\FR{g(\xi)}{2\xi},
\ede
because $g(\xi)/\xi$ diverges only logarithmically as $\xi\to 2^+$ by \eqref{eq:Q_near_1} and decays as $\xi^{-\Delta}$ at infinity by \eqref{eq:Q_def}. Substituting \eqref{eq:L_q_over_xi} into \eqref{eq:p0_pairing} and integrating by parts gives
\bge
  \label{eq:S01b_exact}
  \mc S_{0,1,b}^{(0)} = \FR{1-b}{4}\,\mc M_b + \FR{b}{2}\,\mc M_{b+1}, \qquad
  \mc M_k \equiv \int_2^\infty \FR{g(\xi)^2}{\xi^k}\,\di\xi.
\ede
By \eqref{eq:Q_quad_ints} at $\nu=\Delta-2$, every integral $\mc M_k$ is determined from
\bge
  \label{eq:M0_M1_main}
  \mc M_0 = \FR{\psi^{(1)}(\Delta-1)}{2\Delta-3}, \qquad
  \mc M_1 = -\FR{1}{4}\,\psi^{(2)}(\Delta-1),
\ede
through the recursion derived in App.~\ref{app:C2},
\begin{align}
  &(k-1)\big[(k-1)^2-(2\Delta-3)^2\big]\,\mc M_{k-1} \n\\
  &\quad - 2(2k-1)\big[k(k-1)-2(\Delta-1)(\Delta-2)\big]\,\mc M_k + 4k^3\,\mc M_{k+1} = 2^{1-k}.
  \label{eq:Mk_rec_main}
\end{align}
At $k=1$, the coefficient of $\mc M_0$ vanishes, so $\mc M_2$ depends only on $\mc M_1$. Since $4k^3\neq 0$ for $k\ge 1$, \eqref{eq:Mk_rec_main} determines all $\mc M_k$ with $k\ge 2$ from $\mc M_1$. At $k=0$, the coefficient $4k^3$ of $\mc M_1$ vanishes, so $\mc M_{-1}$ depends only on $\mc M_0$. Since the coefficient of $\mc M_{k-1}$ is nonzero for $k\le 0$, \eqref{eq:Mk_rec_main} determines all $\mc M_k$ with $k\le -1$ from $\mc M_0$.

For general $a$, the integrals $\mc S_{0,a,b}^{(s)}$ in \eqref{eq:p0_pairing} obey the recursion derived in App.~\ref{app:C2},
\begin{align}
  &\alpha_k^{(s)}\,\mc S_{0,k-1,b}^{(s)} + \beta_k^{(s)}\,\mc S_{0,k,b}^{(s)} + \gamma_k^{(s)}\,\mc S_{0,k+1,b}^{(s)} \n\\
  &\quad = \big[s(2\Delta+s-3)-(k-1)(k-2)\big]\,\mc N_{k+b-1} + 2(k-1)^2\,\mc N_{k+b} \n\\
  &\qquad + 4(\Delta-1)(\Delta-2)(k-1)\,\mc S_{0,1,k+b-1}^{(0)} \n\\
  &\qquad + 2^{1-k}\big[s(2\Delta+s-3)+k-1\big]\Big[(2s^2-1)\,\mc N_b - s^2\,\mc N_{b-1} + s(2\Delta+s-3)\,\mc S_{0,1,b-1}^{(0)}\Big],
  \label{eq:p0_rec_main}
\end{align}
where
\begin{align}
  \alpha_k^{(s)} &\equiv (k-1-s)(k-1+s)\big[(k-1)^2-(2\Delta+s-3)^2\big], \n\\
  \beta_k^{(s)} &\equiv -2(k-1)(2k-1)\big[k(k-1)-2(\Delta-1)(\Delta-2)-s(2\Delta+s-3)\big], \n\\
  \gamma_k^{(s)} &\equiv 4k(k-1)^2(k+1),
  \label{eq:alpha_beta_gamma}
\end{align}
and
\bge
  \label{eq:Nk_def_main}
  \mc N_k \equiv \left[\FR{k(k-1)}{2} - (\Delta-1)(\Delta-2)\right]\mc M_k - k^2\,\mc M_{k+1}.
\ede

Because every $\mc S_{0,1,m}^{(0)}$ in \eqref{eq:S01b_exact} and every $\mc N_m$ in \eqref{eq:Nk_def_main} is already determined by $\mc M_0$ and $\mc M_1$, the entire right-hand side of \eqref{eq:p0_rec_main} is known.

For $s=0$, $\gamma_k^{(0)}\neq 0$ for $k\ge 2$, so \eqref{eq:p0_rec_main} reduces $a\ge 3$ to $\mc S_{0,1,b}^{(0)}$ and $\mc S_{0,2,b}^{(0)}$. At $k=0$, $\gamma_0^{(0)}=0$ removes $\mc S_{0,1,b}^{(0)}$ from \eqref{eq:p0_rec_main}, so $\mc S_{0,-1,b}^{(0)}$ depends only on $\mc S_{0,0,b}^{(0)}$. Since $\alpha_k^{(0)}\neq 0$ for $k\le 0$, \eqref{eq:p0_rec_main} reduces $a\le -1$ to $\mc S_{0,0,b}^{(0)}$ alone:
\begin{subequations}
\label{eq:p0_red}
\begin{align}
  a \ge 3&:\qquad \mc S_{0,a,b}^{(0)} \longrightarrow \mc S_{0,1,b}^{(0)},\;\mc S_{0,2,b}^{(0)}, \label{eq:p0_red_pos} \\
  a \le -1&:\qquad \mc S_{0,a,b}^{(0)} \longrightarrow \mc S_{0,0,b}^{(0)}. \label{eq:p0_red_neg}
\end{align}
\end{subequations}
Applying \eqref{eq:p0_red} reduces $a$ to $\{0,1,2\}$. Since $b\ge 1$ in \eqref{eq:p01_ranges} and every integral with $a=1$ or $b=1$ is given by \eqref{eq:S01b_exact} and symmetry, only $\mc S_{0,0,b}^{(0)}$ and $\mc S_{0,2,b}^{(0)}$ with $b\ge 2$ remain. For $b\ge 3$, exchanging the last two indices and applying \eqref{eq:p0_red_pos} gives
\begin{align}
  \mc S_{0,0,b}^{(0)} &= \mc S_{0,b,0}^{(0)} \longrightarrow \mc S_{0,1,0}^{(0)},\;\mc S_{0,2,0}^{(0)}, \n\\
  \mc S_{0,2,b}^{(0)} &= \mc S_{0,b,2}^{(0)} \longrightarrow \mc S_{0,1,2}^{(0)},\;\mc S_{0,2,2}^{(0)}.
\end{align}
Since $\mc S_{0,1,0}^{(0)}$ and $\mc S_{0,1,2}^{(0)}$ are known from \eqref{eq:S01b_exact}, only $\mc S_{0,0,2}^{(0)}=\mc S_{0,2,0}^{(0)}$ and $\mc S_{0,2,2}^{(0)}$ remain.

For $s=\pm 1$, $\alpha_2^{(s)}=0$ removes $\mc S_{0,1,b}^{(s)}$ from \eqref{eq:p0_rec_main} at $k=2$, so $\mc S_{0,3,b}^{(s)}$ depends only on $\mc S_{0,2,b}^{(s)}$. Since $\gamma_k^{(s)}\neq 0$ for $k\ge 2$, \eqref{eq:p0_rec_main} reduces $a\ge 3$ to $\mc S_{0,2,b}^{(s)}$ alone. Likewise, $\gamma_{-1}^{(s)}=0$ removes $\mc S_{0,0,b}^{(s)}$ at $k=-1$, so $\mc S_{0,-2,b}^{(s)}$ depends only on $\mc S_{0,-1,b}^{(s)}$. Since $\alpha_k^{(s)}\neq 0$ for $k\le -1$, \eqref{eq:p0_rec_main} reduces $a\le -2$ to $\mc S_{0,-1,b}^{(s)}$ alone:
\begin{subequations}
\label{eq:p1_red}
\begin{align}
  a \ge 3&:\qquad \mc S_{0,a,b}^{(s)} \longrightarrow \mc S_{0,2,b}^{(s)}, \label{eq:p1_red_pos} \\
  a \le -2&:\qquad \mc S_{0,a,b}^{(s)} \longrightarrow \mc S_{0,-1,b}^{(s)}. \label{eq:p1_red_neg}
\end{align}
\end{subequations}
By \eqref{eq:p01_from_s}, $\mc S_{0,a,b}^{(\pm 1)}$ enters only at $p=1$, where \eqref{eq:p01_ranges} gives $b\ge 2$ and $a\neq 0$. The recursion \eqref{eq:p1_red} therefore reduces $a$ to $\{-1,1,2\}$. For $b\ge 3$, we exchange the last two indices and apply \eqref{eq:p1_red_pos} to obtain
\begin{align}
  \mc S_{0,-1,b}^{(s)} &= \mc S_{0,b,-1}^{(s)} \longrightarrow \mc S_{0,2,-1}^{(s)}, \n\\
  \mc S_{0,1,b}^{(s)} &= \mc S_{0,b,1}^{(s)} \longrightarrow \mc S_{0,2,1}^{(s)}, \n\\
  \mc S_{0,2,b}^{(s)} &= \mc S_{0,b,2}^{(s)} \longrightarrow \mc S_{0,2,2}^{(s)}.
\end{align}
Since $\mc S_{0,2,a}^{(s)}=\mc S_{0,a,2}^{(s)}$, only $\mc S_{0,-1,2}^{(s)}$, $\mc S_{0,1,2}^{(s)}$, and $\mc S_{0,2,2}^{(s)}$ remain.

These remaining master integrals are evaluated in App.~\ref{app:C3}. For $s=0$,
\begin{align}
  \mc S_{0,0,2}^{(0)} &= -\FR{1}{16} + \FR{1}{8}\,\mc M_0 + \FR{(\Delta-1)(\Delta-2)}{2}\,\mc M_1 - \FR{(\Delta-1)^2(\Delta-2)^2}{16(2\Delta-3)}\,\psi^{(3)}(\Delta-1), \n\\
  \mc S_{0,2,2}^{(0)} &= \FR{(3\Delta^2-9\Delta+4)(30\Delta^2-90\Delta+53)}{768} + \FR{(\Delta-1)^3(\Delta-2)^3}{384}\,\psi^{(4)}(\Delta-1) \n\\
  &\quad - \FR{(\Delta-1)(\Delta-2)(15\Delta^4-90\Delta^3+187\Delta^2-156\Delta+40)}{32}\,\mc M_1.
  \label{eq:p0_seeds}
\end{align}
For $s=+1$,
\begin{align}
  \mc S_{0,-1,2}^{(+1)} &= \FR{4\Delta^3-7\Delta^2+3\Delta-1}{16(\Delta-1)(2\Delta-1)} - \FR{(\Delta-2)(2\Delta-3)}{8(2\Delta-1)}\,\mc M_0 - \FR{\Delta(\Delta-1)(\Delta-2)}{2}\,\mc M_1 \n\\
  &\quad + \FR{\Delta(\Delta-1)^2(\Delta-2)^2}{16(2\Delta-3)(2\Delta-1)}\,\psi^{(3)}(\Delta-1), \n\\
  \mc S_{0,1,2}^{(+1)} &= -\FR{6\Delta^2-6\Delta-7}{64} + \FR{(\Delta-1)(2\Delta-3)^2}{16}\,\mc M_0 + \FR{\Delta(\Delta-1)(\Delta-2)(3\Delta-7)}{8}\,\mc M_1 \n\\
  &\quad + \FR{(\Delta-1)^2(\Delta-2)}{32}\,\psi^{(3)}(\Delta-1) + \FR{(\Delta-1)^2(\Delta-2)}{4}\,\mc V(\Delta), \n\\
  \mc S_{0,2,2}^{(+1)} &= \FR{90\Delta^4-408\Delta^3+633\Delta^2-411\Delta+122}{768} + \FR{\Delta(\Delta-1)^3(\Delta-2)^2}{384}\,\psi^{(4)}(\Delta-1) \n\\
  &\quad - \FR{(\Delta-1)(\Delta-2)(15\Delta^4-68\Delta^3+111\Delta^2-78\Delta+24)}{32}\,\mc M_1,
  \label{eq:p1_seeds}
\end{align}
where $\mc V(\Delta)$ is the logarithmic integral with convergent series representation
\begin{align}
  \mc V(\Delta) &\equiv \int_2^\infty \FR{g(\xi)^2}{\xi}\log\!\left(\FR{\xi}{2}\right)\di\xi \n\\
  &= \sum_{j=0}^{\infty}\left[-\FR{\psi^{(1)}(\Delta+j-1)}{2(\Delta+j-1)^2} - \FR{\psi^{(2)}(\Delta+j-1)}{2(\Delta+j-1)} - \FR{1}{4(\Delta+j-1)^4}\right],
  \label{eq:UV_sums}
\end{align}
whose summand decays as $j^{-5}$, so the series converges absolutely at $\Delta=\Delta_{\cc}$. For $s=-1$, $\mc S_{0,-1,2}^{(-1)}$, $\mc S_{0,1,2}^{(-1)}$, and $\mc S_{0,2,2}^{(-1)}$ are obtained from \eqref{eq:p1_seeds} by replacing $\Delta\mapsto 3-\Delta$ in every rational coefficient and reversing the sign of the $\psi^{(3)}(\Delta-1)$ term, keeping $\{1,\mc M_0,\mc M_1,\psi^{(3)}(\Delta-1),\psi^{(4)}(\Delta-1),\mc V(\Delta)\}$ fixed.

Every integral $\mc S_{-p,a,b}(\Delta)$ entering $c_n(\wt\nu,\chi)$ therefore reduces algebraically to a linear combination, with rational functions of $\Delta$ as coefficients, of $1$ and the functions
\bge
  \label{eq:analytic_basis}
  \Big\{\psi^{(1)}(\Delta-1),\;\psi^{(2)}(\Delta-1),\;\psi^{(3)}(\Delta-1),\;\psi^{(4)}(\Delta-1),\;\mc V(\Delta)\Big\}.
\ede

\subsection{Generation of \texorpdfstring{$c_n(\wt\nu,\chi)$}{c\_n} and explicit coefficients}\label{sec:mass_basis}

We now summarize the complete algorithm for generating all background series coefficients $c_n(\wt\nu,\chi)$. Reversing the reductions of Secs.~\ref{sec:scalar_ibp} and \ref{sec:p01_red} generates every integral in \eqref{eq:fn_canonical_range} from the master integrals \eqref{eq:M0_M1_main}, \eqref{eq:p0_seeds}, and \eqref{eq:p1_seeds}. At each $0\le p\le n$, the generated integrals lie in the range
\bge
  \label{eq:gen_range}
  p+1-n \le a \le -p \quad\text{or}\quad 1 \le a \le n+1, \qquad
  \max(a,\,p+1) \le b \le n+2,
\ede
which reduces to \eqref{eq:p01_ranges} at $p=0,1$ and contains \eqref{eq:fn_canonical_range} for every $0\le p\le n$. With $(a,b)$ taking the range \eqref{eq:gen_range} at the indicated values of $p$, the generation proceeds as
\begin{alignat}{2}
  \text{(i)}\quad &\mc M_0,\,\mc M_1 \xrightarrow{\eqref{eq:Mk_rec_main}} \mc M_k
  &\qquad (1-n \le k \le 2n+3), \n\\[4pt]
  \text{(ii)}\quad &\mc M_k \xrightarrow{\eqref{eq:S01b_exact},\,\eqref{eq:Nk_def_main}} \mc S_{0,1,k}^{(0)},\,\mc N_k
  &\qquad (1-n \le k \le 2n+2), \n\\[4pt]
  \text{(iii)}\quad &\mc S_{0,0,2}^{(0)},\,\mc S_{0,2,2}^{(0)} \xrightarrow[\mc S_{0,1,k}^{(0)},\,\mc N_k]{\eqref{eq:p0_rec_main}} \mc S_{0,a,b}^{(0)}
  &\qquad (p=0), \n\\[4pt]
  \text{(iv)}\quad &\mc S_{0,-1,2}^{(\pm 1)},\,\mc S_{0,1,2}^{(\pm 1)},\,\mc S_{0,2,2}^{(\pm 1)} \xrightarrow[\mc S_{0,1,k}^{(0)},\,\mc N_k]{\eqref{eq:p0_rec_main}} \mc S_{0,a,b}^{(\pm 1)}
  &\qquad (p=1), \n\\[4pt]
  \text{(v)}\quad &\mc S_{0,a,b}^{(0)},\,\mc S_{0,a,b}^{(\pm 1)} \xrightarrow{\eqref{eq:p01_from_s}} \mc S_{0,a,b},\,\mc S_{-1,a,b} \xrightarrow{\eqref{eq:diff_lead_main}} \mc S_{-p,a,b}
  &\qquad (0 \le p \le n), \n\\[4pt]
  \text{(vi)}\quad &\mc S_{-p,a,b}(\Delta_{\cc}) \xrightarrow{\eqref{eq:cn_unified}} c_n(\wt\nu,\chi).
  & \label{eq:gen_scheme}
\end{alignat}

In step (i), \eqref{eq:Mk_rec_main} generates $\mc M_k$ upward from $\mc M_1$ for $k\ge 2$ and downward from $\mc M_0$ for $k\le -1$. Step (ii) then fixes the right-hand side of \eqref{eq:p0_rec_main} and all $b=1$ integrals $\mc S_{0,a,1}^{(0)}=\mc S_{0,1,a}^{(0)}$. In steps (iii) and (iv), we first apply \eqref{eq:p0_rec_main} with the last two indices exchanged to generate the columns $a\in\{0,2\}$ for $s=0$ and $a\in\{-1,1,2\}$ for $s=\pm 1$ up to $b=n+2$, and then use \eqref{eq:p0_rec_main} at each fixed $b$ to reach all remaining $a$ in \eqref{eq:gen_range}. In step (v), once $\mc S_{0,a,b}$ and $\mc S_{-1,a,b}$ are formed from \eqref{eq:p01_from_s}, we step through $p=2,\dots,n$: at each $p$ and $a$, \eqref{eq:diff_lead_main} first gives $\mc S_{-p,a,p+1}$ from integrals with $p'<p$ and then generates $b=p+2,\dots,n+2$ upward. Step (vi) evaluates $\mc S_{-p,a,b}$ at $\Delta=\Delta_{\cc}$ to obtain $c_n(\wt\nu,\chi)$ in \eqref{eq:cn_unified}.

By Sec.~\ref{sec:shifts} and \eqref{eq:gen_scheme}, every background coefficient $c_n(\wt\nu,\chi)$ is an even polynomial in $\chi$. Each coefficient of $\chi^{2m}$ is $\pi^{-2}$ times a linear combination of $1$ and the functions \eqref{eq:analytic_basis} evaluated at $\Delta_{\cc}$, with rational functions of $\wt\nu$ as coefficients.

We define the real functions of $\wt\nu$,
\begin{align}
  \mc J_0(\wt\nu) &\equiv \sum_{\cc=\pm 1}\mc M_0(\Delta_{\cc})
  = \FR{\psi^{(1)}\!\big(\fr{1}{2}+\ii\wt\nu\big) - \psi^{(1)}\!\big(\fr{1}{2}-\ii\wt\nu\big)}{2\ii\wt\nu}, \n\\
  \mc J_1(\wt\nu) &\equiv \sum_{\cc=\pm 1}\mc M_1(\Delta_{\cc})
  = -\FR{\psi^{(2)}\!\big(\fr{1}{2}+\ii\wt\nu\big) + \psi^{(2)}\!\big(\fr{1}{2}-\ii\wt\nu\big)}{4}.
  \label{eq:J0_J1_main}
\end{align}
Following the procedure \eqref{eq:gen_scheme}, we give $c_0$, $c_1$, and $c_2$:
\begin{align}
  c_0(\wt\nu) &= -\FR{3}{4\pi^2}\left[\FR{1}{4} + \FR{1}{2}\!\left(\wt\nu^2+\FR{1}{4}\right) + \left(\wt\nu^2+\FR{1}{4}\right)^2 \mc J_1(\wt\nu)\right], \label{eq:c0_main} \\
  c_1(\wt\nu) &= -\FR{1}{2\pi^2}\Bigg[
    \left(-\FR{5}{12}\wt\nu^4 + \FR{1}{6}\wt\nu^2 - \FR{257}{576}\right)
    + \left(\wt\nu^4 + \FR{7}{12}\wt\nu^2 - \FR{1}{6}\right)\mc J_0(\wt\nu) \n\\
    &\qquad\qquad - \FR{5}{6}\!\left(\wt\nu^2+\FR{1}{4}\right)\!\left(\wt\nu^4+\FR{3}{2}\wt\nu^2+\FR{121}{80}\right)\mc J_1(\wt\nu)
    + \left(\wt\nu^2+\FR{1}{4}\right)^2 \sum_{\cc=\pm 1}\mc V(\Delta_{\cc})
  \Bigg], \label{eq:c1_main} \\
  c_2(\wt\nu,\chi) &= -\FR{5}{\pi^2}\Bigg\{\left[\FR{7}{288}\!\left(\wt\nu^2+\FR{1}{4}\right)^4 + \FR{23}{72}\!\left(\wt\nu^2+\FR{1}{4}\right)^3 + \FR{7}{24}\!\left(\wt\nu^2+\FR{1}{4}\right)^2\right]\mc J_1(\wt\nu) \n\\
  &\qquad\qquad + \FR{7}{576}\!\left(\wt\nu^2+\FR{1}{4}\right)^3 + \FR{191}{1152}\!\left(\wt\nu^2+\FR{1}{4}\right)^2 + \FR{397}{1728}\!\left(\wt\nu^2+\FR{1}{4}\right) \n\\
  &\qquad\qquad + \FR{25}{192} - \FR{1}{24(\wt\nu^2+\fr{1}{4})}\Bigg\} \n\\
  &\quad -\FR{7\chi^2}{1728\pi^2}\Bigg\{\left[30\!\left(\wt\nu^2+\FR{1}{4}\right)^4 - 120\!\left(\wt\nu^2+\FR{1}{4}\right)^3 + 72\!\left(\wt\nu^2+\FR{1}{4}\right)^2\right]\mc J_1(\wt\nu) \n\\
  &\qquad\qquad\qquad + 15\!\left(\wt\nu^2+\FR{1}{4}\right)^3 - \FR{105}{2}\!\left(\wt\nu^2+\FR{1}{4}\right)^2 + 11\!\left(\wt\nu^2+\FR{1}{4}\right) + 3\Bigg\}.
  \label{eq:c2_closed}
\end{align}
In $c_1(\wt\nu)$ and $c_2(\wt\nu,\chi)$, all $\psi^{(3)}$ and $\psi^{(4)}$ terms cancel, leaving only $\{1,\,\mc J_0,\,\mc J_1,\,\sum_{\cc}\mc V\}$ at $n=1$ and $\{1,\,\mc J_1\}$ at $n=2$. Symbolic checks up to $n=100$ for general $\wt\nu$ and $\chi$ show that $\psi^{(3)}$ and $\psi^{(4)}$ cancel at every tested order.

\section{Numerical Evaluation and Checks}\label{sec:numerics}

We now use the signal and background series derived in Secs.~\ref{sec:signal} and~\ref{sec:background} to compute the massive triangle contribution to the bispectrum. In Sec.~\ref{sec:num_perf} we show that these series allow us to evaluate both the signal and the background efficiently throughout the physical momentum region. In Sec.~\ref{sec:num_checks} we test convergence and compare the sum of the two contributions with direct numerical integration of Eq.~\eqref{eq:mother_EAdS}. Finally, in Sec.~\ref{sec:num_shapes} we compare the signal and full bispectrum shapes with the equilateral template.

For numerical evaluation, we truncate \eqref{eq:main_expansion} at order $N$ and define the partial sum
\bge
  \label{eq:num_partial_sum}
  \mc I_N(r,\chi) \equiv
  \sum_{n=0}^{N} c_n(\wt\nu,\chi)\,r^n
  + \sum_{\cc=\pm1} r^{1+2\ii\cc\wt\nu}
    \sum_{j=0}^{\lfloor N/2\rfloor} b_j(\Delta_{\cc},\chi)\,r^{2j}.
\ede
By permutation symmetry, we may order the external momenta as $k_1\ge k_2\ge k_3>0$. The triangle inequality gives $0\le\chi=(k_1-k_2)/k_3\le1$. At fixed $\chi$, the ratio $r=1/(2k_2/k_3+\chi)$ is largest when $k_2=k_3$. The physical region is therefore
\bge
  \label{eq:num_physical_region}
  0\le\chi\le1,\qquad 0<r\le\FR{1}{2+\chi}.
\ede
The largest value of $r$ is $1/2$, at the equilateral point. Figure~\ref{fig:num_checks}(a) shows that $|\mc I_N/\mc I_{100}-1|$ decreases rapidly even at the equilateral point.

\subsection{Numerical evaluation and performance}\label{sec:num_perf}

Numerical evaluation of \eqref{eq:num_partial_sum} separates the algebraic reduction, the mass dependence, and the external momenta. The IBP reduction expresses the coefficient of each power of $\chi^2$ in $c_n$ as a linear combination of $1$ and the mass functions in \eqref{eq:analytic_basis}, with rational functions of $\wt\nu$ as weights. For the signal, the closed form in Sec.~\ref{sec:bootstrap} gives each ratio $b_{j,s}(\Delta)/b_{0,0}(\Delta)$ as a rational function of $\Delta$. We can therefore perform the algebra once and tabulate both sets of weights exactly through the desired order before choosing a mass or momentum configuration.

For a given $\wt\nu$, evaluating the stored weights, the background mass functions, and the signal amplitude $b_{0,0}$ gives $c_n(\wt\nu,\chi)$ and $b_j(\Delta_{\cc},\chi)$ as polynomials in $\chi^2$. For each $\chi$, we compute $c_n$ and $b_j$ once and use them for every $r$.

To benchmark the series evaluation, we run our Python implementation at $N=100$ on a single CPU thread of an Apple M3 Pro with 50 decimal digits of working precision. We take 1000 equally spaced values of $\chi$ from 0 to 1 and, for each $\chi$, 1000 equally spaced values of $r$ over its physical range. Evaluating all $10^6$ momentum configurations takes $176.0$, $174.4$, and $173.9\,\mathrm{s}$ for $\wt\nu=1,2,4$, respectively. The runtime at fixed truncation order is thus nearly independent of the mass. Figure~\ref{fig:shapes} shows the resulting signal and full bispectrum shapes.

\subsection{Convergence and direct numerical checks}\label{sec:num_checks}

At fixed $\chi$, the series converges most slowly at $k_2=k_3$, where $r=1/(2+\chi)$ is maximal. We compare lower-order partial sums with $\mc I_{100}$ and check this reference value by evaluating the six-dimensional integral \eqref{eq:mother_EAdS} directly.

\begin{figure}[!htbp]
  \centering
  \includegraphics[width=\textwidth]{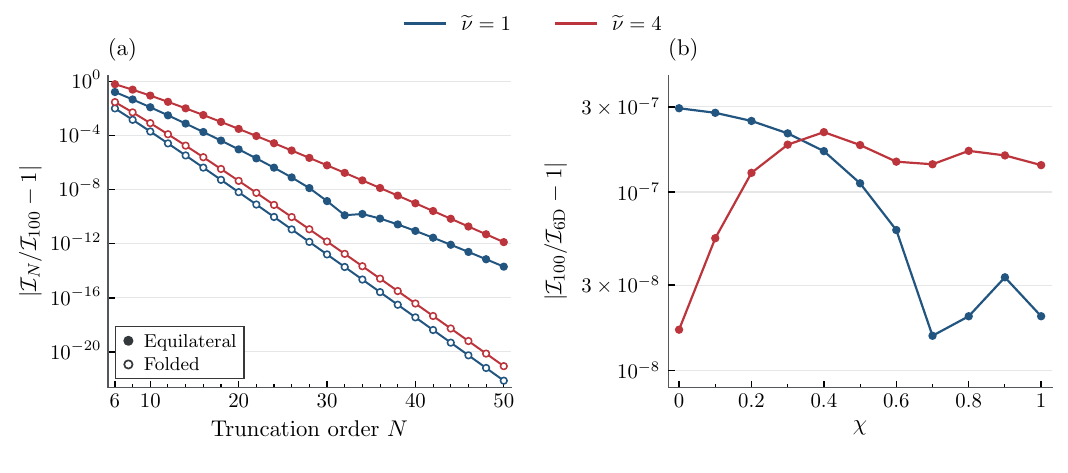}
  \caption{Convergence of the scalar triangle series and comparison with direct integration. (a) The partial sums converge rapidly even at the equilateral point, where $r$ reaches its largest physical value of $1/2$. At $N=50$, the largest relative difference from $\mc I_{100}$ among the four cases shown is $1.3\times10^{-12}$. (b) Along $k_2=k_3$, the largest relative difference between $\mc I_{100}$ and the direct integral $\mc I_{\mathrm{6D}}$ is $3.0\times10^{-7}$ for $\wt\nu=1$ and $2.2\times10^{-7}$ for $\wt\nu=4$.}
  \label{fig:num_checks}
\end{figure}

Figure~\ref{fig:num_checks}(a) shows $|\mc I_N/\mc I_{100}-1|$ at the equilateral point $(\chi,r)=(0,1/2)$ and the folded point $(1,1/3)$ as $N$ increases from 6 to 50. For both $\wt\nu=1$ and $\wt\nu=4$, the residual decreases faster at the folded point. At $\wt\nu=4$ and $N=50$, it is $9.0\times10^{-22}$ at the folded point and $1.3\times10^{-12}$ at the equilateral point.

To check our full series solution independently, we return to Eq.~\eqref{eq:mother_EAdS}, the starting point of both Secs.~\ref{sec:signal} and~\ref{sec:background}. We perform the three time integrals and the loop momentum integral numerically, retaining all six time orderings. Figure~\ref{fig:num_checks}(b) compares the resulting $\mc I_{\mathrm{6D}}$ with $\mc I_{100}$ along $k_2=k_3$. The two agree to within $3.0\times10^{-7}$. The discrepancy decreases by nearly an order of magnitude upon refining the numerical integration at fixed $N=100$, indicating that it is dominated by the numerical integration error.

\subsection{Bispectrum shapes}\label{sec:num_shapes}

We define the dimensionless, permutation-symmetric shape function
\bge
  \label{eq:shape_def}
  S(k_1,k_2,k_3) \equiv \FR{k_1 k_2 k_3}{k_{12}^3}\,\mc I(r,\chi) = \FR{1}{4}\,r(1-\chi^2 r^2)\,\mc I(r,\chi),
\ede
so that \eqref{eq:Bphi_def} reads $B_\varphi(k_1,k_2,k_3)=\fr{\lambda_3^3 H^3}{8(k_1 k_2 k_3)^2}\,S(k_1,k_2,k_3)$, with background and signal parts $S_{\mathrm{bg}}$ and $S_{\mathrm{sig}}$ defined identically from $\mc I_{\mathrm{bg}}$ and $\mc I_{\mathrm{sig}}$.

\begin{figure}[!htbp]
  \centering
  \includegraphics[width=0.96\textwidth]{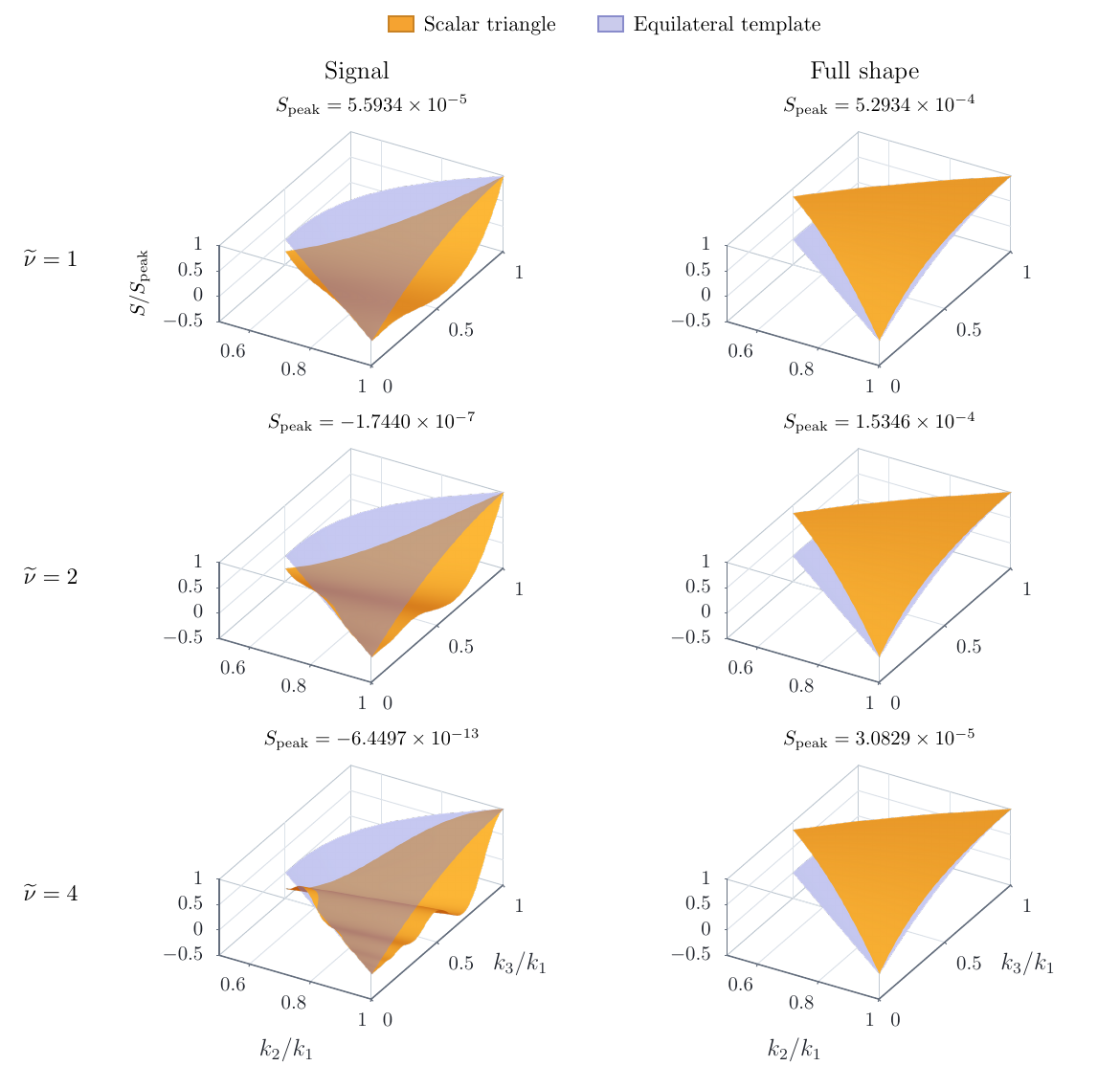}
  \caption{The left column shows the signal shape and the right column shows the sum of signal and background at $N=100$. Each shape is normalized by the $S_{\mathrm{peak}}$ shown above its panel. The translucent surface is the equilateral template \eqref{eq:eq_template}.}
  \label{fig:shapes}
\end{figure}

Figure~\ref{fig:shapes} shows the signal and full bispectrum shapes on the grid of Sec.~\ref{sec:num_perf}. For comparison, each panel overlays the factorizable equilateral template
\bge
  \label{eq:eq_template}
  S_{\mathrm{eq}}(k_1,k_2,k_3) = \FR{(k_1+k_2-k_3)(k_2+k_3-k_1)(k_3+k_1-k_2)}{k_1 k_2 k_3},
\ede
which equals unity at equilateral kinematics and vanishes along the folded boundary $k_1=k_2+k_3$.

Increasing $\wt\nu$ from 1 to 4 suppresses the signal amplitude by nearly eight orders of magnitude, consistent with the exponential mass suppression in \eqref{eq:a_leading_sech}. At $\wt\nu=4$, the signal reaches its largest absolute value on the grid at $\chi=0$ and $r=0.4965$, slightly away from the equilateral point. The background dominates the full shape for all three masses.

After normalization to unit peak height, the full bispectrum shapes for $\wt\nu=1,2,4$ differ by up to about $0.01$. Changing the mass therefore mainly rescales the full bispectrum. The signal itself changes shape, developing additional peaks and troughs toward the squeezed limit as $\wt\nu$ increases.

\clearpage
\section{Conclusion and Outlook}\label{sec:conclusion}

Complete and explicit analytic results for massive inflationary loops were previously limited to two-vertex bubble diagrams. In this work, we moved beyond two-vertex topologies and derived the complete series solution for the inflaton bispectrum generated by a massive scalar triangle loop. The expansion separates into the signal $\mc I_{\mathrm{sig}}(r,\chi)$ and the analytic background $\mc I_{\mathrm{bg}}(r,\chi)$, and converges rapidly across the physical momentum region $0 < r \le 1/2$. All signal coefficients are obtained as finite sums, while all background coefficients follow from IBP recursions reduced to a small set of one-dimensional master integrals. We checked the full series against direct numerical integration of the original loop integral and found good agreement.

After rotating the SK contours to $\mathrm{EAdS}_4$, our calculation treats the signal in momentum space and the background in position space. In momentum space, cutting the two soft internal lines removes their time ordering, and introducing Schwinger parameters localizes the loop momentum onto a line segment, extending the cutting method from the leading soft limit to all orders in $r$. For the background, we transform the loop integral to $\mathrm{EAdS}_4$ position space. The subsequent computation relies on two properties. First, the internal propagators are dS-covariant, so in $\mathrm{EAdS}_4$ they depend only on the geodesic distances between the vertices and satisfy radial Klein--Gordon equations in $\xi_i$. Second, although the external legs break dS boosts, the interaction preserves dilation symmetry. A common rescaling of the coordinates integrates out the overall scale, and averaging over $\mathrm{SO}(4)$ replaces the external legs by a rational function of $\xi_1,\xi_2,\xi_3$. Therefore, we exploit symmetry to the fullest extent and reduce the time and loop integral to three dimensions. Because the position-space IBP reduction is independent of the mass and external momenta, the algebra is performed once symbolically, enabling fast full-shape evaluation across parameter space.

These two symmetry properties clarify the scope of our method. The calculation extends directly to interactions with higher time derivatives on the external legs. Such derivatives only modify the rational function produced by the $\mathrm{SO}(4)$ average, so the $r$-expansion yields the same integrals $\mc S_{a_1,a_2,a_3}(\Delta)$ and reuses the same IBP recursions and master integrals. More generally, when both symmetries hold, we can apply the same strategy to other one-loop correlators. For instance, we can allow distinct internal masses, replace the internal scalars by dS-covariant spinning fields such as fermions or gauge bosons, or consider a non-unit sound speed on the external legs. At the four-point level, the same ideas apply to the triangle and box diagrams of the trispectrum. In these processes, $\mathrm{EAdS}_4$ symmetry in position space still allows us to integrate out the overall scale and angles, and soft cuts in momentum space still give the signals. The remaining task is to work out the corresponding $\mathrm{SO}(4)$ averages, IBP reductions, and master integrals.

By contrast, our position-space method breaks down when either symmetry is lost. In loops with a chemical potential, the internal propagators themselves break dS isometries, and time-dependent couplings can similarly break dilation symmetry. Momentum-space cutting still gives the soft signals in these models, but their full backgrounds require other analytic methods. Finally, for one-loop models where our method applies, its fast full-shape evaluation makes it practical to build templates for cosmological collider searches in CMB and LSS data. We leave these questions for future work.

\paragraph{Acknowledgments} GPT 6 Astra and Gemini Carbon are used to assist with the analysis. The authors checked their output and take full responsibility for the content of this work. ZX and JZ are supported by NSFC under Grants No.\ 12275146, No.\ 12647102, No.\ 12521007, and the Dushi Program of Tsinghua University. XY is supported by NSFC under Grants Nos.\ 12575099, 12635005 and 12135006, and by the Fundamental Research Funds for the Central Universities under Grant No. CCNU26IA32 and 30101260382.

\clearpage
\appendix

\section{Special Functions and Useful Formulae}\label{app:spcfun}

In this appendix we collect the definitions and identities of the special functions used throughout this work.

\subsection{Polygamma and hypergeometric functions}\label{app:spcfun_hyp}

The polygamma functions $\psi^{(m)}(z) \equiv \di^m\psi(z)/\di z^m$, with $\psi(z) \equiv \Gamma'(z)/\Gamma(z)$, satisfy the shift relation
\bge
  \label{eq:psi_shift}
  \psi^{(m)}(z+1) = \psi^{(m)}(z) + \FR{(-1)^m m!}{z^{m+1}}.
\ede

With the Pochhammer symbol $(a)_n \equiv \Gamma(a+n)/\Gamma(a)$, the Gauss hypergeometric function is defined on $|z|<1$ by the power series
\bge
  \label{eq:2F1_def}
  {}_2\mathrm{F}_1\!\left[\bgm a,\; b \\ c \edm \middle| z \right]
  \equiv \sum_{n=0}^{\infty} \FR{(a)_n\,(b)_n}{(c)_n}\,\FR{z^n}{n!},
\ede
and extended outside the unit disk by analytic continuation. When $c = a+b-1$, its expansion as $z \to 1^-$ reads
\begin{align}
  {}_2\mathrm{F}_1\!\left[\bgm a,\; b \\ a+b-1 \edm \middle| z \right]
  ={}& \FR{\Gamma(a+b-1)}{\Gamma(a)\,\Gamma(b)}\Big[\FR{1}{1-z}
  + (a-1)(b-1)\big(\log(1-z) + \psi(a) + \psi(b) + 2\gamma_E - 1\big) \n\\
  &\qquad\qquad\quad + \order{(1-z)\log(1-z)}\Big],
  \label{eq:2F1_near_1}
\end{align}
where $\gamma_E$ is the Euler--Mascheroni constant.

\subsection{Bessel functions}\label{app:spcfun_bessel}

The modified Bessel functions $I_\nu(z)$ and $K_\nu(z)$ are defined by
\bge
  \label{eq:I_series}
  I_\nu(z) \equiv \sum_{m=0}^{\infty}\FR{(z/2)^{2m+\nu}}{m!\,\Gamma(m+\nu+1)}, \qquad
  K_\nu(z) \equiv \FR{\pi}{2\sin(\pi\nu)}\big[I_{-\nu}(z) - I_\nu(z)\big] = K_{-\nu}(z),
\ede
with integer $\nu$ understood by continuity.

For $a,b>0$, we have the Schwinger representation
\bge
  \label{eq:K_schwinger_id}
  \int_0^\infty \di\rh\,\rh^{\ga-1}\exp\!\left(-\FR{a}{\rh} - b\rh\right)
  = 2\left(\FR{a}{b}\right)^{\ga/2} K_\ga\!\big(2\sqrt{ab}\big).
\ede
For $\Re\nu > -1$ and $q,z_1,z_2 > 0$ with $z_< = \min(z_1,z_2)$ and $z_> = \max(z_1,z_2)$, the product $I_\nu(q z_<)\,K_\nu(q z_>)$ admits the representation
\bge
  \label{eq:IK_schwinger}
  I_\nu(q z_<)\,K_\nu(q z_>)
  = \FR{1}{2}\int_0^\infty \FR{\di\be}{\be}\,\exp\!\left(-\FR{z_1^2+z_2^2}{4\be} - q^2\be\right) I_\nu\!\left(\FR{z_1 z_2}{2\be}\right).
\ede
We also use Weber's second exponential integral for $\Re\ga > 0$ and $\Re\nu > -1$,
\bge
  \label{eq:weber_II}
  \int_0^\infty \di y\,y\,e^{-\ga y^2}\,I_\nu(a y)\,I_\nu(b y)
  = \FR{1}{2\ga}\exp\!\left(\FR{a^2+b^2}{4\ga}\right) I_\nu\!\left(\FR{ab}{2\ga}\right),
\ede
and the Laplace--Mellin integral of $K_\ga$ for $\Re\mu > |\Re\ga|$ and $r > 0$,
\bge
  \label{eq:K_laplace}
  \int_0^\infty \di z\,z^{\mu-1}\,e^{-r z}\,K_\ga(r z)
  = \FR{\sqrt{\pi}\,(2r)^{-\mu}\,\Gamma(\mu+\ga)\,\Gamma(\mu-\ga)}{\Gamma(\mu+\fr{1}{2})}.
\ede
Finally, in terms of the spherical Bessel functions $j_m(x) \equiv \sqrt{\pi/(2x)}\,J_{m+1/2}(x)$ and the Legendre polynomials $P_m$, a plane wave with $\mb k\cdot\mb x = k|\mb x|\cos\theta$ expands as
\bge
  \label{eq:rayleigh}
  e^{\ii\mb k\cdot\mb x} = \sum_{m=0}^{\infty} \ii^m (2m+1)\,j_m(k|\mb x|)\,P_m(\cos\theta),
\ede
and $P_m$ satisfies the azimuthal addition identity
\bge
  \label{eq:leg_add}
  \int_0^{2\pi}\FR{\di\phi}{2\pi}\,P_m(\cos\theta_1\cos\theta_2 + \sin\theta_1\sin\theta_2\cos\phi)
  = P_m(\cos\theta_1)\,P_m(\cos\theta_2).
\ede

\subsection{Legendre functions}\label{app:spcfun_legendre}

For $Z > 1$, the Legendre function of the second kind $Q_\nu(Z)$ is defined by
\bge
  \label{eq:Q_def}
  Q_\nu(Z) \equiv \FR{\sqrt{\pi}\,\Gamma(\nu+1)}{2^{\nu+1}\Gamma(\nu+\fr{3}{2})}\,Z^{-\nu-1}\,
  {}_2\mathrm{F}_1\!\left[\bgm \fr{\nu+1}{2},\; \fr{\nu+2}{2} \\ \nu+\fr{3}{2} \edm \middle| Z^{-2} \right],
\ede
and satisfies Legendre's differential equation
\bge
  \label{eq:Q_ode}
  (Z^2 - 1)\,Q''_\nu(Z) + 2Z\,Q'_\nu(Z) - \nu(\nu+1)\,Q_\nu(Z) = 0,
\ede
where primes denote $\pd_Z$. As $Z \to \infty$, $Q_\nu(Z)$ decays as $Z^{-\nu-1}$ and $Q'_\nu(Z)$ decays as $Z^{-\nu-2}$. As $Z \to 1^+$, $Q_\nu(Z)$ has the logarithmic expansion
\bge
  \label{eq:Q_near_1}
  Q_\nu(Z) = -\FR{1}{2}\log\!\left(\FR{Z-1}{2}\right) - \gamma_E - \psi(\nu+1) + \order{(Z-1)\log(Z-1)},
\ede
from which $Q'_\nu(Z) = -[2(Z-1)]^{-1} + \order{\log(Z-1)}$ and $\pd_\nu Q_\nu(Z) \to -\psi^{(1)}(\nu+1)$ as $Z \to 1^+$.

For shifting the degree $\nu$, $Q_\nu(Z)$ and $Q'_\nu(Z)$ obey the recurrence and derivative identities
\begin{subequations}
\label{eq:Q_recurrences}
\begin{align}
  (2\nu+1)Z\,Q'_\nu(Z) &= \nu\,Q'_{\nu+1}(Z) + (\nu+1)\,Q'_{\nu-1}(Z), \label{eq:Q_rec_3term} \\
  Q'_{\nu+1}(Z) - Z\,Q'_\nu(Z) &= (\nu+1)\,Q_\nu(Z), \qquad
  Z\,Q'_\nu(Z) - Q'_{\nu-1}(Z) = \nu\,Q_\nu(Z), \label{eq:Q_deriv_shift} \\
  (\nu+1)\big[Q_{\nu+1}(Z) - Z\,Q_\nu(Z)\big] &= (Z^2 - 1)\,Q'_\nu(Z). \label{eq:Q_val_shift}
\end{align}
\end{subequations}
Finally, for $\Re\nu > -\fr{1}{2}$, we use the quadratic integrals
\bge
  \label{eq:Q_quad_ints}
  \int_1^\infty \big[Q_\nu(Z)\big]^2\,\di Z = \FR{\psi^{(1)}(\nu+1)}{2\nu+1}, \qquad
  \int_1^\infty \FR{\big[Q_\nu(Z)\big]^2}{1+Z}\,\di Z = -\FR{1}{4}\,\psi^{(2)}(\nu+1).
\ede

\section{Details of the Signal Calculation}\label{app:signal_details}

In this appendix we evaluate the $z_3$ and $\mb q$ integrals in \eqref{eq:I_sig_cut}, and derive the integral representation and signal coefficients of Sec.~\ref{sec:bootstrap}. Throughout we take $0 < r < 1$ and $|\chi| \le 1$, fix a branch $\cc=\pm 1$, and write $\Delta\equiv\Delta_{\cc}=\fr{3}{2}+\ii\cc\wt\nu$.

\subsection{Evaluation of the \texorpdfstring{$z_3$ and $\mb q$}{z3 and q} integrals}\label{app:A1}

To evaluate the $z_3$ and $\mb q$ integrals in \eqref{eq:I_sig_cut}, we factor $(\wh p_1\wh p_2)^{\Delta-3/2}$ out of the $z_1,z_2$ integral and write
\begin{align}
  \mc I_{\cc}^{\mathrm{sig}}(r,\chi) &= -\int\FR{\di^3\mb q}{(2\pi)^3}\,(\wh p_1\wh p_2)^{\Delta-3/2}\,h(\mb q)\int_0^\infty \di z_3\,z_3\,e^{-r z_3}\,K_{\Delta-3/2}(\wh p_1 z_3)\,K_{\Delta-3/2}(\wh p_2 z_3), \n\\
  h(\mb q) &\equiv (\wh p_1\wh p_2)^{3/2-\Delta}\iint_0^\infty \FR{\di z_1\,\di z_2}{\sqrt{z_1 z_2}}\,e^{-\wh k_1 z_1 - \wh k_2 z_2} \n\\
  &\quad \times I_{\Delta-3/2}(\wh p_2 z_1)\,I_{\Delta-3/2}(\wh p_1 z_2)\,G_{\Delta}^{\mathrm{EAdS}}(\wh p_3;z_1,z_2).
  \label{eq:hq_def}
\end{align}
Here we have stripped $(\wh p_1\wh p_2)^{\Delta-3/2}$ from $I_{\Delta-3/2}$ so that the remaining factors $\wh p_i^{\,3/2-\Delta}I_{\Delta-3/2}(\wh p_i z)$ expand in powers of $\wh p_i^2$ and have no branch points at $\wh p_i=0$.

Setting $\rh=\al_i$, $\ga=\fr{3}{2}-\Delta$, $a=\fr{1}{4}z_3^2$, and $b=\wh p_i^2$ in \eqref{eq:K_schwinger_id} for $i=1,2$ and using $K_{3/2-\Delta}=K_{\Delta-3/2}$ gives the Schwinger representation
\bge
  \label{eq:K_schwinger}
  \wh p_i^{\,\Delta-3/2} K_{\Delta-3/2}(\wh p_i z_3)
  = 2^{1/2-\Delta}\,z_3^{\Delta-3/2}\int_0^\infty \FR{\di\al_i}{\al_i^{\Delta-1/2}}\,\exp\!\left(-\FR{z_3^2}{4\al_i} - \wh p_i^2\al_i\right).
\ede
We substitute \eqref{eq:K_schwinger} into \eqref{eq:hq_def} and change variables to $\al_1=(1-t)\rh$ and $\al_2=t\rh$ with $t\in(0,1)$, $\rh\in(0,\infty)$, and $\di\al_1\,\di\al_2=\rh\,\di\rh\,\di t$. Using $\wh{\mb p}_1=\mb q+\wh{\mb k}_2$, $\wh{\mb p}_2=\mb q-\wh{\mb k}_1$, and $|\wh{\mb k}_1+\wh{\mb k}_2|=r$, we have
\bge
  (1-t)\wh p_1^2 + t\wh p_2^2 = |\mb q-\mb q_t|^2 + t(1-t)r^2, \qquad
  \mb q_t \equiv t\wh{\mb k}_1 - (1-t)\wh{\mb k}_2,
\ede
so \eqref{eq:hq_def} becomes
\begin{align}
  \mc I_{\cc}^{\mathrm{sig}}(r,\chi) ={}& -2^{1-2\Delta}\int_0^1 \di t\,[t(1-t)]^{1/2-\Delta}
  \int_0^\infty \di z_3\,z_3^{2\Delta-2}\,e^{-r z_3} \n\\
  &\times \int_0^\infty \di\rh\,\rh^{2-2\Delta}\,
  \exp\!\left[-\FR{z_3^2}{4t(1-t)\rh} - t(1-t)r^2\rh\right]
  \int\FR{\di^3\mb q}{(2\pi)^3}\,h(\mb q)\,e^{-\rh|\mb q-\mb q_t|^2}.
  \label{eq:Isig_t_rho}
\end{align}

At $\mb q=\mb q_t$ with $0<t<1$, we have $\wh p_1+\wh p_2 = r < 1 = \wh k_1+\wh k_2$ and $\wh p_3>0$, so the $z_1,z_2$ integral converges and $h(\mb q)$ is analytic around $\mb q_t$. To extract the non-analytic $r^{2\Delta-2}$ series from the soft region $\mb q-\mb q_t\sim r$, we set $\mb q=\mb q_t+\delta\mb q$, expand $h(\mb q_t+\delta\mb q)$ in powers of $\delta\mb q$, and evaluate the Gaussian integral over $\delta\mb q$ term by term. Odd powers vanish by parity, and the angular average replaces $\fr{1}{(2n)!}(\delta\mb q\cdot\nabla)^{2n}h(\mb q_t)$ by $\fr{1}{(2n+1)!}|\delta\mb q|^{2n}(\nabla^{2n}h)(\mb q_t)$, so
\bge
  \int\FR{\di^3\mb q}{(2\pi)^3}\,h(\mb q)\,e^{-\rh|\mb q-\mb q_t|^2}
  = \sum_{n=0}^{\infty}\FR{\Gamma(\fr{3}{2}+n)}{4\pi^2(2n+1)!}\,\rh^{-3/2-n}\big(\nabla^{2n}h\big)(\mb q_t).
\ede
We insert this series into \eqref{eq:Isig_t_rho} and evaluate the $\rh$ integral via \eqref{eq:K_schwinger_id} with $\ga=\fr{3}{2}-2\Delta-n$, $a=\fr{z_3^2}{4t(1-t)}$, and $b=t(1-t)r^2$, which gives
\begin{align}
  \mc I_{\cc}^{\mathrm{sig}}(r,\chi) ={}& -\sum_{n=0}^{\infty}\FR{2^{n-3/2}\,\Gamma(\fr{3}{2}+n)}{\pi^2\,(2n+1)!}\,r^{2\Delta+n-3/2}
  \int_0^1 \di t\,[t(1-t)]^{\Delta+n-1}\,\big(\nabla^{2n}h\big)(\mb q_t) \n\\
  &\times \int_0^\infty \di z_3\,z_3^{-1/2-n}\,e^{-r z_3}\,K_{2\Delta+n-3/2}(r z_3).
  \label{eq:Isig_before_z3}
\end{align}

We apply \eqref{eq:K_laplace} with $\ga=2\Delta+n-\fr{3}{2}$ and continue analytically from $\Re\mu > |\Re\ga|$ to $\mu=\fr{1}{2}-n$, which evaluates the $z_3$ integral in \eqref{eq:Isig_before_z3} to
\bge
  \label{eq:z3_eval}
  \FR{\sqrt{\pi}\,(2r)^{n-1/2}\,\Gamma(2\Delta-1)\,\Gamma(2-2\Delta-2n)}{\Gamma(1-n)}.
\ede
Both numerator Gamma functions are finite whereas $\Gamma(1-n)$ diverges for every integer $n\ge 1$, so all terms with $n\ge 1$ vanish. Only $n=0$ survives, and the prefactor simplifies to $r^{2\Delta-2}/[8\sin(2\pi\Delta)]$. Substituting \eqref{eq:hq_def} at $\mb q=\mb q_t$, where $\wh p_1=rt$, $\wh p_2=r(1-t)$, and $\wh p_3^2 = \fr{1}{4}\big\{1 + 2\chi r(2t-1) + r^2[\chi^2 - 4t(1-t)]\big\}$, gives \eqref{eq:I_sig_collinear}--\eqref{eq:p3_collinear}:
\begin{align}
  \mc I_{\cc}^{\mathrm{sig}}(r,\chi)
  ={}& \FR{r}{8\sin(2\pi\Delta)}\int_0^1 \di t\,\sqrt{t(1-t)} \n\\
  &\times \iint_0^\infty \FR{\di z_1\,\di z_2}{\sqrt{z_1 z_2}}\,e^{-\wh k_1 z_1 - \wh k_2 z_2}\,
  I_{\Delta-3/2}\big(r(1-t)z_1\big)\,I_{\Delta-3/2}(rt z_2)\,G_{\Delta}^{\mathrm{EAdS}}(\wh p_3;z_1,z_2).
\end{align}

\subsection{Derivation of the integral representation and signal coefficients}\label{app:A2}

Here we derive the $z_2$ and $u$ integral identities \eqref{eq:z2_identity} and \eqref{eq:u_identity} used in Sec.~\ref{sec:bootstrap} and extract the closed forms \eqref{eq:bj_closed} and \eqref{eq:bjs_closed}.

\paragraph{The $z_2$ integral.}
For $k,p,q,z_1 > 0$ with $k + q > p$, we express $I_{\Delta-3/2}(q z_<)\,K_{\Delta-3/2}(q z_>)$ in a Schwinger parameter $\be$ via \eqref{eq:IK_schwinger} and write $e^{-k z_2} = (k/\sqrt{\pi})\int_0^\infty \al^{-1/2}\di\al\,\exp[-z_2^2/(4\al) - k^2\al]$. We insert both representations into the $z_2$ integral and integrate over $z_2$ first via \eqref{eq:weber_II} with $\ga = (\al+\be)/(4\al\be)$, $a = p$, and $b = z_1/(2\be)$ to obtain
\begin{align}
  &\int_0^\infty \di z_2\,z_2\,e^{-k z_2}\,I_{\Delta-3/2}(p z_2)\,I_{\Delta-3/2}(q z_<)\,K_{\Delta-3/2}(q z_>) \n\\
  &\quad = \FR{k}{\sqrt{\pi}}\iint_0^\infty \di\al\,\di\be\,\FR{\al^{1/2}}{\al+\be}\,
  \exp\!\left(-k^2\al - q^2\be + \FR{\al\be}{\al+\be}\,p^2 - \FR{z_1^2}{4(\al+\be)}\right) \n\\
  &\qquad \times I_{\Delta-3/2}\!\left(\FR{\al}{\al+\be}\,p z_1\right).
\end{align}
Changing variables to $\al = \tau\rh$ and $\be = (1-\tau)\rh$ with $\tau \in (0,1)$, $\rh \in (0,\infty)$, and $\di\al\,\di\be = \rh\,\di\rh\,\di\tau$ puts the exponent into the form $-\ka(\tau)^2\rh - z_1^2/(4\rh)$, where
\bge
  \ka(\tau)^2 = (1-\tau)q^2 + \tau k^2 - \tau(1-\tau)p^2 = \big[(1-\tau)q - \tau k\big]^2 + \tau(1-\tau)\big[(k+q)^2 - p^2\big] > 0
\ede
for $k + q > p$. Evaluating the $\rh$ integral,
\bge
  \int_0^\infty \di\rh\,\rh^{1/2}\exp\!\left(-\FR{z_1^2}{4\rh} - \ka^2\rh\right)
  = \FR{\sqrt{\pi}}{2\ka^3}(1 + \ka z_1)\,e^{-\ka z_1},
\ede
establishes the $z_2$ identity \eqref{eq:z2_identity},
\begin{align}
  &\int_0^\infty \di z_2\,z_2\,e^{-k z_2}\,I_{\Delta-3/2}(p z_2)\,I_{\Delta-3/2}(q z_<)\,K_{\Delta-3/2}(q z_>) \n\\
  &\qquad = \FR{k}{2}\int_0^1 \di\tau\,\FR{\tau^{1/2}}{\ka(\tau)^3}\,\big[1 + \ka(\tau)z_1\big]\,e^{-\ka(\tau)z_1}\,I_{\Delta-3/2}(\tau p z_1).
\end{align}

\paragraph{The $u$ integral.}
To evaluate the $u$ integral in \eqref{eq:I1_u_sep}, we temporarily treat $\wh k_1,\wh k_2 > 0$ as independent parameters satisfying $\wh k_1 + \wh k_2 > r$. Then \eqref{eq:kappa_u} reads
\bge
  \ka(u)^2 = \big[u\wh k_1 - (1-u)\wh k_2\big]^2 + u(1-u)\big[(\wh k_1+\wh k_2)^2 - r^2\big] > 0
\ede
for all $u \in [0,1]$, which at $\wh k_1 = \fr{1+\chi r}{2}$ and $\wh k_2 = \fr{1-\chi r}{2}$ also ensures $\wh k_2 + \wh p_3 > rt$ for all $t \in (0,1)$. Since $\pd_{\wh k_2}\ka(u) = (1-u)\wh k_2/\ka(u)$, the $u$ integral can be written as a $\wh k_2$ derivative,
\begin{align}
  &\FR{\wh k_2}{2}\int_0^1 \di u\,\FR{1}{\ka(u)^3}\!\left(1 + \FR{\ka(u)}{1-u}\,z\right)
  \exp\!\left(-\FR{\wh k_1 + \ka(u)}{1-u}\,z\right) \n\\
  &\qquad = -\FR{\pd}{\pd\wh k_2}\left[\FR{1}{2}\int_0^1 \FR{\di u}{(1-u)\ka(u)}\,
  \exp\!\left(-\FR{\wh k_1 + \ka(u)}{1-u}\,z\right)\right].
\end{align}
We change variables to $x \equiv (1-u)/[\wh k_1 + \ka(u)]$. From \eqref{eq:kappa_u}, we obtain
\bge
  1 - u = \FR{x\big[2\wh k_1 - (\wh k_1^2 - \wh k_2^2 + r^2)x\big]}{1 - r^2 x^2}, \qquad
  \wh k_1 + \ka(u) = \FR{2\wh k_1 - (\wh k_1^2 - \wh k_2^2 + r^2)x}{1 - r^2 x^2}.
\ede
Differentiating the first relation with respect to $x$ and comparing with the second gives $-\di u/\di x = 2\ka(u)/(1 - r^2 x^2) > 0$. As $u$ runs from $0$ to $1$, $x$ decreases monotonically from $1/(\wh k_1+\wh k_2)$ to $0$, and we obtain
\bge
  \FR{1}{2}\int_0^1 \FR{\di u}{(1-u)\ka(u)}\,\exp\!\left(-\FR{\wh k_1 + \ka(u)}{1-u}\,z\right)
  = \int_0^{1/(\wh k_1+\wh k_2)} \FR{\di x\,e^{-z/x}}{x\big[2\wh k_1 - (\wh k_1^2 - \wh k_2^2 + r^2)x\big]},
\ede
where the linear factor $2\wh k_1 - (\wh k_1^2 - \wh k_2^2 + r^2)x$ is positive at both endpoints $x = 0$ and $x = 1/(\wh k_1+\wh k_2)$, and hence throughout the interval. Applying $-\pd_{\wh k_2}$ to the upper limit and the integrand produces
\bge
  \FR{e^{-(\wh k_1+\wh k_2)z}}{(\wh k_1+\wh k_2)^2 - r^2}
  + \int_0^{1/(\wh k_1+\wh k_2)} \di x\,\FR{2\wh k_2\,e^{-z/x}}{\big[2\wh k_1 - (\wh k_1^2 - \wh k_2^2 + r^2)x\big]^2}.
\ede
Setting $\wh k_1 = \fr{1+\chi r}{2}$ and $\wh k_2 = \fr{1-\chi r}{2}$ establishes \eqref{eq:u_identity}:
\begin{align}
  &\FR{\wh k_2}{2}\int_0^1 \di u\,\FR{1}{\ka(u)^3}\!\left(1 + \FR{\ka(u)}{1-u}\,z\right)
  \exp\!\left(-\FR{\wh k_1 + \ka(u)}{1-u}\,z\right) \n\\
  &\qquad = \FR{e^{-z}}{1-r^2} + \int_0^1 \di x\,\FR{(1-\chi r)\,e^{-z/x}}{\big[1 - r^2 x + \chi r(1-x)\big]^2}.
\end{align}
Substituting this result into \eqref{eq:I1_u_sep} and rescaling $z \to xz$ in the second term gives \eqref{eq:I1_int},
\bge
  \mc I_1(r,\chi) = \FR{\mc A(r)}{1-r^2} + \int_0^1 \di x\,\FR{(1-\chi r)\,x\,\mc A(rx)}{\big[1 - r^2 x + \chi r(1-x)\big]^2}.
\ede

\paragraph{Closed forms for $\mc A_j$ and $b_{j,s}$.}
Starting from \eqref{eq:A_def},
\bge
  \mc A(r) = \FR{r}{8\sin(2\pi\Delta)}\int_0^1 \di t\,\sqrt{t(1-t)}
  \int_0^\infty \di z\,z\,e^{-z}\,I_{\Delta-3/2}\big(r(1-t)z\big)\,I_{\Delta-3/2}(rtz),
\ede
we substitute the power series \eqref{eq:I_series} of the two Bessel functions,
\bge
  I_{\Delta-3/2}\big(r(1-t)z\big)\,I_{\Delta-3/2}(rtz)
  = \sum_{m,n=0}^{\infty}\FR{\big[r(1-t)z/2\big]^{2m+\Delta-3/2}\big[rtz/2\big]^{2n+\Delta-3/2}}{m!\,n!\,\Gamma(m+\Delta-\fr{1}{2})\,\Gamma(n+\Delta-\fr{1}{2})}.
\ede
Collecting terms with $m + n = j$ and integrating over $z$ and $t$ then yields \eqref{eq:bj_closed}:
\bge
  \mc A_j(\Delta) = \FR{2^{-1-2\Delta-2j}\,\Gamma^2(\Delta)}{\sin(2\pi\Delta)\,\Gamma^2(\Delta-\fr{1}{2})\,(j+\Delta-\fr{1}{2})}
  \sum_{m=0}^{j}\FR{(\Delta)_{2m}\,(\Delta)_{2(j-m)}}{m!\,(j-m)!\,(\Delta-\fr{1}{2})_m\,(\Delta-\fr{1}{2})_{j-m}}.
\ede

For $b_{j,s}(\Delta)$, we form $\mc I_{\cc}^{\mathrm{sig}}(r,\chi) = \mc I_1(r,\chi) + \mc I_1(r,-\chi)$ using \eqref{eq:I1_int} and expand the rational factor in powers of $\chi r$:
\begin{align}
  &\FR{1-\chi r}{\big[1 - r^2 x + \chi r(1-x)\big]^2} + \FR{1+\chi r}{\big[1 - r^2 x - \chi r(1-x)\big]^2} \n\\
  &\qquad = \FR{2}{(1-r^2 x)^2} + 2\sum_{s=1}^{\infty}\chi^{2s} r^{2s}
  \left[\FR{(2s+1)(1-x)^{2s}}{(1-r^2 x)^{2s+2}} + \FR{2s(1-x)^{2s-1}}{(1-r^2 x)^{2s+1}}\right].
\end{align}
Since $|\chi|r(1-x) + r^2 x \le r < 1$ on $x \in [0,1]$, we can expand each power of $(1-r^2 x)^{-1}$ in $r^2 x$, insert $\mc A(rx) = r^{2\Delta-2}\sum_{k=0}^{\infty}\mc A_k(\Delta)\,r^{2k}x^{2\Delta-2+2k}$, and integrate term by term over $x$. For $s = 0$, the coefficient of $r^{2\Delta-2+2j}$ receives contributions from $2\mc A(r)/(1-r^2)$ and the $(1-r^2 x)^{-2}$ term:
\bge
  b_{j,0}(\Delta) = 2\sum_{k=0}^{j}\left(1 + \FR{j-k+1}{2\Delta+j+k}\right)\mc A_k(\Delta)
  = 2(2j+2\Delta+1)\sum_{k=0}^{j}\FR{\mc A_k(\Delta)}{2\Delta+j+k}.
\ede
For $1 \le s \le j$, we extract the coefficient of $r^{2\Delta-2+2j}\chi^{2s}$ and evaluate the Beta integrals over $x$ to obtain
\begin{align}
  b_{j,s}(\Delta) &= 2\sum_{k=0}^{j-s}\FR{(j+s-k)!}{(j-s-k)!\,(2\Delta+j-s+k)_{2s+1}}
  \big[(j+s-k+1) + (2\Delta+j+s+k)\big]\mc A_k(\Delta) \n\\
  &= 2(2j + 2s + 2\Delta + 1)\sum_{k=0}^{j-s}\FR{(j+s-k)!}{(j-s-k)!\,(2\Delta+j-s+k)_{2s+1}}\,\mc A_k(\Delta),
\end{align}
which recovers \eqref{eq:bjs_closed}.

\section{Details of the Position-Space Representation}\label{app:pos_details}

In this appendix we derive the $\mathrm{SO}(4)$ average and integration measure of Sec.~\ref{sec:pos}, and prove the large-$\Re\Delta$ convergence and remainder bounds of Sec.~\ref{sec:shifts}.

\subsection{\texorpdfstring{$\mathrm{SO}(4)$}{SO(4)} averaging}\label{app:pos_kernel}

Here we derive the $\mathrm{SO}(4)$ average \eqref{eq:rational_function} and the measure in \eqref{eq:F_I_gram} at fixed $X_3 = (1,\mb 0)$, working with general external momenta satisfying $\mb k_1 + \mb k_2 + \mb k_3 = \mb 0$ and $k_i = |\mb k_i| > 0$ before setting $k_i = \wh k_i$. At fixed $z_1, z_2$, rigid spatial rotations $g \in \mathrm{SO}(3)$ leave all geodesic distances $Z_{ij}$ invariant and form the subgroup of the stabilizer $\mathrm{SO}(4)$ that keeps $z_1, z_2$ fixed. We therefore average first over $g \in \mathrm{SO}(3)$, derive the measure in \eqref{eq:F_I_gram}, and then evaluate the remaining $S^3$ average.

\paragraph{Spatial $\mathrm{SO}(3)$ average.}
We set $A \equiv k_1 z_1 + k_2 z_2 + k_3 > 0$ and use the Laplace representation
\bge
  \left\la\FR{2}{\big[A - \ii(\mb k_1\cdot g\mb x_1 + \mb k_2\cdot g\mb x_2)\big]^3}\right\ra_{\mathrm{SO}(3)}
  = \int_0^\infty \di t\,t^2\,e^{-A t}\,\left\la e^{\ii t(\mb k_1\cdot g\mb x_1 + \mb k_2\cdot g\mb x_2)}\right\ra_{\mathrm{SO}(3)}.
\ede
Let $\theta_k, \theta_x \in [0,\pi]$ be the angles between $\mb k_1, \mb k_2$ and between $\mb x_1, \mb x_2$, respectively. We expand $e^{\ii t\mb k_1\cdot g\mb x_1}$ and $e^{\ii t\mb k_2\cdot g\mb x_2}$ using \eqref{eq:rayleigh}, average over $\mathrm{SO}(2)$ rotations of $g\mb x_2$ around $g\mb x_1$ via \eqref{eq:leg_add}, and integrate over $g\mb x_1/|\mb x_1| \in S^2$ using the orthogonality of $P_m$ to obtain
\bge
  \left\la e^{\ii t(\mb k_1\cdot g\mb x_1 + \mb k_2\cdot g\mb x_2)}\right\ra_{\mathrm{SO}(3)}
  = \sum_{m=0}^\infty (-1)^m (2m+1)\,j_m(k_1|\mb x_1| t)\,j_m(k_2|\mb x_2| t)\,P_m(\cos\theta_k)\,P_m(\cos\theta_x).
\ede
Let $\mb e_1, \mb e_2 \in S^2$ be unit vectors with polar angles $\theta_k, \theta_x$ and relative azimuth $\phi$. By \eqref{eq:leg_add}, $P_m(\cos\theta_k)\,P_m(\cos\theta_x) = \int_0^{2\pi}\fr{\di\phi}{2\pi}\,P_m(\mb e_1\cdot\mb e_2)$, and reversing \eqref{eq:rayleigh} yields
\begin{align}
  \left\la e^{\ii t(\mb k_1\cdot g\mb x_1 + \mb k_2\cdot g\mb x_2)}\right\ra_{\mathrm{SO}(3)}
  &= \int_0^{2\pi}\FR{\di\phi}{2\pi}\int_{S^2}\FR{\di\Omega_{S^2}(\mb e)}{4\pi}\,e^{\ii t\,(k_1|\mb x_1|\mb e_1 + k_2|\mb x_2|\mb e_2)\cdot\mb e} \n\\
  &= \int_0^{2\pi}\FR{\di\phi}{2\pi}\int_{-1}^{1}\FR{\di s}{2}\,e^{\ii t s\,\big|k_1|\mb x_1|\mb e_1 + k_2|\mb x_2|\mb e_2\big|}.
\end{align}
Substituting this representation back into the $t$ integral and integrating over $t$ and $s$ gives
\bge
  \label{eq:SO3_phi}
  \left\la\FR{2}{\big[A - \ii(\mb k_1\cdot g\mb x_1 + \mb k_2\cdot g\mb x_2)\big]^3}\right\ra_{\mathrm{SO}(3)}
  = \int_0^{2\pi}\FR{\di\phi}{2\pi}\,\FR{2 A}{\Big(A^2 + \big|k_1|\mb x_1|\mb e_1 + k_2|\mb x_2|\mb e_2\big|^2\Big)^2}.
\ede
We multiply \eqref{eq:SO3_phi} by $z_1^2 z_2^2$, expand the denominator, and use \eqref{eq:Zij_def} at $X_3 = (1,\mb 0)$ together with $\mb k_1 + \mb k_2 + \mb k_3 = \mb 0$ to obtain
\begin{align}
  &\left\la\FR{2 z_1^2 z_2^2}{\big[k_1 z_1 + k_2 z_2 + k_3 - \ii(\mb k_1\cdot g\mb x_1 + \mb k_2\cdot g\mb x_2)\big]^3}\right\ra_{\mathrm{SO}(3)}
  = \int_0^{2\pi}\FR{\di\phi}{2\pi}\,2(k_1 z_1 + k_2 z_2 + k_3) \n\\
  &\qquad \times \Bigg[2(k_1 k_2 - Z_{12}\,\mb k_1\cdot\mb k_2)
  + \FR{2(k_2 k_3 - Z_{23}\,\mb k_2\cdot\mb k_3)}{z_1} \n\\
  &\qquad\qquad + \FR{2(k_3 k_1 - Z_{31}\,\mb k_3\cdot\mb k_1)}{z_2}
  + \FR{2|\mb k_1\times\mb k_2|\,|\mb x_1\times\mb x_2|}{z_1 z_2}\cos\phi\Bigg]^{-2}.
  \label{eq:SO3_sym}
\end{align}

\paragraph{Measure and $S^3$ average.}
To make the stabilizer $\mathrm{SO}(4)$ of $X_3 = (1,\mb 0)$ act linearly, we embed $\mathrm{EAdS}_4$ into $\mathbb{R}^{1,4}$ with metric $\mathrm{diag}(-,+,+,+,+)$ as the upper hyperboloid $Y\cdot Y = -1$ with $Y^0 > 0$,
\bge
  Y = \left(\FR{1 + z^2 + |\mb x|^2}{2z},\; \FR{1 - z^2 - |\mb x|^2}{2z},\; \FR{\mb x}{z}\right).
\ede
Then $Y^0 + Y^1 = 1/z$, $-Y_i\cdot Y_j = Z_{ij}$, and $X_3 = (1,\mb 0)$ lies at $Y_3 = (1,0,\mb 0)$. Around $Y_3$, we introduce geodesic polar coordinates $Y = (\cosh\ell,\sinh\ell\,N)$, where $\ell > 0$ is the geodesic distance to $X_3$ and $N = (n_0,\mb n) \in S^3$ is a unit vector. The volume element is $\di^4 X = \sinh^3\ell\,\di\ell\,\di\Omega_{S^3}(N)$, and the coordinates satisfy
\bge
  \label{eq:geod_polar}
  \FR{1}{z} = \cosh\ell + \sinh\ell\,n_0, \qquad \FR{\mb x}{z} = \sinh\ell\,\mb n,
\ede
with the stabilizer $\mathrm{SO}(4)$ acting linearly by four-dimensional rotations on $N \in S^3$.

For two points $X_1, X_2$ at distances $\ell_{31}, \ell_{23} > 0$ from $X_3$ separated by an angle $\theta \in (0,\pi)$ with $N_1\cdot N_2 = \cos\theta$, evaluating $-Y_1\cdot Y_2$ gives
\bge
  \label{eq:hyp_cos}
  Z_{12} = Z_{31} Z_{23} - \sinh\ell_{31}\sinh\ell_{23}\cos\theta,
\ede
so $\sinh\ell_{31}\sinh\ell_{23}\sin\theta = \sqrt{G}$, where $G = 2\xi_1\xi_2\xi_3 - (\xi_1+\xi_2+\xi_3-2)^2$ is the Gram determinant \eqref{eq:G_gram}. Taking $N_1$ as the polar axis on $S^3$ gives $\di\Omega_{S^3}(N_2) = \sin^2\theta\,\di\theta\,\di\Omega_{S^2}$. Using $\di\xi_2 = \sinh\ell_{31}\,\di\ell_{31}$, $\di\xi_1 = \sinh\ell_{23}\,\di\ell_{23}$, and $\di\xi_3 = \sqrt{G}\,\di\theta$ at fixed $\ell_{31}, \ell_{23}$, we obtain
\begin{align}
  \di^4 X_1\,\di^4 X_2
  &= \sinh^3\ell_{31}\,\di\ell_{31}\,\sinh^3\ell_{23}\,\di\ell_{23}\,\sin^2\theta\,\di\theta\,\di\Omega_{S^3}(N_1)\,\di\Omega_{S^2} \n\\
  &= \sqrt{G}\,\di\xi_1\,\di\xi_2\,\di\xi_3\,\di\Omega_{S^3}(N_1)\,\di\Omega_{S^2}.
\end{align}
The domain $\ell_{31}, \ell_{23} > 0$ with $\theta \in (0,\pi)$ maps bijectively onto the region $G > 0$ on $\xi_i > 2$. Integrating over $S^3$ and $S^2$ with $\mathrm{vol}(S^3)\,\mathrm{vol}(S^2) = 8\pi^3$ gives the measure in \eqref{eq:F_I_gram},
\bge
  \label{eq:gram_jacobian}
  \int_{(\mathrm{EAdS}_4)^2}\di^4 X_1\,\di^4 X_2\,(\,\cdot\,)
  = 8\pi^3\iiint_{G>0}\di\xi_1\,\di\xi_2\,\di\xi_3\,\sqrt{G}\,\la\,\cdot\,\ra_{\mathrm{SO}(4)}.
\ede

To average over $\mathrm{SO}(4)$ rotations at fixed angle $\theta$, we parameterize the two unit vectors on $S^3$ as $R N_1$ and $R N_2$, where $R\in\mathrm{SO}(4)$ and
\bge
  N_1 = (1,0,0,0), \qquad N_2 = (\cos\theta,\sin\theta,0,0).
\ede
Let $e_0=(1,0,0,0)$. For $R N_i = (n_{i,0},\mb n_i)$, we have $n_{i,0} = e_0\cdot R N_i = N_i\cdot v$, where $v\equiv R^T e_0=(v_1,v_2,v_3,v_4)$ is uniformly distributed on $S^3$. Under $R\to\mathrm{diag}(1,g)R$ with $g\in\mathrm{SO}(3)$, the vector $v$ and hence $z_1,z_2$ stay fixed, whereas $\mb n_{1,2}\to g\mb n_{1,2}$ and $\mb x_{1,2}\to g\mb x_{1,2}$ by \eqref{eq:geod_polar}. Averaging first over $g\in\mathrm{SO}(3)$ therefore replaces the integrand by its $\mathrm{SO}(3)$ average \eqref{eq:SO3_sym}, which depends on $R$ only through $v$. From $n_{i,0}=N_i\cdot v$ and \eqref{eq:geod_polar}, we have
\bge
  \label{eq:z12_v}
  \FR{1}{z_1} = Z_{31} + \sinh\ell_{31}\,v_1, \qquad \FR{1}{z_2} = Z_{23} + \sinh\ell_{23}(\cos\theta\,v_1 + \sin\theta\,v_2),
\ede
and the $\mathrm{SO}(4)$ average factorizes as
\bge
  \label{eq:SO4_factor}
  \la\,\cdot\,\ra_{\mathrm{SO}(4)} = \int_{S^3}\FR{\di\Omega_{S^3}(v)}{2\pi^2}\,\la\,\cdot\,\ra_{\mathrm{SO}(3)}.
\ede

Since $R$ is orthogonal, $\mb n_1$ and $\mb n_2$ span the same area as the projections of $N_1$ and $N_2$ orthogonal to $v$. Thus $|\mb n_1\times\mb n_2|=\sin\theta\sqrt{v_3^2+v_4^2}$, and \eqref{eq:geod_polar} gives $|\mb x_1\times\mb x_2|/(z_1 z_2)=\sqrt{G}\sqrt{v_3^2+v_4^2}$. We recall from \eqref{eq:D_di} that
\begin{align}
  D(k) &= k_1^2 + k_2^2 + k_3^2 + 2\big(Z_{12}\,k_1 k_2 + Z_{23}\,k_2 k_3 + Z_{31}\,k_3 k_1\big), \n\\
  d_3(k) &= (1+Z_{12})(k_1+k_2)^2 + 2(Z_{31}+Z_{23})\,k_3(k_1+k_2) + (1+2Z_{31}Z_{23}-Z_{12})\,k_3^2,
  \label{eq:appB_D_di}
\end{align}
with $d_1(k)$ and $d_2(k)$ obtained by exchanging $3\leftrightarrow 1$ and $3\leftrightarrow 2$. We then substitute $|\mb x_1\times\mb x_2|/(z_1 z_2)=\sqrt{G}\sqrt{v_3^2+v_4^2}$ and \eqref{eq:z12_v} into \eqref{eq:SO3_sym} and \eqref{eq:SO4_factor} to obtain
\begin{align}
  &\left\la\FR{2 z_1^2 z_2^2}{\big[k_1 z_1 + k_2 z_2 + k_3 - \ii(\mb k_1\cdot\mb x_1 + \mb k_2\cdot\mb x_2)\big]^3}\right\ra_{\mathrm{SO}(4)} \n\\
  &\qquad = \int_{S^3}\FR{\di\Omega_{S^3}(v)}{2\pi^2}\int_0^{2\pi}\FR{\di\phi}{2\pi}\,
  \FR{2(k_1 z_1 + k_2 z_2 + k_3)}{\big[d_3(k) - D(k) + w_1 v_1 + w_2 v_2 + w_3\sqrt{v_3^2 + v_4^2}\cos\phi\big]^2},
\end{align}
where the four-vector $w = (w_1,w_2,w_3,0)$ is defined by
\begin{align}
  w \equiv{}& 2(k_2 k_3 - Z_{23}\,\mb k_2\cdot\mb k_3)\sinh\ell_{31}\,N_1
  + 2(k_3 k_1 - Z_{31}\,\mb k_3\cdot\mb k_1)\sinh\ell_{23}\,N_2 \n\\
  &+ \big(0,0,2\sqrt{G}\,|\mb k_1\times\mb k_2|,0\big).
\end{align}
Since $z_1$ and $z_2$ depend only on $v_1, v_2$, we can exchange the integrals over $v$ and $\phi$ and average over the polar angle in the $v_3, v_4$ plane. This replaces $\sqrt{v_3^2 + v_4^2}\cos\phi$ by $v_3$ and removes the $\phi$ integral, leaving $[d_3(k) - D(k) + w\cdot v]^2$ in the denominator.

Direct expansion gives $|w|^2 = [d_3(k) - D(k)]^2 - D(k)^2 = d_3(k)[d_3(k) - 2 D(k)]$. Since $A^2 + |k_1|\mb x_1|\mb e_1 + k_2|\mb x_2|\mb e_2|^2 > 0$ in \eqref{eq:SO3_phi}, $d_3(k) - D(k) + w\cdot v$ is strictly positive on $S^3$, so $d_3(k) - D(k) > |w| \ge 0$. To evaluate the $2 k_1 z_1$ term, we write
\bge
  \FR{z_1}{\big[d_3(k) - D(k) + w\cdot v\big]^2}
  = \int_0^\infty \FR{2\,\di t}{\big[t/z_1 + d_3(k) - D(k) + w\cdot v\big]^3}.
\ede
For any scalar $a$ and four-vector $u$ satisfying $a > |u| \ge 0$, aligning the polar angle $\psi$ on $S^3$ with $u$ and integrating out $S^2$ yields
\bge
  \int_{S^3}\FR{\di\Omega_{S^3}(v)}{2\pi^2}\,\FR{1}{(a + u\cdot v)^3}
  = \FR{2}{\pi}\int_0^\pi\FR{\sin^2\psi\,\di\psi}{(a + |u|\cos\psi)^3}
  = \FR{1}{(a^2 - |u|^2)^{3/2}}.
\ede
By \eqref{eq:z12_v}, the denominator in the $t$ integral has the form $(a + u\cdot v)^3$ with $a = t Z_{31} + d_3(k) - D(k)$ and $u = t\sinh\ell_{31}\,N_1 + w$, which satisfy $a > |u|$ for all $t \ge 0$. Using the expression for $|w|^2$ above together with $Z_{31}[d_3(k) - D(k)] - \sinh\ell_{31}\,N_1\cdot w = d_1(k) - D(k)$ from \eqref{eq:hyp_cos}, we obtain
\begin{align}
  &\int_{S^3}\FR{\di\Omega_{S^3}(v)}{2\pi^2}\,\FR{2 k_1 z_1}{\big[d_3(k) - D(k) + w\cdot v\big]^2} \n\\
  &\qquad = 4 k_1 \int_0^\infty \FR{\di t}{\Big(t^2 + 2\big[d_1(k) - D(k)\big]t + D(k)^2\Big)^{3/2}}
  = \FR{4 k_1}{D(k)\,d_1(k)}.
\end{align}
By the $1 \leftrightarrow 2$ symmetry, the $2 k_2 z_2$ term gives $\fr{4 k_2}{D(k)\,d_2(k)}$. The $2 k_3$ term follows from the same representation with $1/z_1$ replaced by $1$, which replaces $d_1(k)$ by $d_3(k)$ and gives $\fr{4 k_3}{D(k)\,d_3(k)}$. Summing all three terms establishes the $\mathrm{SO}(4)$ average \eqref{eq:rational_function}:
\bge
  \left\la\FR{2 z_1^2 z_2^2}{\big[k_1 z_1 + k_2 z_2 + k_3 - \ii(\mb k_1\cdot\mb x_1 + \mb k_2\cdot\mb x_2)\big]^3}\right\ra_{\mathrm{SO}(4)}
  = 4\sum_{i=1}^3 \FR{k_i}{D(k)\,d_i(k)}.
\ede

\subsection{Finite-order expansion at large \texorpdfstring{$\Re\Delta$}{Re Delta}}\label{app:hard_conv}

Here we prove the finite-order expansion \eqref{eq:I_Delta_trunc} of Sec.~\ref{sec:shifts}. For any fixed integer $n\ge 0$ and $\Re\Delta > n+4$, every integral $\mc S_{a_1,a_2,a_3}(\Delta)$ entering $\mc C_m(\Delta,\chi)$ with $0\le m\le n$ converges absolutely, and truncating the rational function in \eqref{eq:F_I_pos} at order $r^n$ leaves an integrated remainder of order $\order{r^{n+1}}$, uniformly on $0 < r \le r_0$ and $|\chi| \le 1$ for any fixed $0 < r_0 < 1$. Along the way we also establish the index bounds on $a_1,a_2,a_3$ in $f_m$ used in Secs.~\ref{sec:shifts} and~\ref{sec:scalar_ibp}.

\paragraph{Convergence criterion for $\mc S_{a_1,a_2,a_3}(\Delta)$.}
Starting from the $(\mathrm{EAdS}_4)^2$ representation \eqref{eq:S_def},
\bge
  \mc S_{a_1,a_2,a_3}(\Delta) = 8\pi^2\int_{(\mathrm{EAdS}_4)^2}\di^4 X_1\,\di^4 X_2\,\prod_{i=1}^3 \xi_i^{-a_i}\,\mc G_\Delta(\xi_i-1),
\ede
we set $F_i(Z) \equiv (1+Z)^{-a_i}\,|\mc G_\Delta(Z)|$ so that the modulus of the integrand is $F_1(Z_{23})\,F_2(Z_{31})\,F_3(Z_{12})$. By the arithmetic--geometric mean inequality,
\begin{align}
  F_1(Z_{23})\,F_2(Z_{31})\,F_3(Z_{12})
  \le \FR{1}{3}\Big[&F_1(Z_{23})^{3/2} F_2(Z_{31})^{3/2}
  + F_2(Z_{31})^{3/2} F_3(Z_{12})^{3/2} \n\\
  &+ F_3(Z_{12})^{3/2} F_1(Z_{23})^{3/2}\Big].
  \label{eq:amgm}
\end{align}
By $\mathrm{EAdS}_4$ isometry invariance, for any fixed $Y\in\mathrm{EAdS}_4$ and any real $a$, passing to geodesic polar coordinates around $Y$ with volume element $\di^4 X = \sinh^3\ell\,\di\ell\,\di\Omega_{S^3}$ and integrating over $S^3$ with $\mathrm{vol}(S^3)=2\pi^2$ gives a $Y$-independent one-dimensional integral
\begin{align}
  I_a &\equiv \int_{\mathrm{EAdS}_4}\di^4 X\,\big[1+Z(X,Y)\big]^{-3a/2}\,\big|\mc G_\Delta(Z(X,Y))\big|^{3/2} \n\\
  &= 2\pi^2 \int_0^\infty \di\ell\,\sinh^3\ell\,(1+\cosh\ell)^{-3a/2}\,|\mc G_\Delta(\cosh\ell)|^{3/2}.
\end{align}
We integrate \eqref{eq:amgm} over $X_1, X_2 \in \mathrm{EAdS}_4$. On the right-hand side, the first term factorizes directly into $I_{a_1} I_{a_2}$. In the second term, the $X_2$ integral at fixed $X_1$ evaluates to $I_{a_3}$ and the remaining $X_1$ integral yields $I_{a_2} I_{a_3}$. Integrating over $X_1$ first in the third term similarly gives $I_{a_3} I_{a_1}$, so
\bge
  \label{eq:S_amgm_bound}
  \int_{(\mathrm{EAdS}_4)^2}\di^4 X_1\,\di^4 X_2\,\prod_{i=1}^3 \xi_i^{-a_i}\,\big|\mc G_\Delta(\xi_i-1)\big|
  \le \FR{1}{3}\big(I_{a_1} I_{a_2} + I_{a_2} I_{a_3} + I_{a_3} I_{a_1}\big).
\ede
For any $\Re\Delta > 0$, the propagator $\mc G_\Delta(\cosh\ell)$ in \eqref{eq:G_pos_Q} is smooth on $\ell > 0$, behaves as $(4\pi^2\ell^2)^{-1}$ as $\ell\to 0^+$, and decays as $e^{-\Delta\ell}$ as $\ell\to\infty$. Consequently, the integrand of $I_a$ approaches a finite constant as $\ell\to 0^+$ and scales as $e^{3(2-a-\Re\Delta)\ell/2}$ as $\ell\to\infty$, so $I_a$ converges whenever $\Re\Delta > 2-a$. It follows that $\mc S_{a_1,a_2,a_3}(\Delta)$ converges absolutely whenever $\Re\Delta > 0$ and
\bge
  \label{eq:S_conv_cond}
  \Re\Delta > 2 - \min(a_1,a_2,a_3).
\ede

\paragraph{Index bounds on $f_m$ and convergence of $\mc C_m(\Delta,\chi)$.}
Expand the $i$-th term of the rational function in \eqref{eq:fn_def} as $\wh k_i/[D(\wh k)\,d_i(\wh k)] = \sum_{m=0}^\infty f_{i,m}\,r^m$, so that $f_m = \sum_{i=1}^3 f_{i,m}$. From \eqref{eq:D_di_rchi}, the denominators read
\begin{align}
  D(\wh k) &= \FR{\xi_3}{2} + (\xi_1+\xi_2-2)\,r
  + \left[1 + (\xi_2-\xi_1)\,\chi + \FR{2-\xi_3}{2}\,\chi^2\right]r^2, \n\\
  d_1(\wh k) &= \FR{\xi_2\xi_3}{2}
  + \Big[\xi_1+\xi_2+\xi_3-2 + \big((\xi_2-1)(\xi_3-1)-\xi_1+1\big)\,\chi\Big]\,r \n\\
  &\quad + \left[\xi_1 + (\xi_2+\xi_3-\xi_1-2)\,\chi + \FR{(\xi_2-2)(\xi_3-2)}{2}\,\chi^2\right]r^2, \n\\
  d_3(\wh k) &= \xi_3 + 2(\xi_1+\xi_2-2)\,r + \big(2\xi_1\xi_2 - 2\xi_1 - 2\xi_2 - \xi_3 + 4\big)\,r^2,
  \label{eq:appB_D_di_rchi}
\end{align}
with $d_2(\wh k) = d_1(\wh k)|_{\chi\to -\chi,\,\xi_1\leftrightarrow\xi_2}$. Write these quadratic polynomials in $r$ as
\bge
  \label{eq:D_di_poly}
  D(\wh k) = D_0 + D_1 r + D_2 r^2, \qquad
  d_i(\wh k) = d_{i,0} + d_{i,1} r + d_{i,2} r^2,
\ede
with $r=0$ values $D_0 = \fr{1}{2}\xi_3$, $d_{1,0} = \fr{1}{2}\xi_2\xi_3$, $d_{2,0} = \fr{1}{2}\xi_1\xi_3$, and $d_{3,0} = \xi_3$. By direct inspection of \eqref{eq:appB_D_di_rchi}, every coefficient $D_0,D_1,D_2$ and $d_{i,0},d_{i,1},d_{i,2}$ is a polynomial in $\xi_1,\xi_2,\xi_3$ of degree at most $1$ in each variable separately.

Expanding $D(\wh k)^{-1}$ and $d_i(\wh k)^{-1}$ as geometric series gives
\bge
  \FR{1}{D(\wh k)} = \sum_{s=0}^\infty (-1)^s\,\FR{(D_1 r + D_2 r^2)^s}{D_0^{s+1}}, \qquad
  \FR{1}{d_i(\wh k)} = \sum_{t=0}^\infty (-1)^t\,\FR{(d_{i,1} r + d_{i,2} r^2)^t}{d_{i,0}^{t+1}}.
\ede
In the $s$-th term of $D(\wh k)^{-1}$, the numerator is a product of $s$ factors from $D_1,D_2$ and hence has degree between $0$ and $s$ in each of $\xi_1,\xi_2,\xi_3$, while the denominator is $D_0^{s+1}\propto\xi_3^{s+1}$. Subtracting numerator and denominator degrees shows that every monomial $\xi_1^{-a_1}\xi_2^{-a_2}\xi_3^{-a_3}$ in the $s$-th term satisfies
\bge
  -s \le a_1 \le 0, \qquad -s \le a_2 \le 0, \qquad 1 \le a_3 \le s+1.
\ede
Similarly, in the $t$-th term of $d_i(\wh k)^{-1}$, the numerator has degree between $0$ and $t$ in each of $\xi_1,\xi_2,\xi_3$, while the denominator is proportional to $\xi_2^{t+1}\xi_3^{t+1}$ for $i=1$, $\xi_1^{t+1}\xi_3^{t+1}$ for $i=2$, and $\xi_3^{t+1}$ for $i=3$. Every monomial in the $t$-th term therefore obeys
\begin{alignat}{4}
  i = 1&: &\qquad {-t} &\le a_1 \le 0,   &\qquad 1 &\le a_2 \le t+1, &\qquad 1 &\le a_3 \le t+1, \n\\
  i = 2&: &\qquad 1 &\le a_1 \le t+1,    &\qquad {-t} &\le a_2 \le 0, &\qquad 1 &\le a_3 \le t+1, \n\\
  i = 3&: &\qquad {-t} &\le a_1 \le 0,   &\qquad {-t} &\le a_2 \le 0, &\qquad 1 &\le a_3 \le t+1.
\end{alignat}

When we multiply the two series with $\wh k_i$ and extract the coefficient $f_{i,m}$ of $r^m$, every contributing term carries at least $r^s$ from $D(\wh k)^{-1}$ and $r^t$ from $d_i(\wh k)^{-1}$. Since $\wh k_{1,2} = \fr{1\pm\chi r}{2}$ and $\wh k_3 = r$, contributing pairs satisfy $s+t \le m$ for $i=1,2$ and $s+t \le m-1$ for $i=3$, with $f_{3,0}=0$. Adding the index bounds of the two factors gives
\begin{alignat}{4}
  f_{1,m}&: &\qquad {-m} &\le a_1 \le 0,     &\qquad 1-m &\le a_2 \le m+1, &\qquad 2 &\le a_3 \le m+2, \n\\
  f_{2,m}&: &\qquad 1-m &\le a_1 \le m+1,    &\qquad {-m} &\le a_2 \le 0,  &\qquad 2 &\le a_3 \le m+2, \n\\
  f_{3,m}\;\text{for } m\ge 1&: &\qquad 1-m &\le a_1 \le 0, &\qquad 1-m &\le a_2 \le 0, &\qquad 2 &\le a_3 \le m+1.
\end{alignat}
Combining all three terms shows that every monomial $\xi_1^{-a_1}\xi_2^{-a_2}\xi_3^{-a_3}$ in $f_m$ satisfies
\bge
  \label{eq:fm_index_bounds}
  -m \le a_1, a_2 \le m+1, \qquad 2 \le a_3 \le m+2, \qquad \min(a_1,a_2) \le 0.
\ede
In addition, every term in $(D_1 r + D_2 r^2)/D_0$ and $(d_{i,1} r + d_{i,2} r^2)/d_{i,0}$ from \eqref{eq:appB_D_di_rchi} adds non-negative integers to $a_1+a_3$ and $a_2+a_3$, and decreases $a_1+a_2$ by at most its degree in $r$. For $\wh k_i/(D_0 d_{i,0})$, we have $a_1+a_3\ge 2$ and $a_2+a_3\ge 2$ for all $i$: at $i=1,2$ it has $a_1+a_2=1$, and at $i=3$ it equals $2r/\xi_3^2$ with $a_1+a_2=0$ and one factor of $r$. Every monomial in $f_m$ therefore obeys
\bge
  \label{eq:fm_sum_bounds}
  a_1 + a_3 \ge 2, \qquad a_2 + a_3 \ge 2, \qquad a_1 + a_2 \ge 1 - m.
\ede
Since $a_3\ge 2$, every non-positive index lies in $\{a_1,a_2\}$. When we order the three indices as $(-p,a,b)$ with $-p\le 0$ and $a\le b$, \eqref{eq:fm_index_bounds} gives $0\le p\le m$. If only one of $a_1,a_2$ is non-positive, the other lies between $1$ and $m+1$ while $a_3\ge 2$, so $1\le a\le m+1$. If both $a_1$ and $a_2$ are non-positive, then $a-p=a_1+a_2\ge 1-m$ gives $p+1-m\le a\le -p$. In either case, $b\ge a_3\ge p+2$ yields $\max(a,p+2)\le b\le m+2$, which establishes \eqref{eq:fn_canonical_range}. By \eqref{eq:S_conv_cond}, every integral $\mc S_{a_1,a_2,a_3}(\Delta)$ in $\mc C_m(\Delta,\chi)$ converges absolutely for $\Re\Delta > m+2$.

\paragraph{$\order{r^{n+1}}$ remainder bound.}
Fix $0 < r_0 < 1$ and take $0 \le r \le r_0$ with $|\chi| \le 1$. From $|w|^2 = d_3(\wh k)[d_3(\wh k)-2D(\wh k)] \ge 0$ and $d_3(\wh k) > D(\wh k) > 0$ in App.~\ref{app:pos_kernel}, we have $d_3(\wh k) \ge 2 D(\wh k)$, which becomes $d_{3,0} = 2 D_0$ at $r=0$. Substituting $(\wh k_1,\wh k_2)=(\fr{1+\chi r}{2},\fr{1-\chi r}{2})$ into \eqref{eq:appB_D_di} and applying the triangle inequalities $\wh k_2+\wh k_3 \ge \wh k_1$ and $\wh k_3+\wh k_1 \ge \wh k_2$ gives
\begin{align}
  D(\wh k) &\ge 2\wh k_1\wh k_2\,\xi_3 = (1-\chi^2 r^2)\,D_0 \ge (1-r_0^2)\,D_0, \n\\
  d_1(\wh k) &\ge 2\wh k_1^2\,\xi_2\xi_3 = (1+\chi r)^2\,d_{1,0} \ge (1-r_0)^2\,d_{1,0}, \n\\
  d_2(\wh k) &\ge 2\wh k_2^2\,\xi_1\xi_3 = (1-\chi r)^2\,d_{2,0} \ge (1-r_0)^2\,d_{2,0}, \n\\
  d_3(\wh k) &\ge 2 D(\wh k) \ge 2(1-r_0^2)\,D_0 = (1-r_0^2)\,d_{3,0}.
\end{align}
Since $1-r_0^2 > (1-r_0)^2$, we obtain uniformly for $i \in \{1,2,3\}$
\bge
  \label{eq:denom_ratio_bound}
  \FR{D_0\,d_{i,0}}{D(\wh k)\,d_i(\wh k)} \le \FR{1}{(1-r_0^2)(1-r_0)^2}.
\ede

Factoring $D_0\,d_{i,0}/[D(\wh k)\,d_i(\wh k)]$ out of the remainder of truncating the $i$-th term at order $r^n$ gives
\bge
  \FR{\wh k_i}{D(\wh k)\,d_i(\wh k)} - \sum_{m=0}^{n} f_{i,m}\,r^m
  = \FR{D_0\,d_{i,0}}{D(\wh k)\,d_i(\wh k)}
  \left[\FR{\wh k_i}{D_0\,d_{i,0}} - \FR{D(\wh k)\,d_i(\wh k)}{D_0\,d_{i,0}}\sum_{m=0}^{n} f_{i,m}\,r^m\right].
\ede
The bracketed expression is a polynomial in $r$ of degree at most $n+4$. Its terms of order $r^0$ through $r^n$ vanish by definition of $f_{i,m}$, leaving only powers $r^{n+1}$ through $r^{n+4}$. Inside the bracket, $D(\wh k)\,d_i(\wh k)$ has degree at most $2$ in each of $\xi_1,\xi_2,\xi_3$, and dividing by the monomial $D_0\,d_{i,0}$ does not increase any numerator degree. By \eqref{eq:fm_index_bounds}, every $f_{i,m}$ with $0 \le m \le n$ obeys $a_1,a_2 \ge -n$ and $a_3 \ge 2$, while at $n=0$ the $r^1$ term of $\wh k_i/(D_0\,d_{i,0})$ already has $a_1,a_2 \ge 0$ and $a_3 = 2$. Every surviving monomial $\xi_1^{-a_1}\xi_2^{-a_2}\xi_3^{-a_3}$ in the bracket therefore satisfies $a_1,a_2 \ge -(n+2)$ and $a_3 \ge 0$, and is bounded by $(\xi_1\xi_2)^{n+2}$ on $\xi_1,\xi_2,\xi_3 > 2$. Combining this bound with \eqref{eq:denom_ratio_bound} and summing over $i=1,2,3$ gives a constant $C_n$ depending only on $n$ such that
\bge
  \label{eq:rem_pointwise}
  \left|\sum_{i=1}^{3} \FR{\wh k_i}{D(\wh k)\,d_i(\wh k)} - \sum_{m=0}^{n} f_m(\xi_1,\xi_2,\xi_3;\chi)\,r^m\right|
  \le \FR{C_n}{(1-r_0^2)(1-r_0)^2}\,r^{n+1}\,(\xi_1\xi_2)^{n+2}.
\ede

For $\Re\Delta > n+4$, every coefficient $\mc C_m(\Delta,\chi)$ with $0 \le m \le n$ converges absolutely since $m+2 < n+4$. By \eqref{eq:F_I_pos}, \eqref{eq:Cm_def}, and \eqref{eq:S_def}, $\mc I_\Delta(r,\chi) - \sum_{m=0}^{n} \mc C_m(\Delta,\chi)\,r^m$ is the $(\mathrm{EAdS}_4)^2$ integral of $-4\prod_{i=1}^{3}\mc G_\Delta(\xi_i-1)$ times the remainder inside \eqref{eq:rem_pointwise}. We bound the integrand with \eqref{eq:rem_pointwise} and apply \eqref{eq:S_amgm_bound} at $a_1=a_2=-n-2$ and $a_3=0$ to obtain
\begin{align}
  &\left|\mc I_\Delta(r,\chi) - \sum_{m=0}^{n} \mc C_m(\Delta,\chi)\,r^m\right| \n\\
  &\qquad \le \FR{4 C_n}{(1-r_0^2)(1-r_0)^2}\,r^{n+1}
  \int_{(\mathrm{EAdS}_4)^2}\di^4 X_1\,\di^4 X_2\,(\xi_1\xi_2)^{n+2}
  \prod_{i=1}^{3}\big|\mc G_\Delta(\xi_i-1)\big| \n\\
  &\qquad \le \FR{4 C_n}{3(1-r_0^2)(1-r_0)^2}\big(I_{-(n+2)}^2 + 2\,I_{-(n+2)}\,I_0\big)\,r^{n+1}.
\end{align}
Both $I_{-(n+2)}$ and $I_0$ are finite for $\Re\Delta > n+4$, so the integrated remainder is uniformly $\order{r^{n+1}}$. This establishes the finite-order expansion \eqref{eq:I_Delta_trunc}:
\bge
  \mc I_\Delta(r,\chi) = \sum_{m=0}^{n} \mc C_m(\Delta,\chi)\,r^m + \order{r^{n+1}}, \qquad \Re\Delta > n+4.
\ede

\section{Reduction Details and Master Integrals}\label{app:init_layers}

In this appendix we verify the index range of the $p\ge 2$ reduction in Sec.~\ref{sec:scalar_ibp}, derive the recursions for $\mc M_k$ and $\mc S_{0,a,b}^{(s)}$ in Sec.~\ref{sec:p01_red}, and evaluate the master integrals $\mc S_{0,0,2}^{(0)}$, $\mc S_{0,2,2}^{(0)}$, $\mc S_{0,-1,2}^{(\pm 1)}$, $\mc S_{0,1,2}^{(\pm 1)}$, $\mc S_{0,2,2}^{(\pm 1)}$ and the series \eqref{eq:UV_sums}. Throughout we write $g(\xi)\equiv Q_{\Delta-2}(\xi-1)$, evaluate the integrals at sufficiently large $\Re\Delta$ so that boundary terms as $\xi\to\infty$ vanish, and continue the resulting relations analytically to $\Delta=\Delta_{\cc}$.

\subsection{Index range of the \texorpdfstring{$p\ge 2$}{p >= 2} reduction}\label{app:C1}

We expand $E(p,a,b-1)=0$ in \eqref{eq:diff_rec} with $G=2\xi_1\xi_2\xi_3-(\xi_1+\xi_2+\xi_3-2)^2$ to obtain
\begin{align}
  0 &= (b-p-1)(b+p)\,\mc S_{-p,a,b-1} - 2(b-1)b\,\mc S_{-p,a,b} \n\\
    &\quad + 4(b-1)b\,\big(2\,\mc S_{-(p-1),a,b} - \mc S_{-(p-1),a-1,b}\big) \n\\
    &\quad + 2(b-p-1)(b+p-3)\,\big(\mc S_{-(p-1),a,b-2} - \mc S_{-(p-1),a-1,b-2}\big) \n\\
    &\quad - 2(4b^2-10b-3p^2+3p+6)\,\mc S_{-(p-1),a,b-1} + 2(3b^2-9b-p^2+2p+6)\,\mc S_{-(p-1),a-1,b-1} \n\\
    &\quad - 2(b-1)b\,\big(4\,\mc S_{-(p-2),a,b} - 4\,\mc S_{-(p-2),a-1,b} + \mc S_{-(p-2),a-2,b}\big) \n\\
    &\quad + (b-p-1)(b+p-6)\,\mc S_{-(p-2),a,b-3} \n\\
    &\quad + (b+p-3)\Big[12(b-p)\,\mc S_{-(p-2),a,b-1} - 4(2b-2p+1)\,\mc S_{-(p-2),a-1,b-1} \n\\
    &\qquad\qquad\qquad\quad + (b-p+2)\,\mc S_{-(p-2),a-2,b-1}\Big] \n\\
    &\quad - 2(3b^2-15b-4p^2+14p+6)\,\mc S_{-(p-2),a,b-2} + 2(b^2-4b-3p^2+9p-3)\,\mc S_{-(p-2),a-1,b-2} \n\\
    &\quad + 2(p-2)(p-3)\Big(4\,\mc S_{-(p-3),a,b-1} - 4\,\mc S_{-(p-3),a-1,b-1} + \mc S_{-(p-3),a-2,b-1} \n\\
    &\qquad\qquad\qquad\qquad - 4\,\mc S_{-(p-3),a,b-2} + 2\,\mc S_{-(p-3),a-1,b-2} + \mc S_{-(p-3),a,b-3}\Big).
  \label{eq:appC_E_expanded}
\end{align}

In \eqref{eq:p2_red_arrows} and step (v) of \eqref{eq:gen_scheme}, $E(p,a,b-1)=0$ is used for $2\le p\le n$, $p+1-n\le a\le -p$ or $1\le a\le n+1$, and $p+1\le b\le n+2$, including $p+1\le b<a$ when $a\ge p+2$. Because the last two lines of \eqref{eq:appC_E_expanded} vanish at $p=2,3$ and every term with $b_1-p_1=b-p-1$ carries $b-p-1$, every surviving integral $\mc S_{-p_1,a_1,b_1}$ obeys
\bge
  0 \le p_1 \le p, \qquad p_1+1 \le b_1 \le n+2, \qquad a_1 \le n+1, \qquad a_1-p_1 \ge a-p \ge 1-n.
\ede
Ordering $(-p_1,a_1,b_1)$ as in Sec.~\ref{sec:shifts} therefore keeps every surviving integral in \eqref{eq:gen_range}. Hence reducing \eqref{eq:fn_canonical_range} from $p=n$ to $p=2$ stays within \eqref{eq:gen_range} and terminates in \eqref{eq:p01_ranges}, and step (v) of \eqref{eq:gen_scheme} stays within \eqref{eq:gen_range}.

\subsection{Recursions for \texorpdfstring{$\mc M_k$ and $\mc S_{0,a,b}^{(s)}$}{M\_k and S\_\{0,a,b\}\^{}(s)}}\label{app:C2}

Recall from Sec.~\ref{sec:p01_red} that $\mc M_k \equiv \int_2^\infty g(\xi)^2\xi^{-k}\,\di\xi$ and
\begin{align}
  \mc S_{0,a,b}^{(s)} &= \int_2^\infty \di\xi\,\xi(\xi-2)\,\FR{g'(\xi)}{\xi^a}\,\mc L_{\xi,\Delta+s}^{-1}\!\left(\FR{g'(\xi)}{\xi^b}\right), \qquad s\in\{0,+1,-1\}, \n\\
  \mc L_{\xi,\Delta+s} &= -\xi(\xi-2)\pd_\xi^2 - 4(\xi-1)\pd_\xi + (\Delta+s)(\Delta+s-3),
  \label{eq:appC_p0_start}
\end{align}
where $g(\xi)=Q_{\Delta-2}(\xi-1)$ solves Legendre's equation \eqref{eq:Q_ode} in $\xi=1+Z$, namely $\xi(\xi-2)g''+2(\xi-1)g'-(\Delta-1)(\Delta-2)g=0$.

From Legendre's equation, $f(\xi)\equiv g(\xi)^2$ satisfies
\begin{align}
  &\xi^2(\xi-2)^2 f''' + 6\xi(\xi-1)(\xi-2) f'' \n\\
  &\quad + \big[6(\xi-1)^2 - 2 - 4(\Delta-1)(\Delta-2)\xi(\xi-2)\big] f' - 4(\Delta-1)(\Delta-2)(\xi-1) f = 0.
  \label{eq:appC_f_ode}
\end{align}
Multiply \eqref{eq:appC_f_ode} by $\xi^{-k}$ and integrate by parts to move all derivatives off $f$. Near $\xi=2^+$, eliminating $g''$ from $f''=2(g')^2+2gg''$ via Legendre's equation cancels the $(\xi-2)gg'$ boundary terms. Since $(\xi-2)g'(\xi)=-\fr{1}{2}+\order{(\xi-2)\log(\xi-2)}$ by \eqref{eq:Q_near_1}, only $2\xi^{2-k}(\xi-2)^2 g'(\xi)^2\to 2^{1-k}$ survives at $\xi=2^+$, giving \eqref{eq:Mk_rec_main}:
\begin{align}
  &(k-1)\big[(k-1)^2-(2\Delta-3)^2\big]\,\mc M_{k-1} \n\\
  &\quad - 2(2k-1)\big[k(k-1)-2(\Delta-1)(\Delta-2)\big]\,\mc M_k + 4k^3\,\mc M_{k+1} = 2^{1-k}.
  \label{eq:appC_Mk_rec}
\end{align}

Next, applying $\mc L_{\xi,\Delta+s}$ in \eqref{eq:appC_p0_start} to $g'/\xi^k$ and $g/\xi^k$ via Legendre's equation gives
\begin{align}
  \mc L_{\xi,\Delta+s}\!\left(\FR{g'}{\xi^k}\right)
  &= \FR{2k(\Delta-1)(\Delta-2)\,g + \big[s(2\Delta+s-3)\xi - k(k+1)(\xi-2)\big]\,g'}{\xi^{k+1}}, \n\\
  \mc L_{\xi,\Delta+s}\!\left(\FR{g}{\xi^k}\right)
  &= \FR{\big[2(k-1)\xi - 4k + 2\big]\,g'}{\xi^k} \n\\
  &\quad + \FR{\big[\big(s(2\Delta+s-3)-(k-1)(k-2)\big)\xi + 2k(k-1)\big]\,g}{\xi^{k+1}}.
  \label{eq:appC_L_identities}
\end{align}
Setting $s=0$ and $k=1$ in \eqref{eq:appC_L_identities} gives $\mc L_{\xi,\Delta}(g/\xi)=-2g'/\xi$, hence $\mc L_{\xi,\Delta}^{-1}(g'/\xi)=-g/(2\xi)$. For general $k$, eliminating $g/\xi^k$ and $g/\xi^{k+1}$ among $\mc L_{\xi,\Delta+s}(g'/\xi^{k-1})$, $\mc L_{\xi,\Delta+s}(g'/\xi^k)$, and $\mc L_{\xi,\Delta+s}(g/\xi^k)$ via \eqref{eq:appC_L_identities} leaves only $g'$ terms. Meanwhile, $g'_{\Delta+s}(\xi)\equiv Q'_{\Delta+s-2}(\xi-1)$ obeys $\mc L_{\xi,\Delta+s}\,g'_{\Delta+s}=0$, and by \eqref{eq:Q_deriv_shift} it reads
\bge
  \label{eq:appC_gps}
  g'_{\Delta+s}(\xi) = \big(1 + s^2(\xi-2)\big)\,g'(\xi) + \FR{1}{2}s(2\Delta+s-3)\,g(\xi).
\ede
Because $s^2(\xi-2)g'(\xi)=\order{1}$ and $g(\xi)=\order{\log(\xi-2)}$ as $\xi\to 2^+$, every $g'_{\Delta+s}(\xi)$ shares the leading pole $-1/[2(\xi-2)]$ of $g'(\xi)$. Subtracting $2^{1-k}\big(s(2\Delta+s-3)+k-1\big)\,g'_{\Delta+s}(\xi)$ inside $\mc L_{\xi,\Delta+s}$ cancels the $(\xi-2)^{-1}$ pole at $\xi=2$ and gives
\begin{align}
  &\alpha_k^{(s)}\,\FR{g'(\xi)}{\xi^{k-1}} + \beta_k^{(s)}\,\FR{g'(\xi)}{\xi^k} + \gamma_k^{(s)}\,\FR{g'(\xi)}{\xi^{k+1}} \n\\
  &\quad = \mc L_{\xi,\Delta+s}\!\Bigg[\big(s(2\Delta+s-3)-(k-1)(k-2)\big)\,\FR{g'(\xi)}{\xi^{k-1}} + 2(k-1)^2\,\FR{g'(\xi)}{\xi^k} \n\\
  &\qquad\qquad\qquad - 2^{1-k}\big(s(2\Delta+s-3)+k-1\big)\,g'_{\Delta+s}(\xi) - 2(\Delta-1)(\Delta-2)(k-1)\,\FR{g(\xi)}{\xi^k}\Bigg],
  \label{eq:appC_op_id}
\end{align}
with
\begin{align}
  \alpha_k^{(s)} &= (k-1-s)(k-1+s)\big[(k-1)^2-(2\Delta+s-3)^2\big], \n\\
  \beta_k^{(s)} &= -2(k-1)(2k-1)\big[k(k-1)-2(\Delta-1)(\Delta-2)-s(2\Delta+s-3)\big], \n\\
  \gamma_k^{(s)} &= 4k(k-1)^2(k+1).
  \label{eq:appC_abg}
\end{align}

Because the bracket in \eqref{eq:appC_op_id} has no $(\xi-2)^{-1}$ pole at $\xi=2$ and decays as $\xi\to\infty$, applying $\mc L_{\xi,\Delta+s}^{-1}$ to \eqref{eq:appC_op_id} recovers that bracket directly. We substitute \eqref{eq:appC_gps} into the resulting identity and insert it into \eqref{eq:appC_p0_start} to obtain
\begin{align}
  &\alpha_k^{(s)}\,\mc S_{0,k-1,b}^{(s)} + \beta_k^{(s)}\,\mc S_{0,k,b}^{(s)} + \gamma_k^{(s)}\,\mc S_{0,k+1,b}^{(s)} \n\\
  &\quad = \big[s(2\Delta+s-3)-(k-1)(k-2)\big]\int_2^\infty \di\xi\,\xi(\xi-2)\left(\FR{1}{\xi^{k+b-1}} - \FR{2^{1-k}}{\xi^b}\right)(g')^2 \n\\
  &\qquad + 2(k-1)^2\int_2^\infty \di\xi\,\xi(\xi-2)\left(\FR{1}{\xi^{k+b}} - \FR{2^{-k}}{\xi^b}\right)(g')^2 \n\\
  &\qquad - 2^{1-k}\big[s(2\Delta+s-3)+k-1\big]\,s^2\int_2^\infty \di\xi\,\xi(\xi-2)\left(\FR{1}{\xi^{b-1}} - \FR{2}{\xi^b}\right)(g')^2 \n\\
  &\qquad - 2(\Delta-1)(\Delta-2)(k-1)\int_2^\infty \di\xi\,\FR{\xi(\xi-2)}{\xi^{k+b}}\,g\,g' \n\\
  &\qquad - 2^{-k}s(2\Delta+s-3)\big[s(2\Delta+s-3)+k-1\big]\int_2^\infty \di\xi\,\FR{\xi(\xi-2)}{\xi^b}\,g\,g'.
  \label{eq:appC_rec_ints}
\end{align}
We integrate by parts using Legendre's equation $[\xi(\xi-2)g']'=(\Delta-1)(\Delta-2)g$ to obtain
\begin{align}
  &\int_2^\infty \di\xi\,\xi(\xi-2)\left(\FR{1}{\xi^j} - \FR{2^{b-j}}{\xi^b}\right)(g')^2 \n\\
  &\quad = \left[\xi(\xi-2)\left(\FR{1}{\xi^j} - \FR{2^{b-j}}{\xi^b}\right)gg' + \FR{\xi-2}{2}\left(\FR{j}{\xi^j} - \FR{2^{b-j}b}{\xi^b}\right)g^2\right]_2^\infty + \mc N_j - 2^{b-j}\,\mc N_b \n\\
  &\quad = \mc N_j - 2^{b-j}\,\mc N_b,
  \label{eq:appC_local_pair}
\end{align}
where $\mc N_j \equiv \big[\fr{j(j-1)}{2}-(\Delta-1)(\Delta-2)\big]\mc M_j - j^2\mc M_{j+1}$. Meanwhile, inserting $\mc L_{\xi,\Delta}^{-1}(g'/\xi)=-g/(2\xi)$ into \eqref{eq:appC_p0_start} at $s=0$ yields
\bge
  \label{eq:appC_ggp_pair}
  \int_2^\infty \di\xi\,\FR{\xi(\xi-2)}{\xi^{j+1}}\,g\,g' = -2\,\mc S_{0,1,j}^{(0)}.
\ede
Substituting \eqref{eq:appC_local_pair} and \eqref{eq:appC_ggp_pair} into \eqref{eq:appC_rec_ints} and collecting terms establishes \eqref{eq:p0_rec_main}:
\begin{align}
  &\alpha_k^{(s)}\,\mc S_{0,k-1,b}^{(s)} + \beta_k^{(s)}\,\mc S_{0,k,b}^{(s)} + \gamma_k^{(s)}\,\mc S_{0,k+1,b}^{(s)} \n\\
  &\quad = \big[s(2\Delta+s-3)-(k-1)(k-2)\big]\big(\mc N_{k+b-1} - 2^{1-k}\mc N_b\big) + 2(k-1)^2\big(\mc N_{k+b} - 2^{-k}\mc N_b\big) \n\\
  &\qquad - 2^{1-k}\big[s(2\Delta+s-3)+k-1\big]\,s^2\big(\mc N_{b-1} - 2\mc N_b\big) \n\\
  &\qquad + 4(\Delta-1)(\Delta-2)(k-1)\,\mc S_{0,1,k+b-1}^{(0)} \n\\
  &\qquad + 2^{1-k}\big[s(2\Delta+s-3)+k-1\big]\,s(2\Delta+s-3)\,\mc S_{0,1,b-1}^{(0)} \n\\
  &\quad = \big[s(2\Delta+s-3)-(k-1)(k-2)\big]\,\mc N_{k+b-1} + 2(k-1)^2\,\mc N_{k+b} \n\\
  &\qquad + 4(\Delta-1)(\Delta-2)(k-1)\,\mc S_{0,1,k+b-1}^{(0)} \n\\
  &\qquad + 2^{1-k}\big[s(2\Delta+s-3)+k-1\big]\Big[(2s^2-1)\,\mc N_b - s^2\,\mc N_{b-1} + s(2\Delta+s-3)\,\mc S_{0,1,b-1}^{(0)}\Big].
\end{align}

\subsection{Evaluation of the master integrals and \texorpdfstring{$\mc V(\Delta)$}{V(Delta)}}\label{app:C3}

Throughout this subsection we use $\mc M_0(\Delta)=\psi^{(1)}(\Delta-1)/(2\Delta-3)$ and $\mc M_1(\Delta)=-\fr{1}{4}\psi^{(2)}(\Delta-1)$, along with \eqref{eq:appC_p0_start} and \eqref{eq:appC_Mk_rec}.

\paragraph{Evaluation of $\mc S_{0,0,2}^{(0)}$ and $\mc S_{0,2,2}^{(0)}$.}
For $\mc S_{0,0,2}^{(0)}$, differentiating $\mc L_{\xi,\Delta}\,g'=0$ with respect to $\Delta$ gives $\mc L_{\xi,\Delta}^{-1}(g')=-\pd_\Delta g'/(2\Delta-3)$. We insert this relation into \eqref{eq:appC_p0_start} at $s=0$ and integrate by parts using $[\xi(\xi-2)g']'=(\Delta-1)(\Delta-2)g$ to obtain
\begin{align}
  \mc S_{0,0,2}^{(0)}
  &= -\FR{1}{2\Delta-3}\int_2^\infty \di\xi\,\FR{\xi(\xi-2)\,g'}{\xi^2}\,\pd_\Delta g' \n\\
  &= \FR{1}{4}\,\mc M_0 + \FR{(\Delta-1)(\Delta-2)}{2(2\Delta-3)}\,\pd_\Delta\mc M_2
  - \FR{1}{2\Delta-3}\int_2^\infty \di\xi\,\FR{\xi-2}{\xi^2}\,2g'\,\pd_\Delta g,
  \label{eq:appC_S002_ibp}
\end{align}
where the boundary term $-(2\Delta-3)^{-1}\big[(\xi-2)\xi^{-1}g'\,\pd_\Delta g\big]_2^\infty$ gives $\psi^{(1)}(\Delta-1)/[4(2\Delta-3)]=\fr{1}{4}\mc M_0$ since $(\xi-2)g'(\xi)\to -\fr{1}{2}$ and $\pd_\Delta g(\xi)\to -\psi^{(1)}(\Delta-1)$ as $\xi\to 2^+$ by \eqref{eq:Q_near_1}. Next, write $2g'\,\pd_\Delta g=\fr{1}{2}\pd_\Delta[(g^2)']-(g\,\pd_\Delta g'-g'\,\pd_\Delta g)$. Differentiating $[\xi(\xi-2)g']'=(\Delta-1)(\Delta-2)g$ with respect to $\Delta$ gives $\big[\xi(\xi-2)(g\,\pd_\Delta g'-g'\,\pd_\Delta g)\big]'=(2\Delta-3)g^2$, hence
\bge
  \label{eq:appC_wronsk}
  \xi(\xi-2)\big(g\,\pd_\Delta g' - g'\,\pd_\Delta g\big) = -(2\Delta-3)\int_\xi^\infty g(\xi')^2\,\di\xi'.
\ede
We substitute this decomposition and \eqref{eq:appC_wronsk} into \eqref{eq:appC_S002_ibp}. Integrating the $\pd_\Delta[(g^2)']$ term by parts gives $-\fr{1}{2(2\Delta-3)}\pd_\Delta\mc M_2 + \fr{2}{2\Delta-3}\pd_\Delta\mc M_3$, and reversing the integration order in $-\int_2^\infty \xi^{-3}\,\di\xi\int_\xi^\infty g(\xi')^2\,\di\xi'$ gives $-\fr{1}{8}\mc M_0 + \fr{1}{2}\mc M_2$. Together with the first two terms in \eqref{eq:appC_S002_ibp}, we obtain
\bge
  \mc S_{0,0,2}^{(0)} = \FR{1}{8}\,\mc M_0 + \FR{1}{2}\,\mc M_2
  + \FR{(\Delta-1)(\Delta-2)-1}{2(2\Delta-3)}\,\pd_\Delta\mc M_2
  + \FR{2}{2\Delta-3}\,\pd_\Delta\mc M_3,
\ede
which reduces via \eqref{eq:appC_Mk_rec} to $\mc S_{0,0,2}^{(0)}$ in \eqref{eq:p0_seeds}.

For $\mc S_{0,2,2}^{(0)}$, \eqref{eq:appC_L_identities} at $s=0$ and $k=1$ gives
\bge
  \label{eq:appC_gp_xi2_s0}
  \FR{g'}{\xi^2} = \FR{1}{4}\,\mc L_{\xi,\Delta}\!\left(\FR{g'}{\xi} - \FR{g'}{2} - \FR{g}{\xi}\right) - \FR{(\Delta-1)(\Delta-2)}{2}\,\FR{g}{\xi^2}.
\ede
We use \eqref{eq:appC_gp_xi2_s0} to evaluate $\mc L_{\xi,\Delta}^{-1}(g'/\xi^2)$ in \eqref{eq:appC_p0_start} at $s=0$. In the term that still contains $\mc L_{\xi,\Delta}^{-1}(g/\xi^2)$, we use \eqref{eq:appC_gp_xi2_s0} for the factor $g'/\xi^2$ outside the inverse operator, obtaining
\begin{align}
  \mc S_{0,2,2}^{(0)}
  &= \int_2^\infty \di\xi\,\xi(\xi-2)\,\FR{g'}{\xi^2}\left[\FR{1}{4}\left(\FR{g'}{\xi} - \FR{g'}{2} - \FR{g}{\xi}\right) - \FR{(\Delta-1)(\Delta-2)}{2}\,\mc L_{\xi,\Delta}^{-1}\!\left(\FR{g}{\xi^2}\right)\right] \n\\
  &= \FR{1}{4}\int_2^\infty \di\xi\,\xi(\xi-2)\left(\FR{g'}{\xi} - \FR{g'}{2} - \FR{g}{\xi}\right)\left(\FR{g'}{\xi^2} - \FR{(\Delta-1)(\Delta-2)}{2}\,\FR{g}{\xi^2}\right) \n\\
  &\quad + \FR{(\Delta-1)^2(\Delta-2)^2}{4}\int_2^\infty \di\xi\,\xi(\xi-2)\,\FR{g}{\xi^2}\,\mc L_{\xi,\Delta}^{-1}\!\left(\FR{g}{\xi^2}\right) \n\\
  &= \FR{(\Delta-1)(\Delta-2)}{8}\,\mc M_1 - \FR{(\Delta-1)(\Delta-2)+1}{4}\,\mc M_2 + \FR{7}{4}\,\mc M_3 - \FR{9}{4}\,\mc M_4 \n\\
  &\quad + \FR{(\Delta-1)^2(\Delta-2)^2}{4}\int_2^\infty \di\xi\,\xi(\xi-2)\,\FR{g}{\xi^2}\,\mc L_{\xi,\Delta}^{-1}\!\left(\FR{g}{\xi^2}\right),
  \label{eq:appC_S022_split}
\end{align}
where the $(g')^2$, $gg'$, and $g^2$ integrals are evaluated via \eqref{eq:appC_local_pair} and \eqref{eq:appC_ggp_pair}.

To evaluate the remaining integral in \eqref{eq:appC_S022_split}, define $F_0=g'$ and $F_m=\mc L_{\xi,\Delta}^{-1}(F_{m-1}/\xi)$ for $m\ge 1$, so that $F_1=-g/(2\xi)$ and $F_2=-\fr{1}{2}\mc L_{\xi,\Delta}^{-1}(g/\xi^2)$. Using $\mc L_{\xi,\Delta}F_m=F_{m-1}/\xi$ and $\mc L_{\xi,\Delta}F_0=0$ gives
\begin{align}
  \int_2^\infty \di\xi\,\xi(\xi-2)\,\FR{g}{\xi^2}\,\mc L_{\xi,\Delta}^{-1}\!\left(\FR{g}{\xi^2}\right)
  &= 4\int_2^\infty \di\xi\,\xi(\xi-2)\,F_1\,\FR{F_2}{\xi} \n\\
  &= 4\int_2^\infty \di\xi\,\xi(\xi-2)\,F_1\,(\mc L_{\xi,\Delta}F_3) \n\\
  &= 4\int_2^\infty \di\xi\,\xi(\xi-2)\,(\mc L_{\xi,\Delta}F_1)\,F_3 \n\\
  &= 4\int_2^\infty \di\xi\,\xi(\xi-2)\,F_0\,(\mc L_{\xi,\Delta}F_4) \n\\
  &= 4\Big[\xi^2(\xi-2)^2\big(F_0 F_4' - F_0' F_4\big)\Big]_{\xi=2^+}
  = -8\,F_4(2).
  \label{eq:appC_F4_int}
\end{align}
The boundary term in the last line follows from $\xi(\xi-2)\mc L_{\xi,\Delta}=-\pd_\xi\big[\xi^2(\xi-2)^2\pd_\xi\big]+\Delta(\Delta-3)\xi(\xi-2)$ upon integrating by parts. Since $F_0'(\xi)\sim\fr{1}{2}(\xi-2)^{-2}$ and $F_4(\xi)$ is finite at $\xi=2$, it evaluates to $-8\,F_4(2)$.

To find $F_4(2)$, form the generating function $F(\xi;t)\equiv\sum_{m=0}^\infty t^m F_m(\xi)$, which solves $(\mc L_{\xi,\Delta}-t/\xi)F(\xi;t)=0$ with $F(\xi;0)=g'(\xi)$:
\bge
  \label{eq:appC_Ft_2F1}
  F(\xi;t) = -\FR{\Gamma(\mu_+)\Gamma(\mu_-)}{4\Gamma(2\Delta-2)}\left(\FR{2}{\xi}\right)^{\Delta}
  {}_2\mathrm{F}_1\!\left[\bgm \mu_+,\; \mu_- \\ 2\Delta-2 \edm \middle| \FR{2}{\xi}\right],
  \qquad \mu_\pm \equiv \Delta - \FR{1}{2} \pm \FR{1}{2}\sqrt{1+2t}.
\ede
Expanding ${}_2\mathrm{F}_1$ around $2/\xi=1$ via \eqref{eq:2F1_near_1} gives, as $\xi\to 2^+$,
\begin{align}
  F(\xi;t) &= -\FR{1}{2(\xi-2)} + \FR{\Delta-1}{4} \n\\
  &\quad + \FR{t-2(\Delta-1)(\Delta-2)}{8}\Big[\log(\xi-2) + \psi(\mu_+) + \psi(\mu_-) + 2\gamma_E - 1 - \log 2\Big] \n\\
  &\quad + \order{(\xi-2)\log(\xi-2)}.
\end{align}
Because the $(\xi-2)^{-1}$ and $\log(\xi-2)$ terms are at most linear in $t$, every $F_m$ with $m\ge 2$ is finite at $\xi=2$, and extracting the $t^4$ coefficient gives
\begin{align}
  F_4(2) &= [t^4]\left\{\FR{t-2(\Delta-1)(\Delta-2)}{8}\big[\psi(\mu_+)+\psi(\mu_-)\big]\right\} \n\\
  &= -\FR{12\big[5(\Delta-1)(\Delta-2)+2\big]\psi^{(2)}(\Delta-1)+(\Delta-1)(\Delta-2)\psi^{(4)}(\Delta-1)+60}{768}.
  \label{eq:appC_F4_val}
\end{align}
We substitute \eqref{eq:appC_F4_int} and \eqref{eq:appC_F4_val} into \eqref{eq:appC_S022_split} and use \eqref{eq:appC_Mk_rec} to reduce $\mc M_2$, $\mc M_3$, and $\mc M_4$, which gives $\mc S_{0,2,2}^{(0)}$ in \eqref{eq:p0_seeds}.

\paragraph{Evaluation of $\mc S_{0,-1,2}^{(\pm 1)}$, $\mc S_{0,1,2}^{(\pm 1)}$, $\mc S_{0,2,2}^{(\pm 1)}$, and $\mc V(\Delta)$.}
We first work out $\mc S_{0,1,2}^{(+1)}$ from \eqref{eq:appC_p0_start} at $s=+1$. Setting $\Delta\mapsto\Delta+1$ and $s=-1$ in \eqref{eq:appC_gps} gives $g'=(\xi-1)g'_{\Delta+1}-(\Delta-1)g_{\Delta+1}$. Acting with $\mc L_{\xi,\Delta+1}$ verifies
\begin{align}
  \FR{g'}{\xi^2}
  &= \mc L_{\xi,\Delta+1}\!\left[-\FR{1}{2\Delta}\left(\FR{g'_{\Delta+1}}{\xi} - \FR{g'_{\Delta+1}}{2}\right)\right] + \FR{\Delta-1}{\Delta}\,\FR{g'_{\Delta+1}}{\xi} - \FR{\Delta-2}{\Delta}\,\FR{g'_{\Delta+1}}{\xi^2}, \n\\
  \FR{g'}{\xi}
  &= \mc L_{\xi,\Delta+1}\!\left[\FR{1}{2\Delta}\left(\log\!\left(\FR{\xi}{2}\right)g'_{\Delta+1} - \FR{g_{\Delta+1}}{\xi}\right)\right] + \FR{2\Delta-1}{2\Delta}\,g'_{\Delta+1} - \FR{g'_{\Delta+1}}{\xi}.
  \label{eq:appC_p1_decomp}
\end{align}
We use the second identity in \eqref{eq:appC_p1_decomp} to evaluate $\mc L_{\xi,\Delta+1}^{-1}(g'/\xi)$. In the terms that still contain an inverse operator, we use the first identity for the factor $g'/\xi^2$ outside that operator, giving
\begin{align}
  \mc S_{0,1,2}^{(+1)}
  &= \int_2^\infty \di\xi\,\xi(\xi-2)\,\FR{g'}{\xi^2}\left[\FR{1}{2\Delta}\left(\log\!\left(\FR{\xi}{2}\right)g'_{\Delta+1} - \FR{g_{\Delta+1}}{\xi}\right) + \mc L_{\xi,\Delta+1}^{-1}\!\left(\FR{2\Delta-1}{2\Delta}\,g'_{\Delta+1} - \FR{g'_{\Delta+1}}{\xi}\right)\right] \n\\
  &= \FR{1}{2\Delta}\int_2^\infty \di\xi\,\xi(\xi-2)\Bigg[\left(\log\!\left(\FR{\xi}{2}\right)g'_{\Delta+1} - \FR{g_{\Delta+1}}{\xi}\right)\FR{g'}{\xi^2} \n\\
  &\qquad\qquad\qquad\qquad\quad - \left(\FR{g'_{\Delta+1}}{\xi} - \FR{g'_{\Delta+1}}{2}\right)\left(\FR{2\Delta-1}{2\Delta}\,g'_{\Delta+1} - \FR{g'_{\Delta+1}}{\xi}\right)\Bigg] \n\\
  &\quad + \Bigg[\FR{(\Delta-1)(2\Delta-1)}{2\Delta^2}\,\mc S_{0,1,0}^{(0)} - \FR{\Delta-1}{\Delta}\,\mc S_{0,1,1}^{(0)} \n\\
  &\qquad\quad - \FR{(\Delta-2)(2\Delta-1)}{2\Delta^2}\,\mc S_{0,0,2}^{(0)} + \FR{\Delta-2}{\Delta}\,\mc S_{0,1,2}^{(0)}\Bigg]_{\Delta+1}.
  \label{eq:appC_S012_p1}
\end{align}
The $\mc S^{(0)}$ integrals at $\Delta+1$ are known from \eqref{eq:S01b_exact} and \eqref{eq:p0_seeds}. We next substitute $g'=(\xi-1)g'_{\Delta+1}-(\Delta-1)g_{\Delta+1}$ into the integral in \eqref{eq:appC_S012_p1}. The non-logarithmic terms are evaluated with \eqref{eq:appC_local_pair}, \eqref{eq:appC_ggp_pair}, and \eqref{eq:appC_Mk_rec} at $\Delta+1$. For the logarithmic term, we integrate by parts using $[\xi(\xi-2)g'_{\Delta+1}]'=\Delta(\Delta-1)g_{\Delta+1}$ to obtain
\begin{align}
  &\FR{1}{2\Delta}\int_2^\infty \di\xi\,\xi(\xi-2)\log\!\left(\FR{\xi}{2}\right)\left[\left(\FR{1}{\xi}-\FR{1}{\xi^2}\right)(g'_{\Delta+1})^2 - \FR{\Delta-1}{\xi^2}\,g_{\Delta+1}g'_{\Delta+1}\right] \n\\
  &\quad = \FR{1}{2\Delta}\Bigg[-\Delta(\Delta-1)\,\wt{\mc M}_1 + (\Delta^2-3)\,\wt{\mc M}_2 + 4\,\wt{\mc M}_3 \n\\
  &\qquad\qquad + \FR{\Delta-2}{2}\,\mc M_1 - \FR{2\Delta-9}{2}\,\mc M_2 - 4\,\mc M_3\Bigg]_{\Delta+1},
  \label{eq:appC_p1_log}
\end{align}
where $\wt{\mc M}_k(\Delta)\equiv \int_2^\infty g(\xi)^2\xi^{-k}\log(\xi/2)\,\di\xi$ with $\wt{\mc M}_1(\Delta)=\mc V(\Delta)$. Multiplying \eqref{eq:appC_Mk_rec} by $2^{k-1}$ and differentiating with respect to $k$ gives
\begin{align}
  &(k-1)\big[(k-1)^2-(2\Delta-3)^2\big]\,\wt{\mc M}_{k-1} \n\\
  &\qquad - 2(2k-1)\big[k(k-1)-2(\Delta-1)(\Delta-2)\big]\,\wt{\mc M}_k + 4k^3\,\wt{\mc M}_{k+1} \n\\
  &\quad = \big[3(k-1)^2-(2\Delta-3)^2\big]\,\mc M_{k-1} \n\\
  &\qquad - 2\big[6k^2-6k+1-4(\Delta-1)(\Delta-2)\big]\,\mc M_k + 12k^2\,\mc M_{k+1}.
  \label{eq:appC_Mtilde_rec}
\end{align}
At $k=1$ the coefficient of $\wt{\mc M}_0$ vanishes, so \eqref{eq:appC_Mtilde_rec} at $k=1,2$ reduces $\wt{\mc M}_2$ and $\wt{\mc M}_3$ in \eqref{eq:appC_p1_log} to $\mc V$, $\mc M_0$, and $\mc M_1$ at $\Delta+1$.

To shift $\mc V(\Delta+1)$ back to $\mc V(\Delta)$ and derive the series \eqref{eq:UV_sums}, we use \eqref{eq:Q_deriv_shift} and \eqref{eq:Q_val_shift} to write $g_{\Delta+1}=(\xi-1)g+\fr{\xi(\xi-2)}{\Delta-1}g'$ and $g'_{\Delta+1}=(\xi-1)g'+(\Delta-1)g$. Combining these two relations gives $g_{\Delta+1}+g=\fr{\xi}{\Delta-1}(g'_{\Delta+1}-g')$, hence
\bge
  \label{eq:appC_V_deriv}
  \FR{g_{\Delta+1}^2 - g^2}{\xi} = \FR{\di}{\di\xi}\!\left[\FR{(g_{\Delta+1}-g)^2}{2(\Delta-1)}\right].
\ede
Integrating \eqref{eq:appC_V_deriv} against $-\log(\xi/2)$ by parts gives
\begin{align}
  \mc V(\Delta) - \mc V(\Delta+1)
  &= \FR{1}{2(\Delta-1)}\int_2^\infty \FR{(g_{\Delta+1}-g)^2}{\xi}\,\di\xi \n\\
  &= \FR{\mc M_1(\Delta+1)+\mc M_1(\Delta)}{2(\Delta-1)} - \FR{1}{\Delta-1}\int_2^\infty \FR{g_{\Delta+1}g}{\xi}\,\di\xi.
  \label{eq:appC_V_step1}
\end{align}
Substituting $g_{\Delta+1}=(\xi-1)g+\fr{\xi(\xi-2)}{\Delta-1}g'$ and integrating by parts yields
\bge
  \label{eq:appC_V_cross}
  \int_2^\infty \FR{g_{\Delta+1}g}{\xi}\,\di\xi = \int_2^\infty \left[\left(1-\FR{1}{\xi}\right)g^2 + \FR{\xi-2}{2(\Delta-1)}\,(g^2)'\right]\di\xi = \FR{2\Delta-3}{2(\Delta-1)}\,\mc M_0(\Delta) - \mc M_1(\Delta).
\ede
Inserting \eqref{eq:appC_V_cross} into \eqref{eq:appC_V_step1} and using $\mc M_1(\Delta+1)=\mc M_1(\Delta)-1/[2(\Delta-1)^3]$ gives
\bge
  \label{eq:appC_V_diff}
  \mc V(\Delta) - \mc V(\Delta+1) = -\FR{\psi^{(1)}(\Delta-1)}{2(\Delta-1)^2} - \FR{\psi^{(2)}(\Delta-1)}{2(\Delta-1)} - \FR{1}{4(\Delta-1)^4}.
\ede
Since $\mc V(\Delta+j)\to 0$ as $j\to\infty$, summing \eqref{eq:appC_V_diff} over $\Delta\mapsto\Delta+j$ for $j\ge 0$ gives \eqref{eq:UV_sums}. Shifting all $\Delta+1$ quantities in \eqref{eq:appC_S012_p1} back to $\Delta$ via \eqref{eq:psi_shift} and \eqref{eq:appC_V_diff} yields $\mc S_{0,1,2}^{(+1)}$ in \eqref{eq:p1_seeds}.

The integrals $\mc S_{0,2,2}^{(+1)}$ and $\mc S_{0,-1,2}^{(+1)}$ follow by the same procedure and produce no logarithmic terms. The first identity in \eqref{eq:appC_p1_decomp} alone gives $\mc S_{0,2,2}^{(+1)}$ in \eqref{eq:p1_seeds}. For $\mc S_{0,-1,2}^{(+1)}$, we combine that identity with
\begin{align}
  \xi\,g' &= \mc L_{\xi,\Delta+1}\!\left[\FR{1}{2(2\Delta-3)}\left((\xi^2-4)\,g'_{\Delta+1} - \FR{\xi-2}{\Delta-1}\,g'_{\Delta+1} - (\Delta-1)\xi\,g_{\Delta+1} - (\Delta-2)\,g_{\Delta+1}\right)\right] \n\\
  &\quad + \FR{\Delta-2}{2\Delta-3}\,g'_{\Delta+1}
  \label{eq:appC_xigp_decomp}
\end{align}
to obtain $\mc S_{0,-1,2}^{(+1)}$ in \eqref{eq:p1_seeds}. Finally, the same steps with $g'=(\xi-1)g'_{\Delta-1}+(\Delta-2)g_{\Delta-1}$ and $\mc L_{\xi,\Delta-1}$ give $\mc S_{0,-1,2}^{(-1)}$, $\mc S_{0,1,2}^{(-1)}$, and $\mc S_{0,2,2}^{(-1)}$, which match \eqref{eq:p1_seeds} upon replacing $\Delta\mapsto 3-\Delta$ in every rational coefficient and reversing the sign of $\psi^{(3)}(\Delta-1)$.

\bibliography{references}
\bibliographystyle{utphys}

\end{document}